\documentclass[12pt, xcolor=table, dvipsnames]{article}%
\usepackage[left=1.25 in, right=1.25 in, top=1.25 in, bottom=1.25
in]{geometry}

\usepackage{array}
\usepackage{booktabs}
\usepackage{setspace}
\usepackage{caption}
\usepackage{hyperref}
\usepackage{subcaption, graphicx}
\usepackage{tikz}
\usepackage{pgfplots}
\usepackage[colorinlistoftodos]{todonotes}
\usepackage{amssymb}
\usepackage{amsmath}
\usepackage{color}
\usepackage{natbib}
\usepackage{amsfonts}
\usepackage{mathrsfs}
\usepackage{gensymb}
\usepackage{wasysym}
\usepackage{ntheorem}
\usepackage{textcomp}
\usepackage{siunitx}
\usepackage{enumitem}
\DeclareMathOperator{\osc}{osc}

\providecommand{\U}[1]{\protect\rule{.1in}{.1in}}

\usetikzlibrary{arrows.meta,calc,patterns,decorations.pathmorphing,decorations.markings}

\newtheorem{theorem}{Theorem}

\newtheorem{axiom}{Axiom}

\newtheorem*{assumptionLG*}{Assumption LG}

\newtheorem{definition}{Definition}

\newtheorem{lemma}{Lemma}

\newtheorem{proposition}{Proposition}
\newtheorem{remark}{Remark}

\newenvironment{proof}[1][Proof]{\textbf{#1.} }{\ \rule{0.5em}{0.5em}}

\def\citepos#1{\citeauthor{#1}'s (\citeyear{#1})}
\newcommand{\ignore}[1]{}

\newcommand{\cE}{{\protect\mathcal E}}

\newcommand{\cK}{{\protect\mathcal K}}

\newcommand{\mR}{{\protect\mathbb{R}}}
\newcommand{\mE}{\mathbb E}

\renewcommand{\leq}{\leqslant}
\renewcommand{\le}{\leqslant}
\renewcommand{\geq}{\geqslant}
\renewcommand{\ge}{\geqslant}

\renewcommand{\bar}{\overline}
\makeatletter

\newenvironment{namedbehavioralcondition}[1]
  {%
    \par\medskip
    \phantomsection
    \def\@currentlabel{#1}%
    \noindent\textbf{#1.}\itshape
  }
  {\par\medskip}
\makeatother
\renewcommand{\hat}{\widehat}
\renewcommand{\tilde}{\widetilde}

\newcommand{\oY}{\overline{Y}}

\usepackage{etoolbox}
\makeatletter
\newtoggle{inappendix}

\pretocmd{\appendix}{%
  \toggletrue{inappendix}%
}{}{}

\let\oldseccntformat\@seccntformat
\renewcommand{\@seccntformat}[1]{%
  \iftoggle{inappendix}{%
    \ifstrequal{#1}{section}{Appendix \csname the#1\endcsname\quad}{\oldseccntformat{#1}}%
  }{%
    \oldseccntformat{#1}%
  }%
}
\makeatother

\begin{document}

\author{Simon Grant,$\!^{\text{a}}$ \
Meng-Yu Liang,$\!^{\text{b}}$
and Marie-Louise Vier\o$\,^{\text{c}}$\\
$^{\text{a}}${\small Australian National University}\,
$^{\text{b}}${\small Academia Sinica} \,
$^{\text{c}}${\small Aarhus University}}

\title{Dynamic Willpower: \\ \Large{How Temptation Shapes the Capacity to Resist}} 

\date{\today}
\maketitle
\setcounter{page}{0}
\thispagestyle{empty}


\begin{abstract}
Commitment can prevent indulgence without removing temptation. 
If exposure to temptation today affects the ability to resist tomorrow, future autonomy can depend on whether an action is enforced or tempting alternatives are removed, even when the action taken is the same. We characterize preferences in which 
a finite stock of willpower limits what an individual can choose 
unaided, while temptation exposure carries a current cost and can 
change future capacity, even when the action is externally 
imposed. Giving in may reflect either unwillingness or inability 
to resist; comparisons involving external control and weakened 
temptations identify temptation costs, resistance capacity, and 
how that capacity evolves. In an exercise application, the same 
prescribed childhood exercise can strengthen or undermine the 
capacity to exercise independently later, depending on the 
surrounding temptations. In a stationary saving application, 
the need to resist current consumption can impose a ceiling on 
sustainable liquid wealth.
\bigskip

\bigskip

\end{abstract}
\thispagestyle{empty}

\newpage
\onehalfspacing



\section{Introduction}
\label{sec:intro}

Commitment is often modeled as the removal of tempting options. Someone who plans
to forgo dessert might arrange for none to be served at the meal. Yet eliminating temptation is not the only way to 
prevent indulgence. 
In his discussion of anticipatory self-command,
\citet[p.~$\!$1]{Schelling1984} describes the possibility of asking someone
to withhold dessert even when it is later requested. Dessert can then
remain present and tempting, although consumption is prevented. If
temptation affects the ability for future self-control as well as current evaluation,
these arrangements need not be dynamically equivalent.

The distinction is perhaps most vivid in the story of Ulysses and the
Sirens, central to \citepos{Elster1979} discussion of self-binding.
Ulysses could have plugged his own ears with wax, as his crew did.
Instead, he had himself tied to the mast while listening to the Sirens.
Both arrangements could secure safe passage, but only the first would
eliminate the song's temptation. \citet{LG2025} formalize the distinction
in a static revealed-preference setting where an externally imposed act is evaluated together with the temptation environment in which it
is implemented.

We ask what further consequences follow when temptation exposure also
affects future willpower. Two commitment devices may implement the same
act, with the same continuation opportunities, yet yield different current
costs and leave different capacity for later self-discretion. We study
recursive preferences over infinite-horizon consumption problems that
distinguish self-discretion from external control at every date. 

An act generates both normative utility, stemming directly from consumption, and temptation utility that reflects how tempting the act is.   
An act's \emph{temptation shortfall} is the gap between the highest expected
temptation utility on the current menu and that of the implemented act.
Under self-discretion, only acts whose shortfall does not exceed inherited
willpower can be chosen. External control can implement an act beyond that
bound while retaining its shortfall. In both modes, the shortfall enters
current evaluation and, together with inherited willpower, determines the
stock in the next period. The general law of motion includes 
depletion and reinforcement as special cases.

Our main contribution is a behavioral characterization and identification of
this particular combination of current temptation cost, resistance capacity,
and shortfall-based updating on a domain that permits both implementation
modes. The analysis builds on the limited-willpower model of
\citet{LGH2020}, the external-control distinction of \citet{LG2025}, and
the recursive self-control framework of \citet{GP2004}.\footnote{Earlier dynamic
models already study control resources, depletion, replenishment, and
training; see, for example, \citet{FudenbergLevine2012}, \citet{OSS2012},
and \citet{IkedaOjima2021}. Our aim is not to introduce those mechanisms
in isolation, but to discipline the specified cost, capacity, and transition
jointly through behavior.}

The identification problem is that giving in to temptation does not by itself 
reveal an inability to resist: resistance may be feasible but not worth its cost. 
To distinguish these possibilities, we formulate axioms on preferences over 
problems in which the individual either chooses an act or has it externally 
imposed, while remaining exposed to the tempting alternatives. External 
control allows us to examine how the individual evaluates an act even when 
it could not be implemented unaided. We combine these evaluations with 
comparisons in which a tempting alternative is weakened in a way that reduces 
the willpower needed to resist it without changing whether resistance is 
worthwhile. Resistance to the weaker temptation, but surrender to the original, 
can then reveal insufficient capacity. Repeating these comparisons after different 
histories of exposure reveals how the capacity to resist changes over time, 
including after exposures that could only be imposed externally. Under the 
conditions of our characterization, temptation costs and willpower are identified 
on a common scale, together with the law governing willpower at the states those 
histories can reach.

We establish the characterization under a condition we call the Sirens Postulate. 
It requires a temptation that is worth resisting but exceeds any level of willpower 
the individual can attain. For problems in which the individual has enough willpower 
to choose any available act, both now and in every subsequent problem, the model 
reduces to recursive self-control without a capacity constraint.

Two applications use particular laws of motion to illustrate different
implications of dynamic willpower. In an exercise application, suitable exposure can build
willpower whereas overload can destroy it, and autonomous exercise exhibits
threshold dynamics. A parent who maximizes a child's lifetime welfare can
fix exercise in a given temptation environment or redesign that environment.
The distinction helps explain when childhood control can support later
autonomy; exposure that is safe need not build capacity, and the parent need
not choose the intervention that builds the most.

In a saving application, a consumer's holdings of shares in a 
dividend-paying tree and her stock of willpower are separate 
state variables. Forgoing the consumption that selling shares 
would finance entails a self-control cost today and changes the 
willpower available tomorrow. Under the specified depletion-and-
replenishment law, stationarity imposes a ceiling on the number 
of shares she can sustain at a given price. When consumers share 
the same upper limit on willpower, market clearing and a 
temptation-adjusted Euler equation determine the stationary 
share price whenever the implied holdings can be sustained. 
Otherwise, the market clears at the lower price at which 
consumers’ respective sustainable ceilings sum to the 
outstanding supply of shares. In the strictly binding regime, 
the price is independent of patience, although patience affects 
which regime the economy operates in.

Section~\ref{sec:model} introduces the domain and representation.
Section~\ref{sec:axioms} presents the behavioral conditions and the
characterization. Sections~\ref{sec:exercise} and~\ref{sec:saving} develop
the applications. Section~\ref{sec:related} compares the paper with related
literature and discusses its broader implications. The Appendix constructs
the recursive domain, proves the representation and uniqueness results,
and provides supporting analysis for the applications.

\section{Model and Representation}
\label{sec:model}

We begin by enriching the Gul--Pesendorfer domain of infinite-horizon consumption
problems (IHCPs) to distinguish between self-discretion and external control, and
then define temptation shortfall and the recursive representation with a scalar
willpower state.

\subsection{Domain: self-discretion and external-control IHCPs}
\label{subsec:domain}

For any separable metric space $K$, write $\Delta(K)$ for the set of Borel
probability measures on $K$, endowed with the weak topology, and let
\[
\Delta^0(K)
:=
\{\mu\in\Delta(K):\operatorname{supp}(\mu)\text{ is finite}\}
\]
denote the set of finite-support lotteries on $K$, carrying the relative
topology.  We identify each $k\in K$ with the degenerate lottery that assigns
probability one to $k$.

For $\mu\in\Delta^0(K)$ and any function $f:K\to\mR$, write
\[
\mE_\mu[f(k)]
:=
\sum_{k\in\operatorname{supp}(\mu)} f(k)\,\mu(k).
\]

For a metric space $X$, $\cK(X)$ denotes the set of
nonempty compact subsets of $X$ with the Hausdorff topology.  We use this with
$X=\Delta(K)$ and with $X=\Delta^0(K)$.\footnote{In the latter case
$\cK(\Delta^0(K))$ is the set of nonempty compact subsets of the metric
subspace $\Delta^0(K)$; this is well defined even though $\Delta^0(K)$ is
itself not compact when $K$ is infinite, because compactness of a subset is
intrinsic: $A\subseteq\Delta^0(K)$ is compact as a subset of $\Delta^0(K)$ if
and only if it is compact as a subset of $\Delta(K)$.}

Time is discrete. Following \cite{GP2004}, infinite-horizon consumption problems (IHCPs)
are built recursively from menus of acts. Let $C$ be a compact metric space
of per-period consumptions. The Gul--Pesendorfer domain is the recursive
domain
\[
Z=\cK(\Delta(C\times Z)).
\]
Thus an element $z\in Z$ is a menu of lotteries in $\Delta(C\times Z)$ over
pairs $(c,z')$, where $c\in C$ is current consumption and $z'\in Z$ is the
continuation problem.\footnote{We will use a prime to indicate a continuation problem throughout.} We identify each pair $(c,z')\in C\times Z$ with the
degenerate act in $\Delta(C\times Z)$ that yields consumption $c$ and
continuation problem $z'$ for sure. In this domain, no current or future
problem involves external control.

The domain of the present paper differs from $Z$ in two respects: the current
problem, as well as future problems, may be under external control rather than self-discretion, and every
act is restricted to finite support.\footnote{With finite support, expected continuation values are finite
sums, so the recursion requires no additional measurability assumptions
to define these expectations. Finite-support lotteries already suffice
to generate every temptation shortfall used in our characterization.}  Let $Y$ denote the resulting full
recursive domain of IHCPs.  The full recursive domain has two branches, given by the current mode. 
Under self-discretion, the decision maker chooses from a menu, subject to the willpower feasibility constraint
introduced below. Under external control, the underlying menu
remains in place, but an external device fixes which act from that menu is
implemented. Since continuation problems are themselves IHCPs, the same
distinction applies recursively to every continuation.

Formally, the domain $Y$ exhibits the following recursive structure:
\[
Y =Y_1\cup Y^\ast_1,
\]
where
\[
Y_1=\cK\bigl(\Delta^0(C\times Y)\bigr)
\]
and
\[
Y^\ast_1
=
\{(y_1,\mu)\in Y_1 \times\Delta^0(C\times Y):\mu\in y_1\}.
\]
Hence, $y_1$ denotes the IHCP, that is, the available menu of acts, while $\mu$ denotes the particular act implemented from the menu. The subscript on $Y_1$ and $Y^*_1$ alerts to the fact that the distinction between the self-discretion and the external control branches of the domain concerns the current period. 
Acts have finite support, while menus are compact and may be uncountable.\footnote{The displayed 
identities are conditions that $Y$ satisfies rather than a definition of it. Lemma~\ref{lem:finite-support-domain} 
in the Appendix shows existence of such a domain and constructs it.}  Preferences are defined
(only) on $Y$.

\subsection{Static temptation and self-control} \label{subsec:temp_shortfall}

We use two per-period index functions
\[
u,v:C\to\mR,
\]
interpreted respectively as the \emph{normative} and \emph{temptation}
utility indices of current consumption, with $v$ nonconstant.
As in \citet{GP2004}, the temptation associated with a lottery depends
only on its marginal distribution over current consumption, not
directly on the continuation problem.

For $\mu\in\Delta^0(C\times Y)$, let $[\mu]^C$ denote the
current-consumption marginal of $\mu$. Inside expectations under
$\mu$, the symbols $c$ and $y'$ denote the coordinate projections
on $C\times Y$. In particular, $\mE_\mu[v(c)]$ denotes the
expectation of the function $(c,y')\mapsto v(c)$ and equals
$\mE_{[\mu]^C}[v(c)]$. Given a menu $y_1\in Y_1$ and an act
$\mu\in y_1$, define
\begin{equation}\label{exp:toc}
\kappa(\mu,y_1)
:=
\max_{\nu\in y_1}\mE_\nu[v(c)]
-
\mE_\mu[v(c)]
\;\left(\,\geq 0\,\right).
\end{equation}

We refer to $\kappa(\mu,y_1)$ as the \emph{temptation shortfall} of
implementing $\mu$ from $y_1$: it is the loss in temptation utility, measured
in units of $v$, relative to the most tempting lottery in the menu.
Since every expectation of $v$ lies between $\min_C v$ and $\max_C v$,
the shortfall in \eqref{exp:toc} is bounded by the oscillation of the
temptation index:
\begin{equation}\label{eq:osc}
0\;\leq\;\kappa(\mu,y_1)\;\leq\;\osc(v), \qquad \textrm{where } \osc(v):=\max_C v-\min_C v.
\end{equation}
Thus $\osc(v)$ is the largest temptation shortfall that any menu can
generate.

When the DM has self-discretion, incurring a positive temptation shortfall
requires the decision maker to exercise self-control. In that case $\kappa(\mu,y_1)$ 
coincides with the Gul--Pesendorfer \emph{self-control cost}. Under external control, 
the same shortfall arises even though the act is externally imposed rather than chosen by the DM.


\subsection{Stock of willpower and recursive representation}
\label{subsec:willpower-recursion}

The DM discounts continuation values exponentially, with discount factor
$\delta\in(0,1)$.

At each date there is a current stock of willpower $w$.  The stock is measured
in the same units as the temptation shortfall $\kappa$, but the two objects
have different economic roles: $w$ is a stock carried across dates, whereas
$\kappa$ is a current-period flow generated by the temptation exposure of the
implemented act.  We therefore distinguish the maximal stock of willpower
from the largest shortfall the primitive consumption domain can generate.
Let $\bar w$ denote the least upper bound of the reachable willpower stocks and
impose the finite-capacity condition
\begin{equation}\label{eq:capacity}
0<\bar w<\osc(v).
\end{equation}
Thus some temptation shortfalls exceed every stock of willpower the
decision maker can reach. Section~\ref{sec:axioms} gives a behavioral
characterization under the additional Sirens Postulate.

The capacity constraint need not exclude any act from a given menu.  For a
particular $y_1$ and stock $w$, all acts may satisfy $\kappa(\mu,y_1)\leq w$, in which case
the entire menu is internally feasible.  More generally, on any
continuation-closed subdomain on which the constraint excludes no act at
any reached node, the representation reduces to
the corresponding recursive unconstrained self-control model.

Given $y_1\in Y_1$ and stock $w$, the internally feasible acts are
\begin{equation}
\label{eq:feasibility}
y_1(w) := \{\mu\in y_1 : \kappa(\mu,y_1)\leq w\}.
\end{equation}
Willpower evolves according to the law of motion
\[
g:[0,\bar w]\times [0,\osc(v)] \to [0,\bar w],
\]
which maps the current stock and the current temptation shortfall into next
period's stock.  The second argument ranges over $[0,\osc(v)]$ because
external control may implement an act whose current shortfall exceeds the
stock available for self-discretion.
The same law of motion $g$ applies under both modes: a particular inherited stock and particular
shortfall give the same successor stock whether implementation is voluntary
or imposed. Hence, whether the decision maker has discretion plays no separate
role in determining next period's stock of willpower. The indices $u$ and $v$ and the discount 
factor are fixed across histories. The law of motion $g$ is general. It permits depletion and
reinforcement, but is not limited to these.

\begin{definition}[Dynamic Willpower Preferences]
\label{defn:DWP}
A preference relation $\succsim$ on $Y$ is a
\emph{finite-capacity dynamic willpower preference} if there exist
continuous indices $u,v:C\to\mR$, with $v$ nonconstant,
a discount factor $\delta\in(0,1)$, stocks $\bar w$ and $w_1$
with $\bar w\geq w_1>0$, and a law of motion
\[
g:[0,\bar w]\times[0,\osc(v)]\to[0,\bar w].
\]
The set of stocks reachable from $w_1$
by finitely many transitions $w'=g(w,\kappa)$, with
$\kappa\in[0,\osc(v)]$, is denoted $\mathcal W$, which satisfies
\begin{equation}\label{eq:reachable}
\bar w=\sup\mathcal W<\osc(v).
\end{equation}

The preference $\succsim$ is represented by
$\bar U(y):=U(y,w_1)$ for some uniformly bounded
$U:Y\times\mathcal W\to\mR$, with external-control and
self-discretion branches $V$ and $W$ given by
\begin{equation}\label{eq:branches}
U(y,w)
=
\begin{cases}
V(y,w), & y\in Y^\ast_1,\\[0.3em]
W(y,w), & y\in Y_1.
\end{cases}
\end{equation}
For every $w\in\mathcal W$, these branches satisfy
\[
V\bigl((y_1,\mu),w\bigr)
=
\mE_\mu\!\left[
u(c)+\delta U\bigl(y',g(w,\kappa(\mu,y_1))\bigr)
\right]
-\kappa(\mu,y_1),
\qquad (y_1,\mu)\in Y^\ast_1,
\]
and
\[
W(y_1,w)
=
\max_{\mu\in y_1(w)}
V\bigl((y_1,\mu),w\bigr),
\qquad y_1\in Y_1.
\]
\end{definition}

\bigskip

Under current external control, the current act is fixed, and the DM is exposed to the temptation shortfall of that act.
Under current self-discretion, the DM may select from $y_1$ only acts with
$\kappa(\mu,y_1)\leq w$ and bears the temptation shortfall $\kappa(\mu,y_1)$
associated with the chosen feasible act as a self-control cost. 



\section{Behavioral characterization and identification}\label{sec:axioms}

We now investigate which behavioral conditions yield the representation in
Section~\ref{sec:model} by identifying its utility and temptation indices, discount factor, willpower state, and updating law.  There are two central difficulties. The first is that giving in to temptation need not
reveal an inability to resist: resistance may be feasible but not worth its
cost. Moreover, current exposure can affect subsequent preferences by
changing the willpower capacity available in later self-discretion problems. The
characterization must distinguish these effects while placing them on a
common cardinal scale. The second difficulty is that limited willpower gives rise to a preference discontinuity that makes it difficult to obtain the recursive utility structure.

Our starting point is the subdomain of perpetual external control problems, under which an external
device fixes the implemented act at every date, including in every
continuation problem. This removes the feasibility aspect of
limited willpower while retaining the surrounding menus and their
associated temptation shortfalls. Since feasibility does not play a role under perpetual external control, the preference discontinuity due to limited willpower does not arise on this subdomain, and thus we can use this subdomain to obtain the recursive utility structure. We therefore impose continuity on this subdomain only.
For problems that allow self-discretion only in the
current period, we use binary menus and diluted temptations to distinguish
unwillingness to resist from inability to resist. Comparisons of continuations
after different controlled temptation exposures identify a sufficient willpower
state and its updating law. We finally connect these comparisons to preferences
on the full recursive domain and establish the characterization under
the Sirens Postulate.

\subsection{Recursive subdomains and exposure histories}
\label{subsec:s5-domains-histories}

We use two benchmark domains that differ only in whether the current act is
externally fixed or left to self-discretion; all subsequent implementation
is under external control. We then construct histories that record the
temptation exposures preceding a continuation problem.

\begin{definition}[Benchmark recursive subdomains]
\label{def:benchmark-domains}
Let $Y^\ast$ denote the \emph{perpetual external control domain}, defined
as the largest recursive subdomain of $Y_1^\ast$ satisfying
\[
Y^\ast
=
\left\{
(y_1,\mu)\in Y_1^\ast:
y_1\in\cK\bigl(\Delta^0(C\times Y^\ast)\bigr),
\ \mu\in y_1
\right\}.
\]
Define its current self-discretion counterpart by
\[
Y^\ast_{-1}
:=
\left\{
y_1\in Y_1:
y_1\in\cK\bigl(\Delta^0(C\times Y^\ast)\bigr)
\right\},
\]
and let
\[
D_1:=Y^\ast\cup Y^\ast_{-1}.
\]
\end{definition}

In $Y^\ast$, at every date the implemented act is fixed and the surrounding
menu is specified. We write $e$ for a typical problem in this domain. A menu
in $Y^\ast_{-1}$ has current self-discretion but has all its continuation problems
in $Y^\ast$. Their union $D_1$ thus consists of problems that have self-discretion in at most the current period. Therefore, $D_1$ permits comparisons between the two current implementation modes without having to worry about future implementation opportunities.

Temptation affects future preferences via both the set of current-consumption
marginals of acts available in the menu and the current-consumption marginal of the act actually implemented. We call such a pair an \emph{exposure pair}. 
Recall that $[\mu]^C$ denotes the current-consumption marginal of an act
$\mu$.

\begin{definition}[Current exposure]\label{def:current-exposure}
For each current menu $y_1\in Y_1$, define its
\emph{current-consumption exposure set} by
\[
M(y_1)
:=
\{[\mu]^C:\mu\in y_1\}
\subseteq\Delta^0(C).
\]
 Let
\[
\cE
:=
\{(M,m):M\in\cK(\Delta^0(C)),\ m\in M\}
\]
be the space of current exposure pairs.  For $y_1\in Y_1$ and
$\mu\in y_1$, define
\[
\gamma(y_1,\mu)
:=
\bigl(M(y_1),[\mu]^C\bigr)\in\cE.
\]
\end{definition}

The pair $\gamma(y_1,\mu)$ records the exposure associated with implementing
$\mu$ from $y_1$, under either mode of implementation.\footnote{Marginalization
is continuous and preserves finite support, so $M(y_1)$ is compact and
$\gamma(y_1,\mu)\in\cE$.} It retains the current-consumption environment and
the implemented current marginal, but not the continuation components of
unimplemented acts in the menu. We build histories from these exposure records.


\begin{definition}[Exposure histories]\label{def:exposure-histories}
Let $\cE^0:=\{\emptyset\}$, where $\emptyset$ denotes the empty history.
For $n\geq 1$, define the set of feasible exposure histories of length $n$ by $\cE^n:=\{h=(\gamma_1,\ldots,\gamma_n)\mid \gamma_i\in\cE \textrm{ for all } i\}$. Let
\[
H:=\bigcup_{n\geq0}\cE^n.
\]
For $h=(\gamma_1,\ldots,\gamma_n)\in H$ and $\gamma\in\cE$, write
\[
h\circ\gamma
:=
(\gamma_1,\ldots,\gamma_n,\gamma)
\]
for the history obtained by appending $\gamma$, with
$\emptyset\circ\gamma:=(\gamma)$.
\end{definition}

\begin{remark}\label{rem:exposure-history-role}
A history records the sequence of current exposure sets and implemented
current-consumption marginals.  The axioms below determine when continuation
preferences depend on past problems only through this exposure history.
\end{remark}

To compare continuations after a given history, we embed the recorded
exposures in recursive problems under external control.

\begin{definition}[Exposure and history attachment]
\label{def:exposure-attachment}
For $m\in\Delta^0(C)$ and $y\in Y$, write
$m\otimes y\in\Delta^0(C\times Y)$ for the product probability measure on
$C\times Y$ under which current consumption is distributed according to $m$
and the continuation is $y$ for sure.  When $m$ is degenerate at $c\in C$,
this is the act denoted $(c,y)$.
\noindent For an exposure pair $\gamma=(M,m)\in\cE$ and continuation $y\in Y$, define the problem 
\[
\gamma\cdot y
:=
\left(
\{m'\otimes y:m'\in M\},
\ m\otimes y
\right).
\]
For a history $h\in H$, define its attachment to the problem $y$ recursively by
\[
\emptyset\cdot y:=y
\qquad \textrm{and} \qquad
(h\circ\gamma)\cdot y:=h\cdot(\gamma\cdot y).
\]
\end{definition}

In $\gamma\cdot y$, every act leads to the same continuation $y$, while the
exposure set is $M$ and the implemented marginal is $m$. The problem
$h\cdot y$ places the recorded sequence of exposures before $y$.\footnote{Each
$m'\otimes y$ has finite support, and the map $m'\mapsto m'\otimes y$ is
continuous, so the attached menu is compact. Thus $h\cdot y\in Y$, and
$h\cdot y\in Y^\ast$ whenever $y\in Y^\ast$.} Holding that sequence fixed
allows us to recover preferences over continuations at the end of the
history from the primitive preference on $Y$.

\begin{definition}[Continuation preference after a history]
\label{def:history-continuation-preference}
For each $h\in H$, define the relation $\succsim^h$ on $Y$ by setting
\[
y\succsim^h \hat y \quad \Longleftrightarrow \quad h\cdot y\succsim h\cdot \hat y \,.
\]
\end{definition}
\noindent Thus $\succsim^h$ is induced by the primitive preference $\succsim$; in
particular, $\succsim^\emptyset\,=\,\succsim$.

\subsection{Perpetual external control}
\label{subsec:s5-EC-benchmark}

The first five axioms restrict the primitive preference on the perpetual external
control domain $Y^\ast$.
Stationarity under Perpetual External Control
(Axiom~\ref{ax:inv_no_choice} below) extends this common ranking to every
history.\footnote{\citet{GP2004} distinguish independence on singleton menus
(Axiom~4) from the stronger independence condition on mixtures of menus
(Axiom~$4^\ast$). Our Independence is the counterpart of the latter for
menu--implemented-act pairs. Continuity has the closed-contour form of
their Axiom~2, restricted here to the perpetual external-control domain.}
The mixtures used in these conditions combine current menus and
implemented acts componentwise. For
$y=(y_1,\mu)$ and $\hat y=(\hat y_1,\hat \mu)$ in $Y^\ast$, define their componentwise
mixture by
\[
\alpha y+(1-\alpha)\hat y
:=
\bigl(\alpha y_1+(1-\alpha)\hat y_1,
       \alpha\mu+(1-\alpha)\hat \mu\bigr),
\]
where
\[
\alpha y_1+(1-\alpha)\hat y_1
:=
\{\alpha\nu+(1-\alpha)\hat \nu:
  \nu\in y_1,\ \hat \nu\in \hat y_1\}.
\]
The mixture remains in $Y^\ast$.\footnote{For nonconvex menus this operation
need not be idempotent. The Appendix therefore derives the affine
representation first on convex polytope menus. Topological statements use
the relative topology inherited from the recursive completion.}

\begin{axiom}[Independence]\label{ax:EC1}
For any
$(y_1,\mu),(\tilde y_1,\nu),(\widehat y_1,\widehat\mu)\in Y^\ast$ and any
$\alpha\in(0,1)$,
\[
\begin{aligned}
(y_1,\mu)\succsim(\tilde y_1,\nu)
\quad\Longleftrightarrow\quad
&\bigl(\alpha y_1+(1-\alpha)\widehat y_1,
        \alpha\mu+(1-\alpha)\widehat\mu\bigr)\\
&\succsim
\bigl(\alpha \tilde y_1+(1-\alpha)\widehat y_1,
        \alpha\nu+(1-\alpha)\widehat\mu\bigr).
\end{aligned}
\]
\end{axiom}

\begin{axiom}[Continuity]\label{ax:EC2}
For every $e\in Y^\ast$, the sets
\[
\{\hat e\in Y^\ast:\hat e\succsim e\}
\qquad\text{and}\qquad
\{\hat e\in Y^\ast:e\succsim \hat e\}
\]
are closed in $Y^\ast$.
\end{axiom}

\begin{axiom}[Costly Temptation]\label{ax:EC3}
For any
$(y_1,\mu),(\hat y_1,\mu)\in Y^\ast$,
\[
(y_1,\mu)\succsim(\hat y_1,\mu)
\quad\Longrightarrow\quad
(y_1\cup  \hat y_1,\mu)\sim(\hat y_1,\mu).
\]
\end{axiom}

Holding the implemented act fixed, Axiom \ref{ax:EC3} requires the union of
two menus to be indifferent to the weakly less preferred menu. It captures the idea
that the cost of temptation is determined by the most tempting available
alternative.\footnote{Set Betweenness in \citet[Axiom~3]{GP2004} allows the
union to rank between the original menus. Here the implemented act is held
fixed, so enlarging the menu changes temptation exposure without providing
an opportunity to choose a different act.}

The next three axioms adapt the separability, timing and stationarity
restrictions of \citet{GP2004} to the perpetual external-control
benchmark.\footnote{Our Axioms \ref{ax:tail_time} and \ref{ax:common_tail} are counterparts of their Axioms~7 and~5, respectively. Our Axiom \ref{ax:inv_no_choice} includes the counterpart of their Axiom~6 obtained by prefixing a common current consumption, and additionally requires rankings on the perpetual external-control domain to be invariant to arbitrary past exposure histories.}
We first require that, with current consumption fixed, the timing of
uncertainty about the external-control continuation problem does not matter.

\begin{axiom}[Indifference to Timing]\label{ax:tail_time}
For each $c\in C$, every pair of external-control continuation
problems $e',\hat e'\in Y^\ast$, and every $\alpha\in(0,1)$,
\[
\begin{aligned}
&\bigl(\{\alpha(c,e')+(1-\alpha)(c,\hat e')\},
       \alpha(c,e')+(1-\alpha)(c,\hat e')\bigr)\\
&\qquad\sim
\bigl(\{(c,\alpha e'+(1-\alpha)\hat e')\},
       (c,\alpha e'+(1-\alpha)\hat e')\bigr).
\end{aligned}
\]
\end{axiom}

We next rule out any effect on preferences from exchanging the continuation problem 
assigned to two equally likely current-consumption outcomes. Each problem
has a singleton menu, so the implemented act has zero temptation shortfall.

\begin{axiom}[Zero-Shortfall Separability]\label{ax:common_tail}
For any two $c,\tilde c\in C$, any two continuation problems
$e',\tilde e'\in Y^\ast$,
\[
\begin{aligned}
&\left(
\left\{
\tfrac{1}{2}(c,e')+\tfrac{1}{2}(\tilde c,\tilde e')
\right\},
\tfrac{1}{2}(c,e')+\tfrac{1}{2}(\tilde c,\tilde e')
\right)\\
&\qquad\sim
\left(
\left\{
\tfrac{1}{2}(\tilde c,e')+\tfrac{1}{2}(c,\tilde e')
\right\},
\tfrac{1}{2}(\tilde c,e')+\tfrac{1}{2}(c,\tilde e')
\right).
\end{aligned}
\]
\end{axiom}

Finally, we require past exposure to leave rankings unchanged when all
subsequent acts are externally fixed. It is reasonable because inherited willpower matters only through
constraints on self-discretion, which are absent on this subdomain.

\begin{axiom}[Stationarity under Perpetual External Control]\label{ax:inv_no_choice}
For every history $h\in H$, 
$\succsim^h \,=\, \succsim$ on $Y^\ast$.
\end{axiom}

Although rankings on the perpetual external control domain do not depend on past exposure,
current temptation remains costly. Calibrating these rankings requires
comparisons with self-discretion, so we next introduce behavioral tests for
resistance of temptation and feasibility.

\subsection{Revealed willpower and feasibility}
\label{subsec:s5-revealed-willpower}

Binary self-discretion menus in $Y^\ast_{-1}$ can be used to distinguish temptations that
the DM is able to resist from those that overturn the intended act.  Their acts have
continuations in $Y^\ast$, so all future implementation remains under
external control.  These comparisons therefore isolate the current
willpower cutoff while preserving the recursive value of the continuation.

\begin{definition}[Binary temptation and willpower]
\label{def:binary-temptation}
Fix $h\in H$ and $\mu\in\Delta^0(C\times Y^\ast)$.  Define
\[
\mathcal T^h(\mu)
:=
\left\{
\nu\in\Delta^0(C\times Y^\ast):
\{\mu\}\succ^h\{\mu,\nu\}\sim^h\{\nu\}
\right\},
\]
\[
\mathcal S^h(\mu)
:=
\left\{
\nu\in\Delta^0(C\times Y^\ast):
\{\mu\}\succ^h\{\mu,\nu\}\succ^h\{\nu\}
\right\},
\]
and
\[
\mathcal I^h(\mu)
:=
\left\{
\nu\in\mathcal T^h(\mu):
\alpha\nu+(1-\alpha)\mu\in\mathcal S^h(\mu)
\text{ for some }\alpha\in(0,1)
\right\}.
\]
\end{definition}

The set $\mathcal T^h(\mu)$ consists of tempting alternatives to which the
decision maker gives in rather than sticking with $\mu$.  Giving in may
reflect either unwillingness to bear the cost of resistance or insufficient
willpower.  The set $\mathcal S^h(\mu)$ consists of tempting acts for which the DM has sufficient willpower to exercise self-control and choose $\mu$. Hence the DM has both willingness and sufficient willpower to resist the temptation.

The set $\mathcal I^h(\mu)$ distinguishes insufficient willpower from unwillingness to resist.  Its definition follows the dilution logic of \citet{LGH2020}. The convex combination of $\nu$ and $\mu$ is a dilution of the tempting act $\nu$, since it is closer to the intended act $\mu$. In the
representation, diluting $\nu$ toward $\mu$ scales both its temptation
advantage and its disadvantage in normative singleton value by the same factor
$\alpha$.  Dilution therefore preserves the incentive to resist temptation while reducing the required capacity.  If a dilution
is resisted although the original temptation overturns $\mu$, the original
failure reveals insufficient willpower.  

\begin{definition}[Revealed regimes]\label{def:depleted}
A history $h\in H$ is \emph{depleted} if
\[
\mathcal S^h(\mu)=\emptyset
\qquad
\text{for every }\mu\in\Delta^0(C\times Y^\ast).
\]
It is \emph{interior} if
$\mathcal I^h(\mu)\neq\emptyset$ for some
$\mu\in\Delta^0(C\times Y^\ast)$.
\end{definition}

In the characterization below, we require \emph{initial interiority}, i.e.\ that the
empty history is interior, so
\[
\mathcal I^{\emptyset}(\mu)\neq\emptyset
\qquad\text{for some }\mu\in\Delta^0(C\times Y^\ast).
\]
That is, initially, some temptation overturns an act even though a
dilution of that temptation is resisted.

An interior history is not depleted, because the definition of the insufficient willpower set $\mathcal I^h(\mu)$ includes existence of a
resisted dilution.  The following condition makes the two cases exhaustive. 

\begin{namedbehavioralcondition}{Sirens Postulate}
\label{cond:sirens}
There exist $\mu,\nu\in\Delta^0(C\times Y^\ast)$ and
$\alpha\in(0,1)$ such that
every nondepleted history $h\in H$ satisfies
\begin{equation}\label{eq:sirensdef}
\alpha \nu +(1-\alpha)\mu\in\mathcal I^h(\mu).
\end{equation}
\end{namedbehavioralcondition}

The Sirens Postulate makes every nondepleted history interior. It assumes
a common temptation that exceeds willpower capacity at every such history even
though resistance would be worthwhile if feasible. The common pair $\mu,\nu$ and
the restriction $\alpha<1$ yield the uniform finite-capacity bound
established below.

We next use the binary resistance comparisons in Definition \ref{def:binary-temptation} to define revealed feasibility
on arbitrary current menus. To do so, we compare current exposure pairs while
holding the continuation problem fixed. Fix a perpetual external-control problem
$e^\circ\in Y^\ast$.

\begin{definition}[No greater exposure order]
\label{def:revealed-exposure-order}
Define the no greater exposure order $\unlhd^h$ on $\cE$ as follows: 
For $\gamma=(M,m),\tilde \gamma=(\tilde M,\tilde m)\in\cE$,
 $\gamma\unlhd^h\tilde \gamma$ if
\begin{equation}
\label{eq:revealed-exposure-order}
\tfrac12\bigl(\gamma\cdot e^\circ\bigr)
+\tfrac12\bigl(\{\tilde m\otimes e^\circ\},\tilde m\otimes e^\circ\bigr)\
\succsim^h
\tfrac12\bigl(\tilde \gamma\cdot e^\circ\bigr)
+\tfrac12\bigl(\{m\otimes e^\circ\},m\otimes e^\circ\bigr).
\end{equation}
Write $\gamma\asymp^h\tilde\gamma$ if both
$\gamma\unlhd^h\tilde\gamma$ and $\tilde\gamma\unlhd^h\gamma$ hold. 
\end{definition}

We read $\gamma\unlhd^h\tilde\gamma$ as saying that $\gamma$ involves no greater
temptation exposure than $\tilde\gamma$. Both sides of
\eqref{eq:revealed-exposure-order} implement the same act,
$\bigl(\tfrac12m+\tfrac12 \tilde m\bigr)\otimes e^\circ$. The singleton
cross-pairings thus compare menu effects while holding the implemented
consumption and continuation fixed. In the representation, these will be
comparisons of temptation shortfalls.

For $a,b\in\Delta^0(C\times Y^\ast)$, write
\begin{equation}
\label{eq:binary-exposure-pair}
\gamma_{a,b}
:=
\bigl(\{[a]^C,[b]^C\},[a]^C\bigr)\in\cE
\end{equation}
for the exposure generated by implementing act $a$ against the binary menu
$\{a,b\}$.

\begin{definition}[Revealed feasibility]
\label{def:revealed-feasibility}
\leavevmode\par
Fix a history $h\in H$ and a current self-discretion problem $y_1\in Y_1$.
The \emph{revealed feasible set at $h$}, denoted
$\mathcal F^h(y_1)\subseteq y_1$, is defined as follows.
\begin{enumerate}
\item[(i)] \emph{Interior history.} If $h$ is interior, then, for every
$\mu\in y_1$,
\begin{equation}
\label{eq:revealed-feasibility-interior}
\begin{aligned}
\mu\in\mathcal F^h(y_1)
&\quad\Longleftrightarrow\quad
\exists\,a,b\in \Delta^0(C\times Y^\ast)
\ \text{such that}\\
&\qquad b\in\mathcal S^h(a)
\ \text{and}\ 
\gamma(y_1,\mu)\unlhd^h\gamma_{a,b}.
\end{aligned}
\end{equation}

\item[(ii)] \emph{Depleted history.} If $h$ is depleted, then, for every
$\mu\in y_1$,
\begin{equation}
\label{eq:revealed-feasibility-depleted}
\mu\in\mathcal F^h(y_1)
\quad\Longleftrightarrow\quad
\gamma(y_1,\mu)\cdot e^\circ
\sim^h
\bigl(\{[\mu]^C\otimes e^\circ\},[\mu]^C\otimes e^\circ\bigr).
\end{equation}
\end{enumerate}
\end{definition}

At an interior history, an act is revealed feasible if its exposure is no
greater than that of some resisted binary pair. At a depleted history, an act is revealed feasible if its
exposure is equivalent to the exposure from implementing the act from a singleton menu. We will show that
this definition generates the willpower constraint in Section~\ref{sec:model}
and is independent of the reference continuation problem.

\subsection{The revealed state and its transition}
\label{subsec:s5-state-axioms}

We now use the binary tests to compare the willpower capacity inherited from different
histories. If two histories are both depleted, or reveal the same nonempty
set of insufficient-willpower temptations for a common anchor act, we require
them to induce the same preference over all continuation problems.

\begin{axiom}[Insufficient Willpower Identification]\label{ax:state_sufficient}
Fix histories $h,h'\in H$.  Suppose either that both histories are depleted,
or that there exists $\mu\in\Delta^0(C\times Y^\ast)$ such that
\[
\emptyset\neq\mathcal I^h(\mu)=\mathcal I^{h'}(\mu).
\]
Then
\[
\succsim^h\,=\,\succsim^{h'}
\qquad\text{on }Y.
\]
\end{axiom}

Axiom \ref{ax:state_sufficient} makes agreement in the binary tests used in Definition \ref{def:binary-temptation} 
informative about the entire continuation preference, rather than only
about resistance to the particular temptations used in the tests. The Sirens Postulate provides a common anchor for which every nondepleted history reveals
insufficient willpower. 

We next restrict how current exposure affects the continuation preference.
Let $[\mu]^{Y^\ast}$ denote the $Y^\ast$-marginal of
$\mu\in\Delta^0(C\times Y^\ast)$, that is, the marginal over continuation problems. The following comparison holds
continuation distributions fixed and uses singleton cross-pairings to
compare the effects of two current exposures. Recall that $(\{\mu\},\mu)$ is a singleton-menu external control problem.

\begin{axiom}[Shortfall-Based Updating]\label{ax:markov}
Let $h,\tilde h\in H$ satisfy $\succsim^h=\succsim^{\tilde h}$. For any two
external-control episodes $(y_1,\mu),(\tilde y_1,\tilde\mu)\in Y^\ast$, suppose that
\[
[\mu]^{Y^\ast}=[\tilde \mu]^{Y^\ast},
\]
and that the following indifference holds under the common preference: 
\[
\frac12(y_1,\mu)+\frac12(\{\tilde\mu\},\tilde\mu)
\sim^h
\frac12(\tilde y_1,\tilde\mu)+\frac12(\{\mu\},\mu).
\]
Then the induced continuation preferences satisfy
\[
\succsim^{\,h\circ\gamma(y_1,\mu)}
=
\succsim^{\,\tilde h\circ\gamma(\tilde y_1,\tilde\mu)}.
\]
\end{axiom}

In the representation of Section~\ref{sec:model}, singleton-menu episodes
have zero shortfall. The cross-pairings cancel the implemented-act values,
so the indifference shows equality of shortfalls. The axiom requires equal
current preferences and equal shortfalls to lead to equal successor
preferences. Because these comparisons use external implementations, they
also restrict the effects of exposures that could not be chosen under
self-discretion. This is essential for identifying updating beyond the
current capacity constraint.

\subsection{Self-discretion and recursive substitution}
\label{subsec:s5-bridge-axioms}

We connect self-discretion with external control by comparing a self-discretion problem with its corresponding external control problem that implements its revealed-feasible act. These comparisons apply on
the full recursive domain. We first require that there exists an act, such that when 
the menu is unchanged, the decision maker is indifferent between self-discretion and external implementation of that act. A natural candidate for such act is the act the DM would choose on his own.

\begin{axiom}[External-Control Attainment]\label{ax:external_control_attainment}
For every history $h\in H$ and every current self-discretion problem
$y_1\in Y_1$, there exists $\mu^\circ\in\mathcal F^h(y_1)$ such that
\[
y_1\sim^h (y_1,\mu^\circ).
\]
\end{axiom}

We also impose that fixing any revealed-feasible act from the same menu must also leave the
decision maker no better off than under self-discretion. With the restriction to feasible acts, external control can either implement the act the DM would have chosen, which should be equivalent, or an act that wouldn't be chosen, which is worse.

\begin{axiom}[No Benefit from External Control for Feasible Acts]
\label{ax:no_benefit_external_control}
\leavevmode\par
For every history $h\in H$, every current self-discretion problem
$y_1\in Y_1$, and every $\mu\in y_1$,
\[
\mu\in\mathcal F^h(y_1)
\quad\Longrightarrow\quad
y_1\succsim^h (y_1,\mu).
\]
\end{axiom}

Together, Axioms \ref{ax:external_control_attainment} and \ref{ax:no_benefit_external_control} give indifference between self-discretion and the best
revealed-feasible external implementation, taking account of both current
payoffs and continuation problems. External Control Attainment is imposed directly
because updating may be discontinuous. The conditions extend the
external-control comparisons in \citet{LG2025} to recursive problems.

To carry valuation beyond $Y^\ast$, we next specify how the
surrounding menu and the implemented act's continuation problems enter preferences.
Changing the continuation components of unimplemented acts should not affect
preferences when the current exposure set and the implemented act remain
fixed. In other words, conditional on the implemented act, the surrounding menu matters only through its current exposure set. This expresses
the same economic restriction on temptation as Temptation by Immediate
Consumption in \citet[Axiom~8]{GP2004}: temptation depends only on current
consumption.\footnote{They formulate this restriction through binary
self-discretion comparisons. Here external control fixes the implemented
act directly, and the condition applies to arbitrary current menus.}

\begin{axiom}[Temptation Is Current]
\label{ax:exposure_sufficiency}
For every history $h\in H$, every pair of menus $y_1,\widehat y_1\in Y_1$,
and every act $\mu\in y_1\cap\widehat y_1$,

\[
M(\widehat y_1)=M(y_1)
\quad\Longrightarrow\quad
(y_1,\mu)\sim^h(\widehat y_1,\mu).
\]
\end{axiom}

We next consider how continuation problems affect preferences. Replacing one
continuation problem by a
weakly preferred one, holding current consumption and all other outcomes
unchanged, must weakly improve the current problem. Crucially, the
continuation comparison uses the preference after the current exposure.

\begin{axiom}[Continuation Dominance]
\label{ax:fixed_exposure_continuation_invariance}
Fix a history $h\in H$, a menu $y_1\in Y_1$, an act
$\nu\in\Delta^0(C\times Y)$, consumption--continuation problem pairs
$(c,\widehat y'),(c,\widetilde y')\in C\times Y$, and $\alpha\in(0,1]$.  Let
\[
\hat \mu:=\alpha(c,\widehat y')+(1-\alpha)\nu,
\qquad \textrm{and} \qquad
\tilde \mu:=\alpha(c,\widetilde y')+(1-\alpha)\nu,
\]
and let $\gamma^\circ:=\gamma(y_1\cup\{\hat \mu\},\hat \mu)=\gamma(y_1\cup\{\tilde \mu\},\tilde \mu)$.  If
\[
\widehat y'\succsim^{h\circ\gamma^\circ}\widetilde y',
\]
then
\[
\bigl(y_1\cup\{\hat \mu\},\hat \mu\bigr)
\ \succsim^h\
\bigl(y_1\cup\{\tilde \mu\},\tilde \mu\bigr).
\]
\end{axiom}

The two acts have the same current-consumption marginal, so the replacement
leaves the realized exposure $\gamma^\circ$ and successor history
$h\circ\gamma^\circ$ unchanged. When the continuations are indifferent at
that history, applying the axiom in both directions gives indifference
between the current problems. Finite support allows these replacements
to be made one continuation at a time.

Together with Axiom \ref{ax:exposure_sufficiency} (Temptation Is Current), Axiom \ref{ax:fixed_exposure_continuation_invariance} permits replacement of an
implemented act's continuation problems by indifferent perpetual-control problems.
Our proof uses these substitutions to establish the representation when
self-discretion occurs only within a finite initial segment
(Lemma~\ref{lem:finite-depth}). In the resulting recursion, a given act
implemented from the same menu at the same current stock has the same
continuation consequences under either implementation mode: updating
depends only on its temptation shortfall.

\subsection{From finite depth to the infinite horizon}
\label{subsec:s5-horizon}

Our last axiom serves to extend these comparisons to problems with self-discretion at arbitrarily
late dates. 
Let $\pi_n$ denote the depth-$n$ truncation of a problem. Thus, $\pi_n(y)=\pi_n(y')$ means that the two recursive
decision problems agree through date $n$, although their subsequent
continuations may differ. This is defined formally in the
Appendix. 

\begin{axiom}[Continuity at Infinity]
\label{ax:continuity_at_infinity}
For every history $h\in H$ and all $y,z\in Y$, if there are sequences
$(y_n)_{n\ge1}$ and $(z_n)_{n\ge1}$ with
$\pi_n(y_n)=\pi_n(y)$ and $\pi_n(z_n)=\pi_n(z)$ for
every $n$, and $y_n\succsim^h z_n$ for every $n$,
then $y\succsim^h z$.
\end{axiom}

Equivalently, if $y\succ^h z$, there is a finite date $n$ such that
the strict preference is preserved under any changes to either problem after date $n$.\footnote{In \citet{GP2004}, 
this property follows from continuity on the full domain. Here a change in the current menu 
can move an act across the willpower cutoff, so we require continuity on the full domain only
with respect to changes confined to increasingly distant dates.}

\subsection{Representation theorem}
\label{subsec:s5-theorem}
We impose completeness and transitivity of $\succsim$ as well as the Sirens Postulate as maintained assumptions. We also assume that the initial history is interior. 
Before we state our representation result, recall the expectation convention of Section~\ref{sec:model}. For any current menu $y_1$ and $\mu\in y_1$, the
temptation shortfall is
\[
\kappa(\mu,y_1)
=
\max_{\nu\in y_1}\mE_\nu[v(c)]-\mE_\mu[v(c)].
\]

Define the willpower capacity measure at an interior history $h$ by
the supremum of the shortfalls resisted in binary comparisons:
\[
w^h
:=
\sup_{\substack{a,b\in\Delta^0(C\times Y^\ast)\\
                 b\in\mathcal S^h(a)}}\kappa(a,\{a,b\}).
\]
At a depleted history, set $w^h=0$. The Sirens Postulate makes these cases exhaustive.

\begin{theorem}[Dynamic Willpower Representation]
\label{thm:DWP-representation}
Let $\succsim$ be a complete and transitive preference relation on $Y$, let
$(\succsim^h)_{h\in H}$ be the induced family of continuation preferences,
and suppose the Sirens Postulate holds.  The following are equivalent.

\begin{enumerate}
\item[(i)] The primitive preference $\succsim$ satisfies
Axioms~\ref{ax:EC1}--\ref{ax:common_tail} on $Y^\ast$, the family
$(\succsim^h)_{h\in H}$ satisfies
Axioms~\ref{ax:inv_no_choice}--\ref{ax:continuity_at_infinity}, and the empty (initial)
history is interior.

\item[(ii)] The preference relation $\succsim$ is a
finite-capacity dynamic willpower preference as in
Definition~\ref{defn:DWP}.

\end{enumerate}

Moreover, the representation is unique in the following sense.  The discount
factor $\delta$ is unique.  If
$(u,v,w_1,g,\mathcal W)$ and $(\tilde u,\tilde v,\tilde w_1,\tilde g,\tilde{\mathcal W})$ are two
representations satisfying Definition~\ref{defn:DWP}, then there exist
$a>0$ and $b,d\in\mR$ such that
\[
\tilde u=au+b,
\qquad
\tilde v=av+d.
\]
The revealed willpower stocks and shortfalls use the same scale, where $w^h$ denotes the
willpower stock revealed after exposure history $h$:
\[
\tilde w^{h}=a w^h,
\qquad
\tilde{\mathcal W}=a\mathcal W,
\qquad
\tilde w_1=aw_1,
\qquad
\tilde{\bar w}=a\bar w.
\]
On the reachable domain,
\[
\tilde g(aw,a\kappa)=a g(w,\kappa)
\qquad
\text{for every }(w,\kappa)\in
\mathcal W\times[0,\osc(v)].
\]
The branch-specific value functions $V$ and $W$ are unique up to the
affine normalization induced by $u$ and $v$.
\end{theorem}

The strict inequality $\bar w<\osc(v)$ ensures that some temptation
shortfalls exceed every reachable stock. The Sirens Postulate additionally requires a
common temptation for which self-control would be strictly preferred if
feasible.\footnote{For $\mu\in\Delta^0(C\times Y^\ast)$, write
$r(\mu):=\mE_\mu[u(c)+\delta V^\ast(e)]$ for its singleton value under
perpetual external control and $t(\mu):=\mE_\mu[v(c)]$ for its temptation
value. The Sirens Postulate requires acts $\mu,\nu$ and $\alpha\in(0,1)$ such that
\[
\alpha[r(\mu)-r(\nu)]>\alpha[t(\nu)-t(\mu)]>w
\qquad\text{for every }w\in\mathcal W.
\]
The diluted pair's singleton-value advantage from self-control therefore
exceeds its temptation cost, which in turn exceeds every reachable stock.}
The theorem characterizes the members of the family in
Definition~\ref{defn:DWP} that satisfy this additional restriction.
Positive initial willpower stock and the Sirens Postulate also imply initial interiority in the
converse direction (Lemma~\ref{lem:converse-calculus}). 

On any continuation-closed subdomain on which the willpower capacity constraint remains
slack at every reached node, the recursive preference reduces to the
corresponding unconstrained self-control model.

The proof is given in the Appendix. The following five steps explain how
the representation and the axioms fit together.

\begin{enumerate}[label=\textup{(\arabic*)},leftmargin=2.4em]
\item \emph{Perpetual external control valuation and calibration.}
Axioms~\ref{ax:EC1}--\ref{ax:EC3} first yield an act-level representation on
external-control problems.  Together with those axioms, initial
interiority and
Axioms~\ref{ax:external_control_attainment}--\ref{ax:no_benefit_external_control}
provide equivalence of singleton self-discretion problems and the corresponding singleton external control problems, as well as nondegeneracy
(Lemma~\ref{lem:initial-tail-nondegeneracy}).  With this singleton calibration, Lemma~\ref{lem:tail-identification} uses
Axioms~\ref{ax:EC1}--\ref{ax:inv_no_choice} and
\ref{ax:external_control_attainment}--\ref{ax:exposure_sufficiency},
together with initial interiority, to yield the common recursion on $Y^\ast$
with history invariant continuous $u:C\to\mathbb R$, continuous nonconstant $v:C\to\mathbb R$, $\delta\in(0,1)$, and bounded continuous $V^\ast:Y^\ast\to\mathbb R$, where the function $V^\ast$ represents $\succsim^h$ on $Y^\ast$ for every $h$ and satisfies
\[V^\ast(y_1,\mu)=\mE_\mu\!\left[u(c)+\delta V^\ast(e)\right]-\kappa(\mu,y_1).\]

\item \emph{Willpower and feasibility.}
The perpetual external control benchmark turns the exposure comparisons into comparisons
of shortfalls, independent of both the history and the reference
continuation (Lemma~\ref{lem:exposure-order}). Axioms \ref{ax:external_control_attainment} and \ref{ax:no_benefit_external_control} give exact feasibility on
every current menu $y_1$ (Proposition~\ref{prop:feasibility-exactness}):
\[
\mathcal F^h(y_1)
=\{\mu\in y_1:\kappa(\mu,y_1)\leq w^h\}.
\]
At an interior history, the resisted shortfalls form the interval
$(0,w^h]$. Inclusion of the endpoint follows from
Axioms~\ref{ax:external_control_attainment} and
\ref{ax:no_benefit_external_control}, which together require a best revealed-feasible implementation.
Axioms~\ref{ax:external_control_attainment} and
\ref{ax:no_benefit_external_control} thus establish the closed capacity constraint as well as the
existence of a maximizing act. The Sirens Postulate bounds the revealed stocks uniformly
below $\osc(v)$, and Axioms~\ref{ax:external_control_attainment} and
\ref{ax:no_benefit_external_control} give the self-discretion
benchmark (Proposition~\ref{prop:SD-benchmark}).

\item \emph{State and transition.}
Histories with the same positive willpower capacity have the same nonempty
insufficient-willpower set given the common Sirens Postulate anchor. Histories with zero
cutoff are depleted. Axiom~\ref{ax:state_sufficient} therefore gives the
same continuation preference at equal willpower capacity. Conversely, identical
continuation preferences reveal the same cutoff. Thus
\[
w^h=w^{\tilde h}
\quad\Longleftrightarrow\quad
\succsim^h=\succsim^{\tilde h}\quad\text{on }Y.
\]
Hence, the scalar willpower stock is sufficient for continuation preferences. The
cancellation comparison in Axiom~\ref{ax:markov} then makes the successor willpower 
stock depend only on the current stock and the shortfall. With
$\mathcal W=\{w^h:h\in H\}$, this identifies a function
\[
g:\mathcal W\times[0,\osc(v)]\longrightarrow\mathcal W,
\qquad
g\bigl(w^h,\kappa(\mu,y_1)\bigr)
=w^{h\circ\gamma(y_1,\mu)}.
\]
To generate any shortfall in $[0,\osc(v)]$, we retain an act with maximal
temptation in the menu and implement a mixture of consumption outcomes
attaining the minimum and maximum of $v$, with a common perpetual
external-control continuation. Varying the mixture weight spans the full
shortfall interval. Each such episode is admissible under external control,
even when its shortfall exceeds the current stock. The successor preference
identifies the stock reached after that exposure. Reachability therefore
includes every finite exposure history, including externally controlled
exposures. Updating is identified on this entire reachable domain, but not
at states outside $\mathcal W$
(Proposition~\ref{prop:state-transition}).

\item \emph{Full recursion.}
We use the already established parts and the continuation
substitutions permitted by Axioms~\ref{ax:exposure_sufficiency} and
\ref{ax:fixed_exposure_continuation_invariance} to show that the value function
represents the primitive preferences at finite depth
(Lemma~\ref{lem:finite-depth}).
Axiom~\ref{ax:continuity_at_infinity} extends this
representation to the full infinite-horizon domain.  Common benchmark
values align the cardinal values at histories with the same revealed stock.  

\item \emph{Converse and uniqueness.}
The recursive representation under the Sirens Postulate implies the axioms (Proposition~\ref{prop:converse}). Positive
initial stock together with the Sirens Postulate implies initial interiority
(Lemma~\ref{lem:converse-calculus}).
The external-control benchmark identifies the common cardinal scale
of utility and temptation, and comparisons of delayed benchmark
continuations identify the discount factor.  The revealed cutoffs identify
willpower and shortfalls on that same scale. Successor preferences identify
updating on the reachable domain described in step~(3), giving the
transformation rule in the theorem without restricting its values at
unreachable current states.
\end{enumerate}

The characterization places valuation and capacity on a common cardinal
scale and identifies updating at reachable states, while leaving its
functional form open. We now study two specifications of the updating law.
Section~\ref{sec:exercise} examines how temptation exposure during exercise
and childhood training can build willpower or undermine future autonomy.
Section~\ref{sec:saving} studies how depletion and replenishment constrain
sustainable saving.

\section{Exercise, autonomy, and childhood training}\label{sec:exercise}
\label{sec:microapp}

Depending on the accompanying temptation exposure, requiring exercise during
childhood can build or undermine the willpower needed to exercise independently
in adulthood. We consider a parent who seeks to cultivate healthy habits that
the child can sustain independently after control ends. To this end, we assume the parent maximizes
the child's discounted lifetime welfare, including the temptation costs
experienced during childhood.

The child benefits from exercise but finds rest tempting. Exposure to
temptation today affects the capacity for self-control tomorrow. Under
the updating law proposed here, too little exposure lets willpower
depreciate, suitable exposure can build it, and excessive exposure can
destroy it.

We compare a parent who fixes exercise while rest remains the tempting
alternative with one who can also redesign the temptation environment.
The latter can prescribe the same exercise with different amounts of
exposure, and hence different consequences for later autonomy. We begin
with autonomous exercise to establish what the individual can sustain
without parental intervention.

\subsection{Autonomous exercise choice}
\label{sec:microapp-autonomous}

Let $C=[0,1]$, where $\ell$ is current exercise intensity, and take
\[
u(\ell)=b\ell,
\qquad v(\ell)=1-\ell,
\qquad b>1.
\]
Exercise is beneficial, but rest is the most tempting alternative. Let
$\bar w\in(0,1)$ be the capacity cap and $w_1\in(0,\bar w]$ the initial
stock. The response to temptation exposure is
\[
f(\kappa):=\frac{\kappa^\sigma}
{\kappa^\sigma+\zeta(1-\kappa)^\sigma},
\qquad \kappa\in[0,1],
\]
where $\sigma>1$ and $\zeta>0$. This function is continuous and strictly
increasing, with $f(0)=0$ and $f(1)=1$. Willpower evolves according to
\begin{equation}
\label{eq:micro-g-training}
g(w,\kappa)=
\begin{cases}
\min\{\bar w,\rho w+(1-\rho)f(\kappa)\},&\kappa\leq\lambda w,\\[0.6ex]
0,&\kappa>\lambda w,
\end{cases}
\end{equation}
for $w\in[0,\bar w]$ and $\kappa\in[0,1]=[0,\osc(v)]$, with
$\rho\in[0,1)$ and $\lambda>1$.
Exposure up to $\lambda w$ is \emph{safe} in the sense that it avoids
overload, although it need not maintain or increase the stock. Without
exposure, willpower falls from $w$ to $\rho w$; exposure beyond $\lambda w$
collapses it to zero. Once zero is reached, it is absorbing. Building
capacity therefore requires enough exposure to offset depreciation while
remaining within the safe region.

Under autonomy, the same range of exercise intensities is offered each
period:
\[
\tilde z=\{\tilde\mu^\ell=(\ell,\tilde z):\ell\in[0,1]\}.
\]
Since rest is most tempting, the shortfall from exercise intensity $\ell$
is simply $\kappa=\ell$. The individual's stock therefore limits exercise
to $0\leq\ell\leq w$. Every such choice is safe because $\lambda>1$.
Writing $W^A(w):=W(\tilde z,w)$, autonomous lifetime value satisfies
\[
W^A(w)=\max_{0\leq\ell\leq w}
\bigl\{(b-1)\ell+\delta W^A(g(w,\ell))\bigr\}.
\]
More willpower expands the available choices and improves future
opportunities, so $W^A$ is nondecreasing. Within the feasible range, more
exercise raises current payoff and weakly increases next period's stock.
The individual consequently uses all available willpower:
\[
\ell^A(w)=w,
\qquad W^A(w)=(b-1)w+\delta W^A(g(w,w)).
\]
Autonomous willpower thus follows
\[
w_{t+1}=\min\{\bar w,\rho w_t+(1-\rho)f(w_t)\}.
\]
The threshold separating decline from growth solves $f(w)=w$ in $(0,1)$:
\begin{equation}
\label{eq:autonomous-threshold}
w^\ast=\frac{\zeta^{1/(\sigma-1)}}{1+\zeta^{1/(\sigma-1)}}.
\end{equation}
We focus on $w^\ast<\bar w<1$, so that both outcomes are possible. With
autonomy from period $1$,
\[
w_1<w^\ast\Rightarrow w_t\downarrow0,\qquad
w_1=w^\ast\Rightarrow w_t\equiv w^\ast,\qquad
w_1>w^\ast\Rightarrow w_t\uparrow\bar w.
\]
Below the threshold, the individual exercises as much as the stock allows,
yet this exposure is insufficient to maintain that stock. Willpower and
exercise decline together. Above the threshold, exercise builds capacity,
which makes more exercise possible, until the stock reaches $\bar w$.\footnote{The threshold $w^\ast$ is independent of $\rho$, which affects
 the speed of autonomous adjustment. To maintain the reachable-capacity
 convention of Section~\ref{sec:model}, we assume that external control
 can take $w_1$ to $\bar w$ in finitely many periods. Such initial stocks
 can lie below $w^\ast$. Appendix~\ref{subsec:exercise-verification}
 gives the exact condition and verifies the regularity requirements.}

Parental intervention can interrupt this decline by requiring exercise
beyond the child's autonomous limit. Whether it builds later autonomy
depends on the temptation exposure accompanying the prescribed exercise.

\subsection{Training with fixed temptation environment}
\label{sec:microapp-training-fixed}

Suppose the individual starts with stock $w_1$ and spends periods
$t=1,\ldots,T$ under parental control, gaining autonomy in period $T+1$
with stock $w_{T+1}$.

First suppose that the parent can prescribe any intensity $\ell\in[0,1]$
but cannot change the full exercise menu. Rest remains the tempting
alternative, so prescribing $\ell$ generates shortfall $\kappa=\ell$,
current payoff $(b-1)\ell$, and next-period stock $g(w,\ell)$. External
control can require more exercise than the child could sustain alone,
but it leaves the temptation cost in place.

Let $J_n(w)$ be maximal lifetime welfare when $n$ childhood periods remain
and current willpower is $w$. The terminal value is $J_0(\cdot)=W^A(\cdot)$, initial
welfare is $J_T(w_1)$, and for $n\geq1$,
\begin{equation}
\label{eq:J-fixed}
J_n(w)=\max_{0\leq\ell\leq1}
\bigl\{(b-1)\ell+\delta J_{n-1}(g(w,\ell))\bigr\}.
\end{equation}
Within the safe region, a higher exercise prescription raises current
payoff and weakly raises next period's stock. Once exercise overloads the child, capacity is
lost regardless of how far the prescription exceeds the safe limit.
The parent therefore compares the highest safe intensity with full
exercise.

\begin{proposition}[Fixed-environment training]
\label{prop:fixed-safe-versus-overload}
\leavevmode\par
Fix a childhood date at which $n\geq 1$ periods remain before autonomy and let
current willpower be $w$.
\begin{enumerate}
\item If $w\geq \lambda^{-1}$, then every $\ell\in[0,1]$ is safe, and the unique
optimum is $\ell_n^\ast(w)=1$.

\item If $w<\lambda^{-1}$, the only possible optima are the highest safe
intensity $\ell=\lambda w$ and overload $\ell=1$, with respective values
\[
\begin{aligned}
S_n(w)&:=(b-1)\lambda w+\delta J_{n-1}\bigl(g(w,\lambda w)\bigr),\\
O_n&:=(b-1)\frac{1-\delta^n}{1-\delta}.
\end{aligned}
\]
The safe intensity is uniquely optimal if $S_n(w)>O_n$; overload is
uniquely optimal if $S_n(w)<O_n$; and both are optimal if $S_n(w)=O_n$.
Thus $J_n(w)=\max\{S_n(w),O_n\}$.
\end{enumerate}
\end{proposition}

\begin{proof}
The objective in \eqref{eq:J-fixed} is strictly increasing in $\ell$ within
the safe region: current payoff rises strictly, while the successor stock
and $J_{n-1}$ are nondecreasing. In the overload region the successor stock
is zero, so the objective again rises strictly with $\ell$. Hence full
exercise is uniquely optimal when all intensities are safe; otherwise only
$\lambda w$ and $1$ can be optimal.

Zero is absorbing and $W^A(0)=0$, so at zero the parent chooses full
exercise in every remaining childhood period. Consequently
\[
(b-1)+\delta J_{n-1}(0)
=(b-1)\frac{1-\delta^n}{1-\delta}=O_n.
\]
Comparing this with $S_n(w)$ gives the stated result, including ties.
\end{proof}

Even a parent who maximizes the child's welfare may therefore choose
full exercise at the cost of later autonomous exercise. After overload, parental
control can continue to secure full exercise throughout childhood, but the
child begins adult life with no capacity to sustain it. Safe training gives
up some childhood exercise in exchange for possible gains after autonomy.

Overload is optimal on a lower interval of stocks: as willpower rises, the
highest safe intensity delivers more exercise and a weakly better
continuation, while the overload value is unchanged. Greater patience also
favors safe training over overload, because its possible adult gains come
after the childhood exercise it sacrifices. The appendix proves this
comparison while allowing the optimal continuation policy to change with
$\delta$. The tension arises because, in a fixed environment, increasing
exercise necessarily increases temptation exposure.

\subsection{Training with endogenous temptation environment}
\label{sec:microapp-training-endogenous}

Now let the parent choose which alternatives surround the prescribed
exercise. Implementing full exercise from the singleton menu $\{1\}$
removes temptation, but lets willpower depreciate. Implementing the same
exercise from $\{0,1\}$ creates maximal exposure and may overload the
child. Intermediate alternatives allow the parent to vary exposure while
holding exercise fixed.

Identifying each exercise intensity with its degenerate consumption lottery,
the parent chooses a current exposure pair $(M,\ell)$, where
$M\subseteq[0,1]$ is nonempty and compact and $\ell\in M$ is the implemented
intensity. At childhood date $t$, each intensity in $M$ is paired with the
same continuation problem: $T-t$ further periods of parental control
followed by the stationary autonomous problem $\tilde z$. The shortfall is
\[
\kappa=\ell-\min M,
\]
so current payoff is $b\ell-\kappa$ and the successor stock is $g(w,\kappa)$.
For any given shortfall, full exercise maximizes current payoff. The parent
can implement it from the binary menu
\[
M=\{1-\kappa,1\}.
\]
Overload is now strictly dominated: removing the tempting alternative
preserves full exercise, eliminates its temptation cost, and leaves weakly
more willpower for the future. The parent therefore chooses how much safe
exposure to provide, with $0\leq\kappa\leq\min\{1,\lambda w\}$.

Let $J_n^E(w)$ be maximal lifetime welfare with $n$ childhood periods
remaining when the environment can be redesigned. With $J_0^E(\cdot)=W^A(\cdot)$,
\begin{equation}
\label{eq:J-endogenous}
J_n^E(w)=\max_{0\leq\kappa\leq\min\{1,\lambda w\}}
\bigl\{b-\kappa+\delta J_{n-1}^E(g(w,\kappa))\bigr\},
\end{equation}
and initial welfare is $J_T^E(w_1)$. The choice is now between the current
cost of temptation and its contribution to future capacity. Removing all
temptation maximizes current payoff, but need not maximize lifetime welfare.

Before the cap binds, the change in stock is
\[
w_{t+1}-w_t=(1-\rho)\bigl(f(\kappa_t)-w_t\bigr).
\]
The exposure needed to maintain the stock is therefore
$\hat\kappa(w)=f^{-1}(w)$. For $w<\bar w$, safe exposure below this level
reduces willpower, equality preserves it, and exposure above it builds
capacity up to the cap. If $\hat\kappa(w)>\lambda w$, no safe exposure can
maintain the stock. At the cap, safe exposures at least as large as
$\hat\kappa(\bar w)$ maintain it rather than raising it further.

The optimal exposure need not maximize the successor stock. Each extra
unit of exposure costs one unit of current payoff; its benefit depends on
how much the additional willpower improves the child's continuation value.

\begin{proposition}[Endogenous temptation environment]
\label{prop:endogenous-structure}
For each $n\geq 1$ and $w\in[0,\bar w]$, the maximization problem in
\eqref{eq:J-endogenous} admits a solution. If $J^E_{n-1}$ is differentiable at
the corresponding continuation state and the capacity cap is slack there,
then any interior optimum
$\kappa_n^\ast(w)\in(0,\min\{1,\lambda w\})$ satisfies the first-order condition
\begin{equation}
\label{eq:endogenous-foc}
1
=
\delta(1-\rho)
D J^E_{n-1}\bigl(g(w,\kappa)\bigr)f'(\kappa),
\qquad \kappa=\kappa_n^\ast(w).
\end{equation}
\end{proposition}

At a smooth interior optimum with a slack cap, the first-order condition
balances these marginal costs and benefits. It is a necessary condition;
boundaries and nonsmooth points remain candidates for the maximization in
\eqref{eq:J-endogenous}. The appendix supplies the existence and regularity
arguments.

With one childhood period left, the continuation value is $W^A$. Safe
training can put the child on a path to maximal autonomous exercise
precisely when the highest safe exposure takes the stock strictly above
$w^\ast$:
\[
g(w,\min\{1,\lambda w\})>w^\ast.
\]
Reaching $w^\ast$ itself leaves autonomous exercise at the threshold.
A longer childhood weakly enlarges the set of starting stocks from which
the upper basin is reachable: once it has been entered, safe exposure can
keep the stock there until autonomy begins. The appendix gives the
recursive reachability construction. The parent may nevertheless prefer
to spare the child some current temptation cost, even when enough exposure
to reach the upper basin is feasible.

The same prescribed exercise can thus erode, build, or exhaust willpower,
depending on its temptation environment. Fixing the action allows the
parent to exceed the child's autonomous exercise limit; redesigning the
menu allows exposure to be chosen separately from exercise. These are
distinct ways to influence later autonomy. In Section~\ref{sec:saving}, we
turn to the limits that willpower dynamics place on sustainable saving.

\section{Willpower and sustainable saving}\label{sec:saving}
\label{ex:DWP-deterministic-exchange}

We now apply dynamic willpower preferences to liquid saving 
in a deterministic Lucas-tree economy. Carrying shares of 
the tree forward requires forgoing the consumption their sale 
would finance today. The resulting temptation shortfall
changes the stock of willpower available for saving tomorrow. When the willpower constraint is slack, the stationary share 
price satisfies the temptation-adjusted Euler condition that 
\citet[p.~138]{GP2004} derive in their saving example. If consumers
are unable to resist, period after period, the temptation to sell some of
the outstanding shares at that price, market clearing requires a lower price,
at which their willpower is just sufficient to keep holding all of them.

\subsection{The consumer's portfolio}

There are $I$ consumers and $I$ shares of a tree. Each share pays a
dividend $d>0$ in units of consumption at every date. The upper endpoint of
the consumption domain $C=[0,\bar c]$ exceeds the aggregate dividend $Id$.
Let $u_i(c)=c-1$ up to $c=1$
and $u_i(c)=\log c$ above one, and let $v_i(c)=\theta_i c$ with
$\theta_i>0$.\footnote{The linear extension of $u_i$ below $c=1$ lets us evaluate deviations involving little or no consumption.}
We assume $d\,\theta_H>\theta_i$ for every $i$, where $\theta_H$ is the harmonic mean
of the temptation intensities defined below, so that the stationary consumptions
studied below exceed one.

To characterize stationary equilibria, fix an ex-dividend share price $p>0$
that prevails at every date. Consumer $i$ enters each period with $q_i$
shares and receives $dq_i$ in dividends. Taking $p$ as given, she chooses
consumption $c_i$ and next period's holdings $q_i'$ subject to the budget
\begin{equation}\label{BC}
 c_i+p q_i'=(p+d)q_i,\qquad c_i,q_i'\geq0.
\end{equation}
At price $p$ the portfolio domain is $[0,\bar c/(p+d)]$, so the consumer
can liquidate her entire holding and consume $(p+d)q_i$ within $C$.
This is her most tempting option. Keeping $q_i'$ shares therefore entails
the shortfall
\begin{equation}\label{eq:kappa-saving}
 \kappa_i=\theta_i\bigl[(p+d)q_i-c_i\bigr]=\theta_i p q_i'.
\end{equation}

Current self-discretion requires $\kappa_i\leq w_i$, and willpower evolves as
\begin{equation}\label{eq:g-saving}
 g_i(w_i,\kappa_i)=\Pi_{[0,\bar w_i]}(\rho w_i+\eta\bar w_i-\kappa_i),
 \qquad 0\leq\rho<1,\quad 1-\rho\leq\eta\leq1,
\end{equation}
where $0<\bar w_i<\theta_i\bar c$ and $0<\delta<1$. Each period, 
inherited willpower depreciates at rate $1-\rho$, replenishment 
adds $\eta\bar w_i$ units, and resisting temptation uses
up $\kappa_i$ units. Since $\eta\geq 1-\rho$, replenishment 
covers depreciation even at capacity, so in the absence of further shortfalls
the stock rises toward its maximum $\bar w_i$.

Let $Q_i(p,q_i,w_i)$ be the largest holding in the portfolio domain that
consumer $i$ can carry forward.\footnote{At any quoted price this requires
$q_i'\leq\bar c/(p+d)$, so full liquidation is available next period.
Appendix~\ref{subsec:saving-verification} chooses one $\bar c$ above the
initial liquidation values and above $(p+d)\bar w_i/(\theta_i p)$ for every
consumer at both candidate prices. This accommodates full liquidation after
every feasible deviation and suffices for the Sirens Postulate.}
If she forgoes all current consumption, she can afford to carry $(p+d)q_i/p$
shares. Her stock of willpower allows her to resist selling at most
$w_i/(\theta_i p)$ shares. At either candidate equilibrium price these two
bounds give
\[
 Q_i(p,q_i,w_i)=\min\left\{
   \frac{(p+d)q_i}{p},\,\frac{w_i}{\theta_i p}
 \right\}.
\]
Consumer $i$'s value from holdings $q_i$ and stock $w_i$ at price $p$
satisfies
\begin{multline}\label{eq:bellman-saving}
 W_i(p,q_i,w_i)=\max_{0\leq q_i'\leq Q_i(p,q_i,w_i)}
 \Bigl\{u_i\bigl((p+d)q_i-pq_i'\bigr)-\theta_i p q_i'\\
 {}+\delta W_i\bigl(p,q_i',g_i(w_i,\theta_i p q_i')\bigr)\Bigr\}.
\end{multline}
The maximum is attained. The value is continuous and jointly concave in
$(q_i,w_i)$ and nondecreasing in $w_i$.

\subsection{Which portfolios can consumers sustain?}

Suppose consumer $i$ keeps $q_i$ shares and consumes their dividend $dq_i$
at every date. She must resist the same shortfall $\kappa_i=\theta_i p q_i$
each period. Figure~\ref{fig:saving-sustainability} shows the stock that
repeating a shortfall leaves unchanged. On the downward-sloping part of
the schedule, \eqref{eq:g-saving} gives
$(1-\rho)w_i=\eta\bar w_i-\kappa_i$. The two bends occur where this
stock reaches $\bar w_i$ and zero.

\par\addvspace{\smallskipamount}
\noindent\begin{minipage}{\linewidth}
The consumer can sustain the shortfall as long as the stationary stock
covers it. At the crossing, $w_i=\kappa_i$, so
\begin{equation}\label{eq:kappa-bar-saving}
 \bar\kappa_i=\frac{\eta\bar w_i}{2-\rho},\qquad
 q_i\leq\frac{\bar\kappa_i}{\theta_i p}.
\end{equation}
\captionsetup{type=figure,font=small}\setstretch{1}\centering
\begin{tikzpicture}[x=8.70cm,y=3.75cm,>=stealth,line cap=round,line join=round,
  every node/.style={font=\small,inner sep=2pt},
  guide/.style={draw=black!43,densely dotted,thin}]
  \def\rhoplot{.5}
  \def\etaplot{.75}
  \pgfmathsetmacro{\bend}{\rhoplot+\etaplot-1}
  \pgfmathsetmacro{\cutoff}{\etaplot/(2-\rhoplot)}
  \definecolor{stockBlue}{rgb}{.09,.32,.46}
  \definecolor{stockRust}{rgb}{.62,.32,.13}
  \definecolor{stockGreen}{rgb}{.88,.94,.89}
  \fill[stockGreen] (0,0) -- (0,1) -- (1,1) -- cycle;
  \draw[guide] (\bend,0) -- (\bend,1);
  \draw[guide] (0,\cutoff) -- (\cutoff,\cutoff) -- (\cutoff,0);
  \draw[->] (0,0) -- (1.08,0) node[right] {$\kappa_i$};
  \draw[->] (0,0) -- (0,1.14) node[above] {$w_i$};
  \draw[black!54,thin] (0,0) -- (1.015,1.015);
  \node[anchor=south] at (.83,.88) {$w_i=\kappa_i$};
  \draw[stockBlue,line width=1.45pt] (0,1) -- (\bend,1) -- (\cutoff,\cutoff);
  \draw[stockRust,line width=1.25pt,dash pattern=on 4pt off 2pt]
    (\cutoff,\cutoff) -- (\etaplot,0) -- (1,0);
  \node[anchor=south west,text=stockBlue] at (.045,1.02) {Stationary stock, $w_i'=w_i$};
  \node[anchor=west,text=black!68] at (.018,.70) {Feasible today};
  \node[anchor=east] at (0,1) {$\bar w_i$};
  \node[anchor=north east] at (0,0) {$0$};
  \foreach \abscissa/\ticktext in
    {\bend/{(\rho+\eta-1)\bar w_i},\cutoff/{\bar\kappa_i},\etaplot/{\eta\bar w_i}}{
      \draw (\abscissa,0) -- ++(0,-.025) node[below] {$\ticktext$};}
  \draw[black!62,thin] (\cutoff,\cutoff) -- (.605,.46) -- (.648,.46);
  \node[anchor=west] at (.652,.46) {$\bar\kappa_i=\dfrac{\eta\bar w_i}{2-\rho}$};
  \fill (\cutoff,\cutoff) circle[radius=2pt];
\end{tikzpicture}
\caption{Willpower of consumer $i$ under a repeated shortfall. The shaded
region is feasible today, $\kappa_i\leq w_i\leq\bar w_i$.
The solid part of the schedule gives the stationary stock at each
sustainable shortfall. Along the dashed continuation that stock falls
short of $\kappa_i$.}
\label{fig:saving-sustainability}
\end{minipage}\par\addvspace{\medskipamount}

Today's limit is $w_i/(\theta_i p)$ shares, subject to the budget. A
consumer starting with a large stock can therefore keep more shares today
than she can sustain. In stationarity the ex-dividend value $p q_i$ is
bounded by $\bar\kappa_i/\theta_i$. Including the current dividend, the
liquidation value $(p+d)q_i$ is bounded by $(p+d)\bar\kappa_i/(\theta_i p)$.

\subsection{Market clearing and the price of the tree}

\begin{definition}[Stationary equilibrium]\label{def:eqm}
A stationary equilibrium consists of a price $p>0$ and portfolios and
stocks $(q_i,w_i)_{i=1}^I$ such that each $q_i'=q_i$ solves
\eqref{eq:bellman-saving}, $w_i=g_i(w_i,\theta_i p q_i)$, and
$\sum_i q_i=I$. Consumption is $c_i=dq_i$, so share-market clearing
also clears the dividend market.
\end{definition}

Fix a price $p$ and a sustainable stationary portfolio $(q_i,w_i)$, with
shortfall $\kappa_i=\theta_i p q_i$. If $dq_i>1$ and $(p+d)q_i<\bar c$,
keeping $q_i$ shares is optimal for consumer $i$ if and only if
\begin{equation}\label{eq:share-euler}
 \begin{cases}
 \delta(p+d)=p(1+\theta_i d q_i),&\kappa_i<w_i,\\
 \delta(p+d)\geq p(1+\theta_i d q_i),&\kappa_i=w_i .
 \end{cases}
\end{equation}
Consider a small change in holdings for one period, followed by a return
to $q_i$. At $u_i'(dq_i)=1/(dq_i)$ the marginal cost per share is $p/(dq_i)$
in forgone utility and $\theta_i p$ in extra shortfall today. Its dividend
and sale proceeds tomorrow are worth $\delta(p+d)/(dq_i)$ today. With
spare willpower she can trade in either direction, so cost equals
benefit. At the ceiling she can still sell, so the benefit of keeping
the marginal share must cover its cost. Appendix~\ref{subsec:saving-verification}
proves sufficiency for all feasible plans, including a sale today to
conserve willpower for a later repurchase.

Now let the stock cap $\bar w$ be common, so
$\bar\kappa=\eta\bar w/(2-\rho)$. At prices for which the optimal
stationary holdings $q_i^{\rm stat}(p)$ lie in the stated interior range,
\eqref{eq:share-euler} and the ceiling in \eqref{eq:kappa-bar-saving} give
\begin{equation}\label{eq:common-capacity-saving}
 \theta_i q_i^{\rm stat}(p)=\min\left\{
   \frac{\delta(p+d)-p}{pd},\,\frac{\bar\kappa}{p}\right\}.
\end{equation}
The right side is common, so a consumer twice as tempted to sell keeps
half as many shares. Dividing by $\theta_i$ and averaging gives
\[
 \frac{1}{I}\sum_i q_i^{\rm stat}(p)
 =\frac{1}{\theta_H}\min\left\{
   \frac{\delta(p+d)-p}{pd},\,\frac{\bar\kappa}{p}\right\},
 \qquad
 \frac{1}{\theta_H}=\frac{1}{I}\sum_i\frac{1}{\theta_i}.
\]
Thus a consumer with intensity $\theta_H$, the harmonic mean, chooses
the average stationary holding. With $I$ shares for $I$ consumers, the
market clears when this representative consumer keeps one share and
consumes its dividend $d$.

For one share the Euler price solves $\delta(p^u+d)=p^u(1+\theta_H d)$
and the capacity price solves $\theta_H p^b=\bar\kappa$. Both terms in
the minimum fall strictly with $p$, so the lower price clears the market.
Since $\theta_i q_i=\theta_H$ at clearing, the unique interior stationary
equilibrium is
\begin{equation}\label{eq:share-price}
 \begin{gathered}
  p^u=\frac{\delta d}{1-\delta+d\theta_H},\qquad
  p^b=\frac{\bar\kappa}{\theta_H},\\[.45em]
  \boxed{p=\min\{p^u,p^b\}},\qquad
  q_i=\frac{\theta_H}{\theta_i},\qquad c_i=dq_i.
 \end{gathered}
\end{equation}
All consumers face the same shortfall $p\theta_H$ and have the same
stationary stock. If $p^u<p^b$, each has willpower to spare. If
$p^b<p^u$, each exhausts her stock and would like to buy more. When
the prices coincide, each uses all her willpower to keep just the
shares she would choose even if today's limit were relaxed.

Figure~\ref{fig:saving-portfolios} plots the representative consumer's
budget \mbox{$q'=1+(d-c)/p$}.

\par\addvspace{\medskipamount}
\noindent\begin{minipage}{\linewidth}
\captionsetup{type=figure,font=small}
\setstretch{1}
\begingroup
\definecolor{treeBudget}{rgb}{.08,.30,.48}
\definecolor{treeCeiling}{rgb}{.64,.32,.06}
\definecolor{treePayoff}{rgb}{.55,.15,.32}
\definecolor{treeBuy}{rgb}{.03,.37,.29}
\definecolor{treeRose}{rgb}{.98,.89,.86}
\definecolor{treeGray}{rgb}{.94,.95,.96}
\tikzset{
  tree axes/.style={x=1.19cm,y=1.85cm,>=stealth,line join=round,line cap=round,
                    every node/.style={font=\small,inner sep=1.2pt}},
  guide/.style={draw=black!43,densely dotted,thin},
  euler budget/.style={draw=treeBudget,line width=1.15pt},
  old budget/.style={draw=black!62,dash pattern=on 3.2pt off 2pt,line width=.85pt},
  ceiling/.style={draw=treeCeiling,line width=1.05pt},
  line label/.style={font=\footnotesize}}
\def\dividend{2}
\def\intensity{.1} 
\def\discount{.8}
\def\persistence{.5}
\def\replenishment{.75}
\def\highcap{1}
\def\lowcap{.4}
\pgfmathsetmacro{\eulerprice}{\discount*\dividend/(1-\discount+\intensity*\dividend)}
\pgfmathsetmacro{\highshortfall}{\replenishment*\highcap/(2-\persistence)}
\pgfmathsetmacro{\lowshortfall}{\replenishment*\lowcap/(2-\persistence)}
\pgfmathsetmacro{\bindingprice}{\lowshortfall/\intensity}
\newcommand{\treeAxes}[2]{%
  \pgfmathsetmacro{\liquidation}{(#1)+\dividend}%
  \pgfmathsetmacro{\budgetTop}{1+\dividend/(#1)}%
  \pgfmathsetmacro{\holdingLimit}{(#2)/(\intensity*(#1))}%
  \pgfmathsetmacro{\consAtLimit}{\dividend+(#1)*(1-\holdingLimit)}%
  \path[use as bounding box] (-.38,-.31) rectangle (6.65,2.19);
  \fill[treeGray] (0,0) -- (0,\budgetTop) -- (\liquidation,0) -- cycle;
  \fill[treeRose] (0,\holdingLimit) -- (0,\budgetTop) -- (\consAtLimit,\holdingLimit) -- cycle;
  \draw[guide] (0,1) -- (\dividend,1) -- (\dividend,0);
  \draw[->] (0,0) -- (6.43,0) node[right] {$c$};
  \draw[->] (0,0) -- (0,2.11) node[above] {$q'$};
  \draw (0,1) -- ++(-.05,0) node[left] {$1$};
  \draw (\dividend,0) -- ++(0,-.035) node[below] {$d$};}
\newcommand{\eulerBudget}{%
  \draw[euler budget] (0,\budgetTop) -- (\liquidation,0)
    node[pos=.765,sloped,below=1.4pt,line label,text=treeBudget] {Budget at $p^u$};}
\newcommand{\repeatableLine}[3]{%
  \draw[ceiling] (0,\holdingLimit) -- (6.08,\holdingLimit);
  \node[line label,text=treeCeiling,#1] at (#2,\holdingLimit) {#3};}
\newcommand{\budgetEnd}[2]{%
  \draw[black!65,thin] (#1,0) -- ++(0,-.035) node[below,line label] {$#2$};}
\newcommand{\payoffArc}[1]{%
  \begin{scope}[declare function={
    nextu(\c)=ln(\dividend)-(ln(\c/\dividend)+\intensity*(\c-\dividend))/\discount;
    inverseu(\v)=ifthenelse(\v<0,1+\v,exp(\v));
    levelq(\c)=(\eulerprice+inverseu(nextu(\c)))/(\eulerprice+\dividend);}]
    \draw[#1] plot[domain=1.06:3.72,samples=70,variable=\x] (\x,{levelq(\x)});
    \coordinate (arc label) at (1.17,{levelq(1.17)});
  \end{scope}}
\newcommand{\treePanel}[2]{%
  \noindent\begin{minipage}[c]{.602\linewidth}\centering
    \begin{tikzpicture}[tree axes] #1 \end{tikzpicture}%
  \end{minipage}\hfill
  \begin{minipage}[c]{.382\linewidth}\small\raggedright #2\end{minipage}\par}

\treePanel{%
  \treeAxes{\eulerprice}{\highshortfall}
  \budgetEnd{\liquidation}{d+p^u}
  \repeatableLine{anchor=south east}{6.09}{Ceiling $\bar\kappa/(\theta_H p^u)>1$}
  \eulerBudget
  \payoffArc{treePayoff,line width=1.15pt}
  \draw[treePayoff,thin] (arc label) -- (1.66,1.81) -- (1.91,1.81);
  \node[line label,text=treePayoff,anchor=west] at (1.93,1.81) {Equal payoff};
  \fill (\dividend,1) circle[radius=2.1pt];
  \node[anchor=north east,xshift=-1pt,yshift=-1pt] at (\dividend,1) {$(d,1)$};
}{\textbf{(a) Slack at the Euler price.}\par\smallskip
  At the tangency the marginal cost and benefit balance,
  \[
    \delta(p^u+d)=p^u(1+\theta_H d).
  \]
  She keeps her share and consumes its dividend, although she could
  sustain a larger holding.}
\smallskip
\treePanel{%
  \treeAxes{\eulerprice}{\lowshortfall}
  \budgetEnd{\liquidation}{d+p^u}
  \repeatableLine{anchor=south west}{.09}{Ceiling $\bar\kappa/(\theta_H p^u)<1$}
  \eulerBudget
  \payoffArc{treePayoff!73,line width=.85pt,dash pattern=on 2.5pt off 2pt}
  \draw[treePayoff!80,thin] (arc label) -- (1.66,1.81) -- (1.91,1.81);
  \node[line label,text=treePayoff!85,anchor=west] at (1.93,1.81) {Equal payoff in (a)};
  \draw[black,fill=white,line width=.95pt] (\dividend,1) circle[radius=2.6pt];
  \node[anchor=south west,xshift=1pt,yshift=1pt] at (\dividend,1) {$(d,1)$};
  \fill[treeCeiling] (\consAtLimit,\holdingLimit) circle[radius=2.3pt];
  \draw[treeCeiling,thin,shorten >=2.8pt]
    (4.52,.99) -- (\consAtLimit,\holdingLimit);
  \node[line label,text=treeCeiling,anchor=south] at (4.77,.99)
    {$c>d,\ q'<1$};
}{\textbf{(b) Lower capacity, same price.}\par\smallskip
  Lowering $\bar w$ lowers $\bar\kappa$ while the budget stays fixed.
  The individual ceilings in \eqref{eq:kappa-bar-saving} now average
  less than one share, so no stationary allocation clears the market
  at $p^u$.}
\smallskip
\treePanel{%
  \treeAxes{\bindingprice}{\lowshortfall}
  \budgetEnd{\liquidation}{d+p^b}
  \budgetEnd{\eulerprice+\dividend}{d+p^u}
  \draw[old budget] (0,{1+\dividend/\eulerprice}) -- ({\eulerprice+\dividend},0)
    node[pos=.765,sloped,above=1.6pt,line label,text=black!65] {Old budget, $p^u$};
  \repeatableLine{anchor=south east}{6.09}{Ceiling $\bar\kappa/(\theta_H p^b)=1$}
  \draw[black!90,line width=1.2pt] (0,\budgetTop) -- (\liquidation,0)
    node[pos=.715,sloped,below=1.6pt,line label] {Budget at $p^b$};
  \coordinate (purchase) at (1.24,{1+(\dividend-1.24)/\bindingprice});
  \draw[->,treeBuy,line width=1.9pt,shorten <=2pt] (\dividend,1) -- (purchase);
  \draw[treeBuy,thin,shorten >=2pt] (1.75,1.73) -- (1.54,1.73) -- (purchase);
  \node[line label,text=treeBuy,anchor=west] at (1.77,1.73) {Buy more shares};
  \fill (\dividend,1) circle[radius=2.1pt];
  \node[anchor=south west,xshift=1pt,yshift=1pt] at (\dividend,1) {$(d,1)$};
}{\textbf{(c) The market clears at $p^b$.}\par\smallskip
  At the lower price $p^b=\bar\kappa/\theta_H$, selling a share buys
  less consumption. Keeping it uses exactly $\bar\kappa$. At
  $w=\bar\kappa$ today's limit is also one share. Buying more along
  the arrow is affordable but exceeds that limit.}
\endgroup
\caption{The representative consumer's budget and sustainable holding.
The pink wedge lies above the sustainable ceiling. The curve in (a)
holds $u(c)+\theta_H c+\delta u((p^u+d)q'-p^u)$ fixed for trades
followed by a return to one share next period. The orange dot in (b)
marks the intersection of the budget and the lower ceiling.
The gray triangle is the set of affordable pairs; the budget \eqref{BC} holds
with equality on its upper edge.}
\label{fig:saving-portfolios}
\end{minipage}\par\addvspace{\medskipamount}

If today's limit in panel~(c) allowed the purchase of $h$ extra shares,
tomorrow's stock would fall by $\theta_H p^b h$. Carrying $1-h$ shares
tomorrow would meet that limit and leave enough willpower to keep one
share thereafter. Even with this adjustment a small purchase today would
raise lifetime payoff.\footnote{At $p=p^b$ consumption changes by $-ph$,
$(2p+d)h$ and $-(p+d)h$ over the three dates. Including the two shortfall
changes gives a marginal gain of $(1-\delta)\{[\delta(p+d)-p]/d-\theta_H p\}>0$,
since the term in braces decreases with $p$ and vanishes at $p^u>p^b$.
This three-date plan is one feasible response to the relaxed limit, so its
gain is a lower bound on the value of the relaxation.}

Current temptation lowers the Euler price below the no-temptation
benchmark $\delta d/(1-\delta)$. Greater patience raises $p^u$ and can
bring the economy to the ceiling. When the ceiling strictly binds, the
price is independent of patience and rises with capacity, replenishment
and persistence within the maintained parameter range. In both regimes,
consumers more tempted to sell hold fewer shares and consume a smaller
share of the dividend. If stock caps differ, consumer $i$ can sustain
at most $\bar\kappa_i/(\theta_i p)$ shares, and only some consumers
may be constrained.
Once the price is determined, the implied stationary net return is $d/p$.

\section{Related literature and discussion}\label{sec:related}

Personal rules, learning, and the depletion and replenishment of control
resources provide different accounts of how experience affects subsequent
restraint. We compare these accounts with the behavioral structure developed
above and consider what the two applications add to the analysis of
commitment and saving.

\subsection{Alternative behavioral foundations of temptation and control}

\citet{Masatlioglu2011b} provide a distinct behavioral foundation
for limited willpower. They study a commitment ranking and observed
choices from finite menus, with choice maximizing commitment utility
subject to a bound on the temptation gap. In their general model,
this bound may depend on the alternative being chosen. Unlike our
representation, however, their objective does not also subtract a
current self-control cost. Their identification is ordinal, and
observed choices need not reveal the entire temptation ranking.

Other axiomatic models allow different forms of temptation and
self-control costs. \citet{NT2010} allow convex self-control costs,
while \citet{NT2015} allow their intensity to depend on the menu's
strongest temptation. \citet{DLR2009} accommodate multiple or
uncertain temptations, and \citet{Stovall2010} considers uncertainty
over the temptation index while maintaining a common normative
utility. \citet{MihmOzbek2018} characterize costly regulation of
the distribution of future moods. These approaches enrich the
specification of temptation and its regulation without imposing
our particular history-dependent constraint on feasible resistance.

A related issue is what can be learned from menu preferences alone.
\citet{BL2012} show that random costly-self-control and random
Strotz representations can generate identical menu rankings while
implying different choices from those menus. In a laboratory
experiment, \citet{Toussaert2018} finds that subjects sometimes
prefer to avoid temptations they expect to resist and generally
do resist when exposed. These findings are consistent with
unchosen alternatives affecting menu valuation, but do not
identify a capacity cutoff or its evolution over time.
In the field experiment of \citet{KaurKremerMullainathan2015}, data-entry
workers could keep the usual piece rate at every level of output. Some
chose a contract that paid that rate if they met a target they set
themselves and halved it if they fell short. Choosing the penalty
reveals a demand for commitment while leaving open whether the worker
could have met the same target at the usual piece rate.

\subsection{Dynamic control resources and state dependence}

The literature on intertemporal commitment includes changing preferences
\citep{Strotz1955} and present bias
\citep{PhelpsPollak1968,Laibson1997,ODonoghueRabin1999}.
A related dual-self approach treats restraint as costly intervention
by a patient self \citep{ThalerShefrin1981,FudenbergLevine2006}.
Importantly, \citet{FudenbergLevine2006} also consider finite cognitive
resources, while \citet{FudenbergLevine2011} develop convex control
costs in models of choice under risk and delay.

More directly comparable are models with an evolving control resource.
\citet{FudenbergLevine2012} allow a cognitive resource to be depleted
by forgone tempting value and replenished over time, and also discuss
training. Their temptation need not be confined to immediate consumption.
\citet{OSS2012} study consumption with a willpower resource and a
separate, trainable muscle state. \citet{IkedaOjima2021} analyze saving
with fatigue, recovery, and training. Neither finite or evolving
resources nor depletion, replenishment, or strengthening through use
is therefore distinctive to our approach.

The distinction lies in the role of the state and its behavioral
identification. In our representation, inherited willpower determines
which acts are feasible under self-discretion, while the current
self-control cost of a feasible act remains its temptation shortfall
$\kappa$, independent of the stock. Other resource models may instead
make the cost of control depend on the available resource, sometimes
alongside feasibility constraints. Moreover, our characterization
requires histories with the same revealed willpower stock and the
same current shortfall to induce the same successor preference.

Other axiomatic models allow history to operate through different
channels. \citet{GP2005} study changing tastes, while
\citet{GP2007} allow past drug consumption to alter current temptation.
They also discuss exercise as a beneficial addiction (pp.~155, 167).
Exercising today can weaken tomorrow's temptation to skip a workout.
Someone who would otherwise quit may therefore seek a temporary
commitment to exercise until the habit is established.
\citet{AhnIijimaSarver2020} characterize recursive costly
self-control with naive and sophisticated anticipation of future
behavior, including diminishing naivete. \citet{Noor2011EMA} allows
future menus themselves to tempt, while \citet{HayashiTakeoka2022}
study habit formation that can affect current utility, discounting,
and self-control intensity. These mechanisms differ from our
restriction that $u$, $v$, and $\delta$ remain fixed and history
affects future self-discretion through the willpower state.

Suppose a parent requires a full workout today and the child chooses
for herself tomorrow. As in Section~\ref{sec:exercise}, the parent can
choose between the external-control pairs $(\{1\},1)$ and
$(\{1-\kappa,1\},1)$, where
$0<\kappa\leq 1$. The first component records the menu to which the
child is exposed. The second gives the intensity the parent implements,
which is $1$ in both cases. In Gul and Pesendorfer's
exercise example, doing more exercise today can weaken tomorrow's
temptation to skip. The strength of that temptation depends on the
exercise actually completed, so the two prescriptions give the child
the same ranking of workouts on tomorrow's full menu. In our model,
too, any given workout on tomorrow's menu has the same temptation
shortfall after either prescription. What can differ is the child's
capacity to bear that shortfall. The imposed workout has zero shortfall
in today's singleton menu. In the binary menu, the unimplemented
intensity $1-\kappa$ is the most tempting alternative. Since
$v(\ell)=1-\ell$, the shortfall of the imposed intensity $1$ is
$v(1-\kappa)-v(1)=\kappa$. Starting from stock $w$, the child thus
inherits $g(w,0)$ under the first prescription and $g(w,\kappa)$ under
the second. Under the training law in our exercise application,
capacity depreciates without exposure, suitable exposure can build it,
and overload exhausts it. Because the child exercises to the limit of
her inherited stock, the two prescriptions can lead her to choose
different workouts on her first day of autonomy.

\subsection{Personal rules, learning, and subsequent autonomy}

\citet{BT2004} provide a particularly close comparison for our training
application. Their underlying self-control type is fixed, but effective
self-control can develop through changing self-reputation. Imperfect
recall makes past actions informative about one's ability to resist
temptation. Successful restraint supports future discipline, whereas
a lapse can undermine it; personal rules attach reputational
consequences to current behavior. Known external controls can suppress
this informational content and impair later autonomy. Their analysis
therefore already connects childhood controls with the development
of self-control. \citet{Ali2011} studies a different learning mechanism:
experience teaches a planner about an unknown temptation type or control
efficacy, while commitment can limit informative experimentation.

In contrast to these informational mechanisms, our willpower state is
identified through feasible resistance and continuation preferences
rather than beliefs about one's type or control efficacy. The updating
law depends on inherited willpower and the temptation shortfall, not
on whether an act was voluntarily chosen or externally imposed. Thus,
at a given stock, the same shortfall produces the same successor stock
under either mode of implementation. This isolates the effects of
temptation exposure on later autonomy from those arising through
self-reputation or learning.

A related question, raised by \citet[p.~695]{BryanKarlanNelson2010},
is whether commitment devices produce lasting behavioral change or
whether continued commitment is needed to maintain it. Our training
application provides one possible mechanism through which such
lasting effects may arise.

\subsection{Saving, commitment, and policy}

\citet{KKS2010} study optimal taxation in consumption--saving
economies using a parametric specification of temptation and
self-control. Their two-period analysis employs the menu objective
of \citet{GP2001}, while their multiperiod model imposes
quasi-geometric temptation within a recursive macroeconomic framework.
\citet{KumruThanopoulos2015} quantify the effects of temptation on
labor and capital income taxation in a stochastic life-cycle economy,
while \citet{KumruSarntisart2026} examine additional tax instruments
and labor supply. Related policy applications analyze unfunded social
security with costly self-control \citep{KumruThanopoulos2008} and
inheritance taxation under present-biased preferences
\citep{BishnuKumruNakornthab2023}. These studies investigate the
consequences of specified preferences rather than deriving their
dynamic structure from behavioral axioms.

\citet{PavoniYazici2017} study optimal saving subsidies when the
severity of self-control problems varies with age. This variation
does not arise from an exposure-dependent willpower transition.
\citet{KovacsLowMoran2021} incorporate a GP-style temptation cost
into an estimated structural life-cycle model, emphasizing the
commitment value of illiquid housing. Both illustrate economically
important consequences of self-control without characterizing an
evolving resistance capacity from observable behavior.
\citet{Bucciol2012} estimates the strength of temptation by matching
households' liquid and illiquid asset holdings across age groups.
\citet{HuangLiuZhu2015} infer it from the relation between consumption
growth and the ratio of wealth to consumption in their Euler equation.
Kovacs and coauthors use both approaches.

An important distinction in this literature is between implementing
the consumption allocation associated with commitment and attaining
the welfare that commitment would provide. \citet{KKS2010} show that
the two need not coincide because self-control costs may persist
when the commitment allocation is implemented through taxation.
\citet{KumruSarntisart2026} examine related questions for alternative
tax instruments. In our framework, current implementation also
matters for future feasibility: implementing the same act under
different temptation exposures can leave different stocks of
willpower for subsequent decisions.

\citet{XieYu2026} study unemployment insurance when search effort is
hidden and the worker is tempted to forgo search. Only a worker who
searches can find a job. A reemployment bonus paid within the search
period therefore raises the expected current payoff to search and
reduces the cost of resisting that temptation. Reducing this cost helps
the insurer deliver the utility it has promised even when the worker
already strictly prefers to search. \citet{Wozny2015} shows how the same
consideration can leave the incentive constraint slack in a static
contract with hidden effort. For binary effort and constant absolute
risk aversion, Xie and Yu's Corollary~1 assumes bounds on the search
cost and sufficiently strong temptation within the admissible range.
Under those conditions the long-run benefit during unemployment is
strictly positive if the worker's initial promised utility exceeds a
threshold. At or below that threshold the optimal benefit is zero.
Finite willpower would add a separate condition for inducing search.
With current payments fixed, a larger deferred reward for finding work
can make search worthwhile while its temptation shortfall $\kappa$
still exceeds the worker's stock $w$. A bonus paid within the search
period can lower the shortfall to $w$ or less and make the same effort
feasible.

\citet{IkedaOjima2021} study the effects of fatigue, recovery,
and training on long-run saving. Our saving application adds a
separate constraint on feasible resistance and market clearing,
so that a ceiling on sustainable liquid wealth can influence
equilibrium returns. 

\citet{BernheimRayYeltekin2015} show how low asset holdings can
weaken self-enforcing personal rules by limiting credible punishments.
In our application, the constraint operates in the opposite direction:
the need to resist temptation places an upper bound on sustainable
liquid wealth.

\appendix
\section*{Appendix}
\addcontentsline{toc}{section}{Appendix}
\setcounter{section}{1}
\setcounter{subsection}{0}

This appendix provides the domain constructions and all proofs.
Subsections~\ref{subsec:domain_construction}--\ref{subsec:uniqueness}
establish Theorem~\ref{thm:DWP-representation}, including its converse and
uniqueness conclusions. Subsection~\ref{subsec:exercise-verification}
verifies the exercise specification and develops the results on childhood
training, reachability, and comparative statics used in
Section~\ref{sec:exercise}. Subsection~\ref{subsec:saving-verification}
verifies the saving specification and proves the stationary optimality
conditions used in Section~\ref{sec:saving}.

\subsection{Domain and topological preliminaries}
\label{subsec:domain_construction}

The primitive domain uses finitely supported acts, but finite support is not
closed under weak convergence.  We therefore first construct a compact recursive space of acts with unrestricted support and then obtain the primitive finite-support domain as a greatest fixed point inside it.\footnote{Preferences are never extended to the
unrestricted space.}

For a compact metric space $X$, put
\[
 \mathsf P(X):=\Delta(C\times X),\qquad
 \Psi(X):=\cK(\mathsf P(X)),
\]
and
\[
\Psi^*(X):=\{(A,\mu)\in\Psi(X)\times\mathsf P(X):\mu\in A\}.
\]
The two implementation modes, self-discretion and external control, are kept distinct by the tagged disjoint union
\begin{equation}
\label{eq:tagged-functor}
 F(X):=\Psi(X)\sqcup\Psi^*(X).
\end{equation}

Let $\mu$ be a probability measure on $C\times X$, and let $\operatorname{id}_C$ denote the identity map on $C$.  
For continuous $f:X\to X'$, and for $\mu \in \mathsf P(X)$ define the pushforward under the map $(c,x)\rightarrow(c,f(x))$ by 
\[
 \mathsf P(f)(\mu):=(\operatorname{id}_C\times f)_\#\mu,
 \]
Thus, $\mathsf P(f)(\mu)$ is a probability measure on $C\times X'$ where the $C$-coordinate is left unchanged and $f$ is applied to the $X$-coordinate. Define also
\[ \Psi(f)(A):=\{\mathsf P(f)(\mu):\mu\in A\},
\]
and let $F(f)$ apply these maps to the menu and, on the external-control
branch, to the implemented act as well.  Thus $F$ is a covariant functor on
compact metric spaces.

Let $\{\ast\}$ be a one-point set, where the point $\ast$ stands for ``nothing specified beyond this date.'' Starting from $Y^{(0)}:=\{\ast\}$, define recursively
\begin{equation}
\label{eq:finite-depth-spaces}
 Y^{(n+1)}:=F(Y^{(n)}),\qquad n\ge0.
\end{equation}
An element of $Y^{(n)}$ is a depth-$n$ problem.  We will use the terminology ``one layer''
to refer to the application of $F$ in \eqref{eq:finite-depth-spaces}. This is to be distinguished from a horizon-one problem.

We distinguish truncation of an act from truncation of a problem.  Let
$q_0:Y^{(1)}\to Y^{(0)}$ be the unique map.  For $n\ge1$, once
$q_{n-1}:Y^{(n)}\to Y^{(n-1)}$ has been defined, let
\begin{equation}
\label{eq:qDelta-app}
 q_n^\Delta:\Delta(C\times Y^{(n)})\longrightarrow
 \Delta(C\times Y^{(n-1)}),\qquad \textrm{and} \qquad
 q_n^\Delta(\mu):=(\operatorname{id}_C\times q_{n-1})_\#\mu.
\end{equation}
Thus $q_n^\Delta$ leaves current consumption unchanged and truncates each
continuation by one depth.  The problem-level one-layer truncation is
\begin{equation}
\label{eq:q-problem-app}
 q_n:=F(q_{n-1}):Y^{(n+1)}\longrightarrow Y^{(n)}.
\end{equation}
Explicitly,
\[
 q_n(A)=\{q_n^\Delta(\nu):\nu\in A\},\qquad
 q_n(A,\mu)=\bigl(q_n(A),q_n^\Delta(\mu)\bigr).
\]
For $n=1$, $q_1^\Delta(\mu)$ is naturally identified with the
current-consumption marginal $[\mu]^C$ on $C\times\{\ast\}$.

Let \[\oY:=\varprojlim(Y^{(n)},q_n) =\{(x_n)_{n\ge0}:q_n(x_{n+1})=x_n\text{ for all }n\ge0\}\] denote the inverse limit of the sequence of sets of decision problems defined above. It is the set of infinite sequences where each finite string records an initial segment of the same infinite sequence.

\begin{lemma}[Ambient recursive completion]
\label{lem:domain_construction}
For every $n$, $Y^{(n)}$ is compact metric and $q_n$ is continuous and onto.
The inverse limit
\[
 \oY=\varprojlim(Y^{(n)},q_n)
\]
is a nonempty compact metric space with continuous onto coordinate
projections $\pi_n:\oY\to Y^{(n)}$.  Moreover, there is a homeomorphism
\begin{equation}
\label{eq:Phi-homeomorphism}
 \Phi:\oY\longrightarrow F(\oY)
\end{equation}
which preserves the branch tag and satisfies the compatibility identities
\begin{equation}
\label{eq:Phi-compatibility}
 F(\pi_n)\bigl(\Phi(y)\bigr)=\pi_{n+1}(y),\qquad n\ge0.
\end{equation}
If $d_n\le1$ is any compatible metric on $Y^{(n)}$, then
\begin{equation}
\label{eq:recursive-metric-app}
 d_{\oY}(y,y'):=\sum_{n\ge0}2^{-n}
 d_n\bigl(\pi_n(y),\pi_n(y')\bigr)
\end{equation}
is a compatible metric on $\oY$.  In particular,
$\pi_n(y)=\pi_n(y')$ 
defines agreement through depth $n$, and $\pi_n(y)=\pi_n(y')$ implies agreement at every
smaller depth.
\end{lemma}

\begin{proof}
If $X$ is compact metric, then $C\times X$ is compact metric and
$\mathsf P(X)$ is compact metrizable in the weak topology.  Hence
$\Psi(X)$ is compact metrizable in the Hausdorff topology.  The set $\Psi^*(X)$ is closed in
$\Psi(X)\times\mathsf P(X)$: if $(A_k,\mu_k)\to(A,\mu)$ and
$\mu_k\in A_k$, then Hausdorff convergence gives
$d(\mu_k,A)\to0$, hence $\mu\in A$.  Thus both tagged components of $F(X)$
are compact metric, and so is their finite disjoint union.  The maps
$\mathsf P(f)$ and $\Psi(f)$ are continuous. On $\Psi^*(X)$ both the
set and the element from the set are preserved.  It follows inductively that every
$Y^{(n)}$ is compact metric and every $q_n$ is continuous.

For surjectivity, choose any
$y_1\in Y^{(1)}$ and let
$\zeta_0:Y^{(0)}\to Y^{(1)}$ send $\ast$ to $y_1$.  Recursively put
\[
 \zeta_n:=F(\zeta_{n-1}):Y^{(n)}\to Y^{(n+1)}.
\]
Functoriality gives
$q_n\circ\zeta_n=F(q_{n-1}\circ\zeta_{n-1})=\operatorname{id}_{Y^{(n)}}$.
Thus every $q_n$ has a continuous right inverse and is onto.  The inverse
limit is therefore a nonempty closed subset of the compact metric product
$\prod_nY^{(n)}$, and the coordinate projections are onto.

We next establish the recursive identification.  We first show two inverse-limit facts for
the present surjective system.

\emph{Probability measures.}  For any compact space $K$, let
$\mathcal C(K)$ denote the space of continuous real-valued functions on $K$,
equipped with the supremum norm.  Let
$X=\varprojlim(X_n,p_n)$ be any inverse limit of compact metric spaces with
onto truncation maps $p_n$ and onto projections $\varrho_n:X\to X_n$.  The map described by 
\begin{equation}
\label{eq:measure-inverse-limit}
 \Delta(C\times X)\longrightarrow
 \varprojlim\bigl(\Delta(C\times X_n),
 (\operatorname{id}_C\times p_n)_\#\bigr)
 \quad \textrm{and} \quad
 \mu\longmapsto\bigl((\operatorname{id}_C\times \varrho_n)_\#\mu\bigr)_n
\end{equation}
takes, at each depth $n$, the joint distribution $\mu$ of current consumption $c$ and the full continuation $x$, and returns the joint distribution of $c$ and the depth-$n$ continuation $\varrho_n(x)$. The output is the sequence $(\mu_n)$ of those finite-depth distributions. 
The map in \eqref{eq:measure-inverse-limit} is a homeomorphism.  To see surjectivity, take a compatible family
$(\mu_n)$.  On the algebra of continuous cylinder functions on $C\times X$ (i.e., functions that take only a finite part of the distributions as input) 
define
\[
 L\bigl(f\circ(\operatorname{id}_C\times \varrho_n)\bigr):=\int f\,d\mu_n.
\]
The functional $L$ assigns an expected value to each finite-depth distribution. 
Compatibility of the family $(\mu_n)$ makes $L$ well defined.  Because every $\varrho_n$ is onto, positivity
of a cylinder function on $C\times X$ is equivalent to positivity of its
finite-level counterpart.  Hence $L$ is positive and has norm one.  The
cylinder functions contain the constants and separate points, and therefore
Stone--Weierstrass makes them uniformly dense in $\mathcal C(C\times X)$.
Hence $L$ extends uniquely to a positive norm-one functional on
$\mathcal C(C\times X)$, and the Riesz representation theorem gives a unique
$\mu\in\Delta(C\times X)$ with the prescribed marginals.  This also proves
injectivity.  The map in \eqref{eq:measure-inverse-limit} is continuous, so
compactness of its domain and Hausdorffness of its codomain make it a
homeomorphism.

\emph{Compact sets.}  For the same inverse system, the map described by 
\begin{equation}
\label{eq:hyperspace-inverse-limit}
 \cK(X)\longrightarrow\varprojlim(\cK(X_n),p_n)
 \quad \textrm{and} \quad A\longmapsto(\varrho_n(A))_n
\end{equation}
is also a homeomorphism, where $p_n$ on compact sets denotes the image map that applies $p_n$ to every point in the set.
For injectivity, note that
\[
 A=\bigcap_{n\ge0}\varrho_n^{-1}(\varrho_n(A)).
\]
Indeed, if $x$ belongs to the right side, the nonempty compact sets
$A\cap \varrho_n^{-1}(\{\varrho_n(x)\})$ are nested, so their intersection contains a
point of $A$ having every coordinate of $x$, hence equal to $x$.  Conversely,
from a compatible family of nonempty compact sets $A_n\subseteq X_n$ define
$A:=\{x\in X:\varrho_n(x)\in A_n\ \forall n\}$.  The restricted truncation maps
$A_{n+1}\to A_n$ are onto, so their inverse limit is nonempty. The inverse limit is exactly
$A$, and its projection onto each $A_n$ is onto.  Thus
$\varrho_n(A)=A_n$.  Continuity follows from continuity of the hyperspace image
maps, and compact--Hausdorff again turns the resulting continuous bijection
into a homeomorphism.

Apply \eqref{eq:measure-inverse-limit} to the inverse system
$(Y^{(n)},q_n)$.  It identifies sequences of acts that are consistent with
$\Delta(C\times\oY)$.  Apply \eqref{eq:hyperspace-inverse-limit} to the
resulting inverse system of act spaces. This identifies sequences of menus that are consistent with $\cK(\Delta(C\times\oY))$.  On the external-control branch, a
consistent sequence $(A_n,\mu_n)$ satisfies $\mu_n\in A_n$ at every level. Under
the preceding two homeomorphisms this is equivalent to $\mu\in A$, because a
compact set in the inverse limit consists exactly of the consistent sequences
whose coordinates lie in its finite-level projections.  Hence consistent
sequences in the external control tagged component are homeomorphic to
$\Psi^*(\oY)$.  Tags are preserved by every $q_n$ once $n\ge1$.

Finally, shifting a sequence $(x_0,x_1,x_2,\ldots)\in\oY$ to
$(x_1,x_2,\ldots)$ identifies $\oY$ homeomorphically with the inverse limit of
$F(Y^{(n)})=Y^{(n+1)}$.  Combining this shift with the act-, menu-, and
(menu,imposed act)-sequence homeomorphisms just proved gives \eqref{eq:Phi-homeomorphism}
and \eqref{eq:Phi-compatibility}.  This is the tagged analogue of the
construction in \citet[Appendix~A, Theorem~A1 and Lemmas~3--6]{GP2004}, with
the condition of preservation of set as well as imposed act included in the external-control component.

The metric \eqref{eq:recursive-metric-app} converges uniformly because
$d_n\le1$ and induces the product topology restricted to the inverse limit.
Compactness permits each compatible $d_n$ to be rescaled to satisfy the stated
bound.
\end{proof}

\bigskip
We now impose finite support.  Throughout, for any space $K$ we identify
each $k\in K$ with the degenerate lottery in $\Delta^0(K)$ concentrated at
$k$; thus $\sum_i p_i k_i$ denotes the corresponding finite-support lottery.
For $A\subseteq\oY$, let
\[
 \Psi_f(A):=
 \{B\in\cK(\Delta(C\times\oY)):B\subseteq\Delta^0(C\times A)\}
\]
and
\[
 \Psi^*_f(A):=
 \{(B,\mu):B\in\Psi_f(A),\ \mu\in B\}.
\]
Define the monotone operator on the complete lattice $2^{\oY}$ by
\begin{equation}
\label{eq:G-operator-app}
 G(A):=\Phi^{-1}\bigl(\Psi_f(A)\sqcup\Psi^*_f(A)\bigr).
\end{equation}

\begin{lemma}[Finite-support recursive domain]
\label{lem:finite-support-domain}
The greatest fixed point
\[
 Y:=\nu G
\]
exists and satisfies $Y=G(Y)$.  Under the homeomorphism $\Phi$, this identity
is exactly
\[
Y=Y_1\cup Y_1^\ast,
\quad \textrm{where }
Y_1=\cK\bigl(\Delta^0(C\times Y)\bigr)
\quad \textrm{and} \quad
Y_1^\ast=\{(y_1,\mu):y_1\in Y_1,\ \mu\in y_1\},
\]
with the two branches tagged.  These are identities satisfied by the primitive
domain.  The domain $Y$ carries the relative topology inherited from $\oY$.

In addition:
\begin{enumerate}[label=(\roman*),leftmargin=2em]
\item for $e\in Y^\ast$ define continuous maps
\[
 \iota_0^e(\ast):=e,\qquad
 \iota_{n+1}^e:=\Phi^{-1}\circ F(\iota_n^e),
\]
where $\iota_n^e:Y^{(n)}\to\oY$ attaches the continuation problem $e$ where the finite problem ends.  Then
$\pi_n\circ\iota_n^e=\operatorname{id}_{Y^{(n)}}$.  For $y\in Y$ the tail
replacement $\iota_n^e(\pi_n(y))$ 
belongs to $Y$, satisfies $\pi_n(\iota_n^e(\pi_n(y)))=\pi_n(y)$, and has no self-discretion after
depth $n$. Also, if $y\in Y^\ast$, then $\iota_n^e(\pi_n(y))\in Y^\ast$.
\item if $y,y'\in Y^\ast$ and $\alpha\in[0,1]$, their componentwise mixture
belongs to $Y^\ast$.  The same holds for every finite componentwise mixture.
\item for every $\gamma=(M,m)\in\cE$ and $y\in Y$, the canonical attachment
$\gamma\cdot y$ belongs to $Y_1^\ast$; if $y\in Y^\ast$, then
$\gamma\cdot y\in Y^\ast$.
\item for every $\gamma\in\cE$ there is a unique $e_\gamma\in Y^\ast$ such
that $e_\gamma=\gamma\cdot e_\gamma$.
\end{enumerate}
All current acts in these constructions remain finitely supported and all
current menus remain compact.
\end{lemma}

Note that no closedness or compactness of $Y$ is asserted or used. 
For $y\in Y$, $e\in Y^\ast$, and $n\ge0$, we write
\[
 y^{[n,e]}:=\iota_n^e\bigl(\pi_n(y)\bigr)
\]
for the tail replacement in part (i), which keeps the first $n$ layers of $y$ and continues with $e$ afterwards. For $y,y'\in Y$ we write $y=_n y'$ when $\pi_n(y)=\pi_n(y')$, that is, when the two problems agree through depth $n$.

The exposure pair $\gamma$ and the attachment $\gamma\cdot y$ are defined in Definitions \ref{def:current-exposure} and \ref{def:exposure-attachment}, respectively. 

\begin{proof}
Monotonicity of $G$ is immediate from
$A\subseteq A'\Rightarrow\Delta^0(C\times A)\subseteq\Delta^0(C\times A')$.
The Knaster--Tarski fixed-point theorem therefore gives a greatest fixed point and, equivalently,
\[
 Y=\nu G=\bigcup\{A\subseteq\oY:A\subseteq G(A)\}.
\]
The fixed-point identity $Y=G(Y)$, together with \eqref{eq:G-operator-app},
gives both directions of the displayed recursive description.  Compactness
here is compactness in the relative topology of the finite-support lottery space, which is
equivalent for a subset to compactness in the ambient weak topology.

For (i), compatibility \eqref{eq:Phi-compatibility} gives by induction
$\pi_n\circ\iota_n^e=\operatorname{id}$.  Hence $\pi_n(\iota_n^e(\pi_n(y)))=\pi_n(y)$.
To prove membership in $Y$, induct on $n$.  At $n=0$ the replacement is $e$.
At the induction step, every current act of $y$ has finite support.  The
replacement maps each continuation atom $y'$ to
$\iota_n^e(\pi_n(y'))$, which belongs to $Y$ by the induction hypothesis;
therefore the pushed-forward current act still has finite support in
$C\times Y$.  The act transformation is the restriction of a continuous
pushforward map, so the transformed current menu is the continuous image of
the original compact menu and is compact.  The root problem consequently
belongs to $G(Y)=Y$.  The same induction shows that the first $n$ layers keep
the original branch tags and that every deeper continuation is the
perpetual-external-control tail $e$. This proves the remaining assertions.

For (ii), a componentwise mixture of two finitely supported acts has support
contained in the union of their finite supports, and Minkowski mixing of two
compact menus is the continuous image of their product and hence compact.
Every continuation atom already lies in $Y^\ast$.  The set consisting of
$Y^\ast$ together with all its finite componentwise mixtures is therefore
post-fixed for the external-control version of the recursive operator. The
largest recursive external-control subdomain contains all those mixtures.

For (iii), if $m'=\sum_jp_j c_j$, then
$m'\otimes y=\sum_jp_j(c_j,y)$ is a finite-support act.  The map
$m'\mapsto m'\otimes y$ is continuous, so
$\{m'\otimes y:m'\in M\}$ is compact.  Its continuation atoms are all $y$.
This proves membership in $Y$, and if $y\in Y^\ast$ it proves recursive
external-control membership.

For (iv), define finite-depth problems recursively by $e_{\gamma,0}=\ast$ and,
for $n\ge0$, let $e_{\gamma,n+1}$ be the external-control depth-$(n+1)$
problem whose menu is
$\{m'\otimes e_{\gamma,n}:m'\in M\}$ and whose implemented act is
$m\otimes e_{\gamma,n}$.  The truncation definitions give
$q_n(e_{\gamma,n+1})=e_{\gamma,n}$, so these problems form a unique thread
$e_\gamma\in\oY$.  Compatibility of $\Phi$ gives
$\Phi(e_\gamma)=\gamma\cdot e_\gamma$.  The singleton set
$\{e_\gamma\}$ is post-fixed for $G$, since every $m'\in M$ is finitely
supported and every continuation is $e_\gamma$.  Thus $e_\gamma\in Y$, and
all its branch tags are external control, so $e_\gamma\in Y^\ast$.  Any other fixed
point has the same finite-depth truncations recursively and hence is equal to
$e_\gamma$.
\end{proof}

We next collect a number of finite-support facts used below.  Let $K$ be a subset of a
compact metric space $\overline K$; later $K=C\times Y^\ast$ and
$\overline K=C\times\oY$.  The set $\Delta^0(K)$ carries the topology inherited
from $\Delta(\overline K)$, and menus carry the induced Hausdorff topology.

\begin{lemma}[Finite-support acts and compact menus]
\label{lem:finite-support-topology}
The following hold.
\begin{enumerate}[label=(\roman*),leftmargin=2em]
\item If $\mu_n,\mu\in\Delta^0(K)$, then $\mu_n\to\mu$ in the relative weak
topology if and only if $\mE_{\mu_n}[f(k)]\to\mE_\mu[f(k)]$ for every bounded
continuous $f:K\to\mathbb R$.
\item If $s:\Delta^0(K)\to\mathbb R$ is affine and continuous, then
$k\mapsto s(k)$ is bounded and continuous and, for $\mu=\sum_i p_i k_i$,
\[
 s(\mu)=\mE_\mu[s(k)].
\]
\item For bounded continuous $f:K\to\mathbb R$, the maximum
$\max_{\nu\in A}\mE_\nu[f(k)]$ exists for every compact menu $A$ and depends
continuously on $A$ in the Hausdorff topology.
\item Finite mixtures of finite-support acts have finite support. Set-mixtures of compact
menus are compact. The convex hull $\operatorname{co}F$ is a compact menu whenever $F$ is
finite.  If $|F|\ge2$, then
\[
 \alpha F+(1-\alpha)\operatorname{co}F=\operatorname{co}F
 \qquad(0<\alpha\le1/|F|).
\]
Every compact menu $A$ and $\mu\in A$ admit finite internal approximations
$F_n$ with $\mu\in F_n\subseteq A$ and $F_n\to A$.
\end{enumerate}
Current-consumption marginalization, $y_1\mapsto M(y_1)$, and
$(y_1,\mu)\mapsto\gamma(y_1,\mu)$ are continuous on their domains.
For continuous $v$, so is $(y_1,\mu)\mapsto\kappa(\mu,y_1)$.
\end{lemma}

\begin{proof}
For (i), convergence of the expectations implies ambient weak convergence because
restrictions to $K$ of functions in $C(\overline K)$ are special cases.  Conversely, suppose $\mu_n\to\mu$ in $\Delta(\overline K)$ and
write the finite support of $\mu$ as $\{k_1,\ldots,k_N\}$.  Given bounded
continuous $f$ on $K$ and $\varepsilon>0$, choose pairwise disjoint ambient
open neighborhoods $O_i$ of $k_i$ such that $f$ varies by less than
$\varepsilon$ on $O_i\cap K$ and such that the boundaries carry no $\mu$
mass.  Weak convergence gives convergence of the masses of the $O_i$ and
vanishing mass outside their union.  Boundedness of $f$ then gives
$\mE_{\mu_n}[f(k)]\to\mE_\mu[f(k)]$.

For (ii), affinity gives the displayed finite-support formula and continuity
of the index $s$ follows from continuity of the embedding of $K$ into
$\Delta^0(K)$ by degenerate lotteries.  To reach a contradiction, suppose the 
index $s$ is unbounded above. Then we can choose $k_n$ with
$s(k_n)\ge n^2$ and fix $k_0\in K$.  Then
\[
 \mu_n=(1-n^{-1})k_0+n^{-1}k_n
 \longrightarrow k_0
\]
in the ambient weak topology, whereas affinity makes $s(\mu_n)$ unbounded,
contradicting continuity. Hence, $s$ is bounded above. The proof for the lower bound is analogous.

For (iii), existence of the max follows from compactness of $A$.  If $A_n\to A$ and
$\nu_n$ maximizes over $A_n$, choose $\nu'_n\in A$ with
$d(\nu_n,\nu'_n)\to0$.  Along any subsequence attaining the upper limit,
compactness of $A$ yields a further subsequence with $\nu'_n\to\nu\in A$.
Thus, $\nu_n\to\nu$, and part (i) gives convergence of the expectations.  This is
the upper-limit inequality.  Approximating a maximizer in $A$ by points of
$A_n$ gives the reverse inequality.

The closure assertions in (iv) follow from continuity of the relevant mixture
maps.  The convex hull identity follows because every point of
$\operatorname{co}F$ has some coefficient at least $1/|F|$ and can therefore
be written with weight $\alpha\le1/|F|$ on an element of $F$ and the remaining
weight on $\operatorname{co}F$.  Finally, since $A$ is a compact menu, there exists a finite $1/n$-net $F_n\subseteq A$. A finite support act can be included by adding it to $F_n$. Since $F_n$ is a subset of $A$ and every act in $A$ is within distance $1/n$ of an act in $F_n$, the Hausdorff distance between $A$ and $F_n$ is at most $1/n$. Hence, $\lim_{n\rightarrow \infty}F_n= A$.
The final continuity assertions follow from continuous pushforward to the current-consumption marginal and part (iii).
\end{proof}

\subsection{Act-level external-control benchmark}
\label{subsec:EC-benchmark}

Fix $h\in H$ and suppress the superscript $h$ on the restriction of
$\succsim^h$ to $Y^\ast$. By Axiom~\ref{ax:inv_no_choice} this restriction
coincides with that of the primitive preference, so
Axioms~\ref{ax:EC1}--\ref{ax:common_tail} hold for it.  Let $K=C\times Y^\ast$.  A polytope problem is
$(P,\mu)\in Y^\ast$ with $P=\operatorname{co}F$ for some finite
$F\subseteq\Delta^0(K)$. Denote the set of such problems by $\mathscr P$. Recall that for acts in
$\Delta^0(C\times Y^\ast)$, $c$ and $e'$ denote the current-consumption and
continuation coordinates of an element of the support.

\begin{theorem}[Act-level external-control representation]
\label{thm:EC-benchmark}
Suppose $\succsim$ satisfies Axioms~\ref{ax:EC1}--\ref{ax:EC3}.  Then there
exist bounded continuous functions
$\widetilde u,\widetilde v:C\times Y^\ast\to\mathbb R$ such that
\[
\widetilde V(y_1,\mu)
=
\mE_\mu[\widetilde u(c,e')]-
\left[
\max_{\nu\in y_1}\mE_\nu[\widetilde v(c,e')]-\mE_\mu[\widetilde v(c,e')]
\right]
\]

represents $\succsim$ on $Y^\ast$.  The function $\widetilde V$ is bounded,
continuous, and affine under componentwise mixtures.  If another pair
$\widetilde u',\widetilde v'$ has the same properties, then for some
$a>0$ and $b,d\in\mathbb R$,
\[
\widetilde u'=a\widetilde u+b,
\qquad
\widetilde v'=a\widetilde v+d.
\]
\end{theorem}

\begin{proof}
For finite menus, mixtures can enlarge the menu. We therefore establish indifference between a finite menu and its convex hull. This will allow us to work on the set of convex polytope problems $\mathscr P$, on which the mixture space theorem applies. The indifference between a finite menu and its convex hull is established in three claims.

\bigskip
\emph{Claim 1:}
If $A\subseteq B$ and $\mu\in A$, then
\begin{equation}
\label{eq:EC-monotonicity-c}
(A,\mu)\succsim(B,\mu).
\end{equation}
\emph{Proof of Claim 1:} Suppose that $(B,\mu)\succ(A,\mu)$. Then Axiom \ref{ax:EC3} (Costly Temptation) implies that
$(B\cup A,\mu)\sim(A,\mu)$. However, $B\cup A=B$, so this is equivalent to $(B,\mu)\sim(A,\mu)$, which contradicts the hypothesis of the proof. $\blacksquare$

\bigskip
\emph{Claim 2:} If $\mu,\nu\in A\cap B$, then 
\begin{equation}\label{eq:EC-act-invariance-c}
(A,\mu)\succsim(A,\nu) \quad\Longleftrightarrow\quad (B,\mu)\succsim(B,\nu).
\end{equation}
\emph{Proof of Claim 2:} 
By Axiom \ref{ax:EC1} (Independence),  
\[(A,\mu)\succsim(A,\nu)\Leftrightarrow (\frac{1}{2}A+\frac{1}{2}B,\frac{1}{2}\mu+\frac{1}{2}\nu)\succsim(\frac{1}{2}A+\frac{1}{2}B,\nu)\]
and 
\[(B,\mu)\succsim(B,\nu) \Leftrightarrow (\frac{1}{2}A+\frac{1}{2}B,\frac{1}{2}\mu+\frac{1}{2}\nu)\succsim (\frac{1}{2}A+\frac{1}{2}B,\nu). \]
The two right-hand sides are identical, hence the left-hand sides are equivalent. $\blacksquare$

\bigskip
\emph{Claim 3:} 
For a finite menu $F$ and an act $\mu\in F$,
\begin{equation}
\label{eq:EC-hull-c}
(F,\mu)\sim(\operatorname{co}F,\mu).
\end{equation}
\emph{Proof of claim 3:} When $|F|=1$ this is immediate.  If $|F|\ge2$, let
$\alpha=1/|F|\in(0,1)$. By Lemma~\ref{lem:finite-support-topology}(iv), 
$\alpha F+(1-\alpha)\operatorname{co}F=\operatorname{co}F$. By Axiom \ref{ax:EC1} (Independence), 
\[(\alpha F+(1-\alpha)\operatorname{co}F,\mu)\sim (\alpha \operatorname{co}F+(1-\alpha)\operatorname{co}F,\mu)\Leftrightarrow (F,\mu)\sim(\operatorname{co}F,\mu)\]
which establishes the result in \eqref{eq:EC-hull-c}. $\blacksquare$

\bigskip
We next show that we have an affine representation on polytopes.
Set mixtures of convex menus satisfy the usual mixture identities, and a
mixture of two polytopes is a polytope.  Thus $\mathscr P$ is a mixture set.
Axiom~\ref{ax:EC2} implies the Archimedean condition along every mixture path:
when $x\succ y\succ z$, the sets of $\lambda$ for which
$\lambda x+(1-\lambda)z\succ y$ and for which
$y\succ\lambda x+(1-\lambda)z$ are open and contain $1$ and $0$,
respectively.  The mixture-space theorem of \citet{HM1953} therefore gives existence of an
affine representation $V_{\mathscr P}$, unique up to positive affine
transformation when the order is nonconstant.

The representation is continuous in the relative topology.  Indeed, let
$x_n\to x$ in $\mathscr P$.  If there exist $x^+\succ x\succ x^-$, then for
every $\varepsilon>0$ small enough choose points $z^-,z^+$ on the mixture
segment $[x^-,x^+]$ with
\[
V_{\mathscr P}(x)+\varepsilon>V_{\mathscr P}(z^+)>V_{\mathscr P}(x)>V_{\mathscr P}(z^-)>V_{\mathscr P}(x)-\varepsilon.
\]
The strict upper and lower contour sets are open by Axiom~\ref{ax:EC2}, so eventually
$z^+\succ x_n\succ z^-$. Hence
$V_{\mathscr P}(x_n)\to V_{\mathscr P}(x)$.  At a global minimum or maximum
the same argument is one-sided, the other inequality following from
minimality or maximality.  The constant case is trivial.

\bigskip
We next show that the representation is separable across the menu and the implemented act. 
For polytopes $P,Q$ containing $\mu$ and $\nu$, 
\begin{equation}\label{pfeq1}
\tfrac12(P,\mu)+\tfrac12(Q,\nu)=\tfrac12(P,\nu)+\tfrac12(Q,\mu).\end{equation} 
Affinity gives that
\begin{equation}
\label{eq:EC-separation-c}
V_{\mathscr P}(P,\mu)-V_{\mathscr P}(P,\nu)
=
V_{\mathscr P}(Q,\mu)-V_{\mathscr P}(Q,\nu).
\end{equation}
Fix $\mu^0\in\Delta^0(C\times Y^*)$ and define
\[
s(\mu):=
V_{\mathscr P}(\operatorname{co}\{\mu,\mu^0\},\mu)
-
V_{\mathscr P}(\operatorname{co}\{\mu,\mu^0\},\mu^0).
\]
Since $\mu,\mu^0$ are elements of both $\operatorname{co}\{\mu,\mu^0\}$ and $\operatorname{co}\{\mu,\nu,\mu^0\}$, we can apply \eqref{eq:EC-separation-c} to obtain that 
\begin{equation}\label{pfeq2}
V_{\mathscr P}(\operatorname{co}\{\mu,\nu,\mu^0\},\mu)
-
V_{\mathscr P}(\operatorname{co}\{\mu,\nu,\mu^0\},\mu^0) = s(\mu).\end{equation}
Similarly, $\nu,\mu^0$ are elements of both $\operatorname{co}\{\nu,\mu^0\}$ and $\operatorname{co}\{\mu,\nu,\mu^0\}$, so \eqref{eq:EC-separation-c} gives that 
\begin{equation}\label{pfeq3}
V_{\mathscr P}(\operatorname{co}\{\mu,\nu,\mu^0\},\nu)
-
V_{\mathscr P}(\operatorname{co}\{\mu,\nu,\mu^0\},\mu^0) = s(\nu).\end{equation}
For any polytope $P$ containing $\mu,\nu$, applying \eqref{pfeq1} with $Q=\operatorname{co}\{\mu,\nu,\mu^0\}$ as well as \eqref{pfeq2} and \eqref{pfeq3} gives that whenever $\mu,\nu\in P$,
\[
V_{\mathscr P}(P,\mu)-V_{\mathscr P}(P,\nu)=s(\mu)-s(\nu).
\]
Hence, the utility difference between implementing $\mu$ vs.\ $\nu$ from the same polytope menu does not depend on the menu. 

To see affinity explicitly, fix a convex polytope $P$ containing
$\mu,\nu,\mu^0$.  Since $P$ is convex,
$\alpha(P,\mu)+(1-\alpha)(P,\nu)=(P,\alpha\mu+(1-\alpha)\nu)$.
Affinity of $V_{\mathscr P}$ and the preceding difference identity therefore give
\[
 s(\alpha\mu+(1-\alpha)\nu)
 =\alpha s(\mu)+(1-\alpha)s(\nu).
\]
Continuity follows from continuity of $V_{\mathscr P}$ and of
$\mu\mapsto\operatorname{co}\{\mu,\mu^0\}$.  Hence
\begin{equation}\label{pfeq4}
V_{\mathscr P}(P,\mu)=s(\mu)+\phi(P)
\end{equation}
for a continuous menu term $\phi$. Affinity of $\phi$ under set mixtures follows from affinity of $V_{\mathscr P}$.
Define
\[
u(\mu):=V_{\mathscr P}(\{\mu\},\mu)\qquad \textrm{ and } 
\qquad t(\mu):=s(\mu)-u(\mu).
\]
Using \eqref{pfeq4}, we have that 
\[t(\mu)=s(\mu)-V_{\mathscr P}(\{\mu\},\mu)=-\phi(\{\mu\}).
\]
Both $u(\cdot)$ and $t(\cdot)$ are continuous affine functionals on $\Delta^0(C\times Y^*)$.  Now, by
Lemma~\ref{lem:finite-support-topology}(ii), there exist bounded continuous point
indices $\widetilde u,\widetilde v$ with
\[
u(\mu)=\mE_\mu[\widetilde u(c,e)]\]
and
\[t(\mu)=\mE_\mu[\widetilde v(c,e)].
\]

\bigskip
We next show that the negative menu term on the convex hull of two acts
equals the larger of their temptation indices.  For a nonempty finite
menu $F$ and $\mu\in F$, define
\[
V(F,\mu):=V_{\mathscr P}(\operatorname{co}F,\mu).
\]
By \eqref{eq:EC-hull-c}, this function represents the order over finite-menu
problems.
For finite menus $A,B$ containing the implemented act $\mu$, completeness of $\succsim$ and Axiom \ref{ax:EC3} 
(Costly Temptation) imply that
\begin{equation}
\label{eq:EC-union-c}
V(A\cup B,\mu)=\min\{V(A,\mu),V(B,\mu)\}.
\end{equation}

\bigskip
\emph{Claim 4:} 
\begin{equation}
\label{eq:EC-two-act-c}
-\phi(\operatorname{co}\{\mu,\nu\})=\max\{t(\mu),t(\nu)\}.
\end{equation}
\emph{Proof of Claim 4:} Set $P=\operatorname{co}\{\mu,\nu\}$.
Claim 1, applied to each singleton and the binary menu, gives
\[
u(\mu)\ge s(\mu)+\phi(P)
\quad \textrm{and} \quad
u(\nu)\ge s(\nu)+\phi(P).
\]
Since $t=s-u$, it follows that
$-\phi(P)\ge\max\{t(\mu),t(\nu)\}$.

Suppose the inequality is strict.  For $\alpha\in(0,1)$, let
\[
\nu_\alpha=\alpha\mu+(1-\alpha)\nu,
\qquad
P_\alpha=\operatorname{co}\{\mu,\nu_\alpha\},
\quad \textrm{and}\quad
Q_\alpha=\operatorname{co}\{\nu,\nu_\alpha\}.
\]
Because $P_\alpha=\alpha\{\mu\}+(1-\alpha)P$, affinity of $\phi$ gives
\begin{equation}\label{pfeq5}
-\phi(P_\alpha)
=\alpha t(\mu)+(1-\alpha)[-\phi(P)]
<-\phi(P).
\end{equation}
The finite menu $\{\mu,\nu,\nu_\alpha\}$ contains the implemented act
$\nu_\alpha$ and has convex hull $P$.  Therefore,
\begin{equation}\label{pfeq6}
V(\{\mu,\nu,\nu_\alpha\},\nu_\alpha)
=V_{\mathscr P}(P,\nu_\alpha)
=s(\nu_\alpha)+\phi(P).
\end{equation}
Apply \eqref{eq:EC-union-c} to the menus
$\{\mu,\nu_\alpha\}$ and $\{\nu,\nu_\alpha\}$, both of which contain
$\nu_\alpha$.  Using \eqref{pfeq6} and canceling $s(\nu_\alpha)$ yields
\begin{equation}\label{pfeq7}
\phi(P)=\min\{\phi(P_\alpha),\phi(Q_\alpha)\}.
\end{equation}
Equation~\eqref{pfeq5} implies $\phi(P_\alpha)>\phi(P)$, so
\eqref{pfeq7} gives $\phi(Q_\alpha)=\phi(P)$ for every $\alpha\in(0,1)$.
As $\alpha\downarrow0$, $\nu_\alpha\to\nu$ and
$Q_\alpha\to\{\nu\}$.  Continuity of $\phi$ therefore gives
$\phi(P)=\phi(\{\nu\})=-t(\nu)$, contradicting the strict inequality.
$\blacksquare$

\bigskip
Repeated use of
\eqref{eq:EC-union-c} now yields, for every finite $F$ and $\mu\in F$,
\begin{equation}
\label{eq:EC-finite-c}
V(F,\mu)=s(\mu)-\max_{\nu\in F}t(\nu).
\end{equation}

\bigskip
We now extend to general compact menus.
For arbitrary $(A,\mu)\in Y^\ast$, define
\begin{equation}
\label{eq:EC-compact-c}
\widetilde V(A,\mu):=s(\mu)-\max_{\nu\in A}t(\nu).
\end{equation}
By Lemma~\ref{lem:finite-support-topology}(iii), this function is bounded and continuous.
Affinity of $t$ gives affinity under componentwise mixtures.  

It remains to
show that $\widetilde V(A,\mu)$ represents the original order, including ties. 
Let $x=(A,\mu)$ and $y=(B,\nu)$. Suppose first that $\widetilde V(x)>\widetilde V(y)$.  Take finite
approximations $x_n=(F_n,\mu)$ of $x$ with $F_n\subseteq A$ and $y_n=(G_n,\nu)$ of $y$ with $G_n\subseteq B$. Note that the
original implemented act is retained in each approximation.  The values of the approximations converge to those of $x$ and $y$.  Choose
numbers $c,d$ such that $\widetilde V(x)>c>d>\widetilde V(y)$.  For some fixed large
$N$, $\widetilde V(x_N)>c>d>\widetilde V(y_N)$. Since finite-menu problems
are closed under componentwise mixtures and \eqref{eq:EC-finite-c} is affine,
there are fixed finite-menu problems $z_c$ and $z_d$ with values $c$ and $d$, respectively.  For all
large $n$,
\[
x_n\succ z_c\succ z_d\succ y_n.
\]
By Axiom \ref{ax:EC2}, the weak contour sets are closed, which gives $x\succsim z_c$ and $z_d\succsim y$. Then, since
$z_c\succ z_d$, transitivity gives $x\succ y$. Hence, $\widetilde V(x)>\widetilde V(y)\Rightarrow x\succ y$. The proof when $\widetilde V(x)<\widetilde V(y)$ is symmetric.

Now suppose $\widetilde V(x)=\widetilde V(y)=k$.  If some $z$ has value 
$\widetilde V(z)<k$, then for $\lambda\uparrow1$ the mixtures
$x_\lambda=\lambda x+(1-\lambda)z$ and
$y_\lambda=\lambda y+(1-\lambda)z$ satisfy $\widetilde V(x_\lambda)<k$ and $\widetilde V(y_\lambda)<k$
Hence, $y\succ x_\lambda$ and $x\succ y_\lambda$.  Closed contour sets yield
$y\succsim x$ and $x\succsim y$, hence $x\sim y$.  If $k$ is a global minimum but the range is
nonconstant, mix instead with a point above $k$.  If the range is constant,
all finite-menu problems are mutually indifferent by \eqref{eq:EC-finite-c}.
Every compact-menu problem is a limit of such problems, so closed upper and
lower contour sets imply universal indifference.  Hence equal values imply
indifference in every case, and $\widetilde V$ represents $\succsim$.

To see that $x\succ y$ implies $\widetilde V(x)> \widetilde V(y)$, suppose that $\widetilde V(x)\leq \widetilde V(y)$. This has already been shown to imply that $y\succsim x$. It follows that $x\succsim y$ if and only if $\widetilde V(x)\geq \widetilde V(y)$, hence $\widetilde V$ represents the original order. 

The last step shows uniqueness.
If the order is nonconstant, mixture-space uniqueness on $\mathscr P$ gives
$\widetilde V'=a\widetilde V+b$ on $\mathscr P$.  Singleton problems imply
$\widetilde u'=a\widetilde u+b$.  Comparing a singleton with the same
implemented act in a two-act menu, in both orientations, identifies signed
temptation differences and yields
$\widetilde v'=a\widetilde v+d$.  If the order is constant, singleton and
two-act comparisons force both pairs of indices to be constant, and the same
form follows after arbitrary $a>0$.
\end{proof}

Theorem \ref{thm:EC-benchmark} gives that
\begin{equation}
\label{eq:EC-binary-c}
\begin{aligned}
\widetilde V^h(\{\mu\},\mu)&=\mE_\mu[\widetilde u^h(c,e)],\\
\widetilde V^h(\{\mu,\nu\},\mu)
&=\mE_\mu[\widetilde u^h(c,e)]-\max\{\mE_\nu[\widetilde v^h(c,e)]-\mE_\mu[\widetilde v^h(c,e)],0\}.
\end{aligned}
\end{equation}

\subsection{Nonconstant singleton order}\label{subsec:extra}
The proof of Lemma \ref{lem:initial-tail-nondegeneracy} below requires that the order on singleton external control problems is nonconstant.  The required nondegeneracy is obtained from initial interiority. 
Since interiority is defined via self-discretion problems, the argument in this subsection uses some of the self-discretion axioms.  
Recall that $\mathcal F^h$ is the revealed feasible set at history $h$, and that a history $h$ is interior if $\mathcal I^{h}(\mu)\neq\emptyset$ for some $\mu\in\Delta^0(C\times Y^*)$.

\begin{lemma}[Singleton calibration]
\label{lem:initial-tail-nondegeneracy}
Under Axioms~\ref{ax:EC1}--\ref{ax:EC3},
\ref{ax:external_control_attainment}, and
\ref{ax:no_benefit_external_control}, if the initial history is interior, then it holds that
\begin{enumerate}[label=(\roman*),leftmargin=2em]
\item for every $\mu\in\Delta^0(C\times Y^\ast)$,
$\mu\in\mathcal F^{\emptyset}(\{\mu\})$ and
$\{\mu\}\sim^{\emptyset}(\{\mu\},\mu)$;
\item at the empty history, the order on singleton external-control problems is
nonconstant, and so is the temptation index $\widetilde v^{\emptyset}$.
\end{enumerate}
\end{lemma}

\begin{proof}
By initial interiority there exists acts $a,b$ for which $b\in\mathcal I^{\emptyset}(a)$. Hence, by definition of $\mathcal I^{\emptyset}$, some $\alpha\in(0,1)$ exists such that 
$d=(1-\alpha)a+\alpha b\in\mathcal S^{\emptyset}(a)$.  
By Theorem~\ref{thm:EC-benchmark}, for a singleton menu $\{\mu\}$, $\max_{\nu\in\{\mu\}} \mE_\nu[\widetilde v^h(c,e)]=\mE_\mu[\widetilde v^h(c,e)]$, that is, a singleton menu generates zero temptation exposure, whereas every exposure penalty is nonnegative.  The 
definition of $\unlhd^{\emptyset}$ therefore ranks the exposure of any
singleton menu weakly below that of the pair $(a,d)$.  Since $d$ is resisted when paired with $a$, part (i) of 
Definition~\ref{def:revealed-feasibility} implies that any singleton act menu is
revealed feasible. Axioms \ref{ax:external_control_attainment} (External-Control Attainment) and
\ref{ax:no_benefit_external_control} (No Benefit from External Control for Feasible Acts) then give that
$\{\mu\}\sim^{\emptyset}(\{\mu\},\mu)$.

For the resisted pair $(a,d)$, reflexivity of the exposure order makes
$a\in\mathcal F^{\emptyset}(\{a,d\})$.  Hence
\[
(\{a\},a)\succ^{\emptyset}(\{a,d\},a),
\quad \textrm{and} \quad
(\{a\},a)\succ^{\emptyset}(\{d\},d).
\]
The first inequality and \eqref{eq:EC-binary-c} imply
$\mE_d[\widetilde v^\emptyset(c,e)]>\mE_a[\widetilde v^\emptyset(c,e)]$. 
The second inequality shows that the order on singleton
external-control problems is nonconstant.
\end{proof}

\subsection{Recursive structure on the perpetual external-control tail}
\label{subsec:tail-identification}

\begin{lemma}[Perpetual external-control recursion]
\label{lem:tail-identification}
Suppose Axioms~\ref{ax:EC1}--\ref{ax:inv_no_choice} and
\ref{ax:external_control_attainment}--\ref{ax:exposure_sufficiency} hold, and that the initial history is interior.
Then there exist continuous $u:C\to\mathbb R$, continuous nonconstant
$v:C\to\mathbb R$, $\delta\in(0,1)$, and bounded continuous
$V^\ast:Y^\ast\to\mathbb R$ such that, for every history $h$,
$V^\ast$ represents $\succsim^h$ on $Y^\ast$ and
\begin{equation}
\label{eq:tail-recursion-c}
V^\ast(y_1,\mu)=\mE_\mu\!\left[u(c)+\delta V^\ast(e')\right]-\kappa(\mu,y_1),
\end{equation}
where
\begin{equation}
\label{eq:kappa-c}
\kappa(\mu,y_1)
=
\max_{\nu\in y_1}\mE_\nu[v(c)]
-
\mE_\mu[v(c)].
\end{equation}
For fixed $u,v$, and $\delta$, $V^\ast$ is the unique bounded solution to
\eqref{eq:tail-recursion-c}.
\end{lemma}

\begin{proof}
Theorem~\ref{thm:EC-benchmark} gives at each history an external-control
representation applied at the act-level with indices $\widetilde u^h,\widetilde v^h$.  We show invariance over histories of these
representations in four steps.

We first show that the direct utility of the implemented act can be decomposed into utility of current consumption and utility of continuation problems. Fix a reference consumption $c_0\in C$ and a reference continuation problem $e'_0\in Y^*$, and define $u^h(c):=\widetilde u^h(c,e'_0)$ and $\widehat V^h(e'):=\widetilde u^h(c_0,e')-\widetilde u^h(c_0,e'_0)$. 
Axiom \ref{ax:common_tail}
(Zero-Shortfall Separability), implies the rectangle identity 
\[
\widetilde u^h(c,e')+\widetilde u^h(c_0, e'_0)
=
\widetilde u^h(c_0,e')+\widetilde u^h(c, e'_0).
\]
Thus
\begin{equation}
\label{eq:additive-tail-c}
\widetilde u^h(c,e')=u^h(c)+\widehat V^h(e')
\end{equation}
for continuous $u^h$ and $\widehat V^h$.  For fixed $c$, let
\[
D_c(e'):=(\{(c,e')\},(c,e'))\in Y^\ast.
\]
Since $D_c(e')=(\{c\},c)\cdot e'$, Axiom \ref{ax:inv_no_choice} (Stationarity under Perpetual External Control) gives
\[
e'\succsim^h \tilde e'
\quad\Longleftrightarrow\quad
D_c(e')\succsim^h D_c(\tilde e').
\]
By \eqref{eq:EC-binary-c}, the representation over singleton problems is affine. 
Axiom \ref{ax:tail_time} (Indifference to Timing) then makes $\widehat V^h$ affine under componentwise mixtures.

Axiom~\ref{ax:inv_no_choice} (Stationarity under Perpetual External Control) makes the order on $Y^\ast$ independent of $h$. We fix one
numerical representation $V^\ast$ of that common order and use the uniqueness
part of Theorem~\ref{thm:EC-benchmark} to normalize every history-specific
external-control representation to this same $V^\ast$.  Singleton menus have
zero temptation penalty, so for every finite-support act $\rho$,
\[
V^\ast(\{\rho\},\rho)=\mE_\rho[\widetilde u^h(c,e)].
\]
Hence $\widetilde u^h$ is independent of $h$ pointwise. It follows that in
\eqref{eq:additive-tail-c} we may write $u$ and $\widehat V$ without history
superscripts.

We next obtain the discount factor $\delta$ and show that $\delta\leq 1$. 
Both $V^\ast$ and $\widehat V$ represent the same order on external continuation problems and are affine.
The singleton external-control problems
$\{(\{\rho\},\rho):\rho\in\Delta^0(C\times Y^\ast)\}$ form a genuine mixture
set, and the order on these is nonconstant by
Lemma~\ref{lem:initial-tail-nondegeneracy}.  The uniqueness properties of the mixture space theorem therefore
gives $\widehat V=\delta V^\ast+b$ on that set for some $\delta>0$.
To extend the identity to arbitrary $e\in Y^*$, choose a singleton problem $\sigma$ whose
$V^\ast$-value is interior to the nondegenerate interval of singleton-values.  For
arbitrary $e\in Y^\ast$, mix $e$ with $\sigma$ by a sufficiently small
positive weight that the resulting $V^\ast$-value is attained by a singleton
problem.  Affinity and indifference then give the same affine relation at
$e$.  Absorbing $b$ into $u$ gives
\begin{equation}
\label{eq:u-tail-c}
\widetilde u^h(c,e)=u(c)+\delta V^\ast(e)
\qquad\text{for every }h.
\end{equation}

We next show that boundedness of $V^\ast$ implies $\delta\le1$. Define $D_c^n(e)$ by 
\[D_c^0(e):=e \quad \textrm{and} \quad D_c^{n+1}(e):=D_c(D_c^n(e)). \]
 Suppose $\delta>1$. For $e,e'$ such that
$V^\ast(e)\ne V^\ast(e')$,
\[
V^\ast(D_c^n(e))-V^\ast(D_c^n(e'))
=\delta^n[V^\ast(e)-V^\ast(e')]
\]
would then be unbounded, a contradiction.

We now obtain the temptation index $v$. 
Let
$\tau^h(\rho)=\mE_\rho[\widetilde v^h(c,e)]$.  Under the common normalization, define the loss in utility from being tempted by $\sigma$ when implementing $\rho$ by 
\[
L(\rho,\sigma)
:=V^\ast(\{\rho\},\rho)-V^\ast(\{\rho,\sigma\},\rho)
=[\tau^h(\sigma)-\tau^h(\rho)]_+.
\]
Applying the same identity in the reverse orientation gives
\begin{equation}
\label{eq:signed-temp-c}
\tau^h(\sigma)-\tau^h(\rho)
=L(\rho,\sigma)-L(\sigma,\rho).
\end{equation}
Since the right-hand-side is independent of $h$, it follows that temptation differences do not depend on $h$.  Normalize one reference act
to have temptation value zero at every history and write the resulting common
affine functional as $\tau$.

Now consider acts $\nu$ and $\eta$ for which $[\nu]^C=[\eta]^C$. Then
$M(\{\nu\})=M(\{\nu,\eta\})$. Hence, Axiom \ref{ax:exposure_sufficiency} (Temptation is Current) gives that 
$(\{\nu\},\nu)\sim^h(\{\nu,\eta\},\nu)\Leftrightarrow V^*(\{\nu\},\nu) = V^*(\{\nu,\eta\},\nu)\Leftrightarrow L(\nu,\eta)=0$. Likewise,   
$(\{\eta\},\eta)\sim^h(\{\nu,\eta\},\eta)\Leftrightarrow V^*(\{\eta\},\eta) = V^*(\{\nu,\eta\},\eta)\Leftrightarrow L(\eta,\nu)=0$. It follows that 
$\tau(\eta)=\tau(\nu)$.  For a fixed continuation problem $e^0\in Y^\ast$ define 
\[
v(c):=\tau(c,e^0).
\]
Then $v$ is continuous, independent of $e^0$, and
\begin{equation}\label{eq:taurhoex}
\tau(\rho)=\mE_\rho[v(c)].
\end{equation}
Since the initial history is interior, property (ii) of Lemma \ref{lem:initial-tail-nondegeneracy} gives that $v$ is nonconstant.

It remains to exclude $\delta=1$.  If $\delta=1$, iterating $D_c$ in
\eqref{eq:u-tail-c} gives
$V^\ast(D_c^n(e))=n u(c)+V^\ast(e)$, so boundedness forces $u\equiv0$.
Since $v$ is nonconstant, we can choose $c,\tilde c \in C$ such that $v(\tilde c)>v(c)$. Let $B_{c,\tilde c}(e):=(\{(c,e),(\tilde c,e)\},(c,e))$ be the problem that implements $(c,e)$ while the more tempting act $(\tilde c,e)$ is available, and define $B^n_{c,\tilde c}(e)$ by 
\[B^{1}_{c,\tilde c}(e):= B_{c,\tilde c}(e) \quad \textrm{and} \quad B^{n+1}_{c,\tilde c}(e):=B_{c,\tilde c}(B^n_{c,\tilde c}(e)).\] 
With $\delta=1$ and $u\equiv0$, each application of $B_{c,\tilde c}$ lowers the value by the shortfall $v(\tilde c)-v(c)>0$. Iteration gives
\[
V^\ast(B_{c,\tilde c}^n(e))
=V^\ast(e)-n\left(v(\tilde c)-v(c)\right),
\]
which converges to $-\infty$. This contradicts boundedness of $V^*$. 
Hence $\delta\in(0,1)$.

Substitution of \eqref{eq:u-tail-c} and \eqref{eq:taurhoex} into
Theorem~\ref{thm:EC-benchmark} gives
\eqref{eq:tail-recursion-c}--\eqref{eq:kappa-c}.  Finally, let $\ell^\infty(Y^*)$ be the space of all bounded real-valued functions on $Y^*$ and let $\mathcal C_b(Y^\ast)$ be the space of bounded continuous real-valued functions on $Y^*$. Let $T$ denote the operator on $\ell^\infty(Y^\ast)$ defined by
the right side of \eqref{eq:tail-recursion-c}.  It is a
$\delta$-contraction and therefore has a unique bounded fixed point.  By
Lemma~\ref{lem:finite-support-topology}, $T$ maps $\mathcal C_b(Y^\ast)$ into itself. The
restriction of $T$ to that closed subspace is again a contraction and hence has a
continuous fixed point. Since $\mathcal C_b(Y^\ast)$ is a subspace of $\ell^\infty(Y^\ast)$, by uniqueness in $\ell^\infty(Y^\ast)$ the two
fixed points coincide.  Thus the bounded solution $V^\ast$ is continuous.
\end{proof}

\bigskip
For an exposure pair $\gamma=(M,m)$ define its current shortfall by
\begin{equation}
\label{eq:kappa-exposure-c}
\kappa^C(\gamma)
:=
\max_{q\in M}\mE_q[v(c)]-
\mE_m[v(c)].
\end{equation}
Then $\kappa(\mu,y_1)=\kappa^C(\gamma(y_1,\mu))$.

\subsection{Revealed exposure, willpower, and self-discretion}
\label{subsec:feasibility_identification}

\begin{lemma}[Revealed exposure order]
\label{lem:exposure-order}
For every history $h$ and all $\gamma,\tilde \gamma\in\cE$,
\[
\gamma\unlhd^h\tilde\gamma
\quad\Longleftrightarrow\quad
\kappa^C(\gamma)\le\kappa^C(\tilde\gamma).
\]
The order is therefore independent of $h$ and of the reference continuation
used in Definition~\ref{def:revealed-exposure-order}.  Moreover, for
$\gamma=(M,m)$ and any $e',\tilde e'\in Y^\ast$,
\[
\gamma\cdot e'\sim^h(\{m\otimes e'\},m\otimes e')
\quad\Longleftrightarrow\quad
\gamma\cdot \tilde e'\sim^h(\{m\otimes \tilde e'\},m\otimes \tilde e').
\]
\end{lemma}

\begin{proof}
For any $e'\in Y^\ast$, Lemma~\ref{lem:tail-identification} gives
\[V^\ast(\gamma\cdot e')
=
\mE_m\!\left[u(c)+\delta V^\ast(e')\right]-\kappa^C(\gamma),\]
and 
\[V^\ast(\{m \otimes e'\},m \otimes e')= \mE_m\!\left[u(c)+\delta V^\ast(e')\right],\]
since a singleton menu has zero temptation exposure.   This proves both claims.
\end{proof}

\bigskip
For $\mu\in\Delta^0(C\times Y^\ast)$ write the reward and temptation of act $\mu$ as 
\begin{equation}\label{eq:rewardtemptation}
r(\mu):=\mE_\mu\!\left[u(c)+\delta V^\ast(e)\right],
\quad \textrm{respectively} \quad
t(\mu):=\mE_\mu[v(c)].
\end{equation}
Thus
\begin{equation}
\label{eq:tail-binary-c}
V^\ast(y_1,\mu)=r(\mu)-\kappa(\mu,y_1),
\qquad
\kappa(\mu,\{\mu,\nu\})=[t(\nu)-t(\mu)]_+.
\end{equation}

\begin{lemma}[Benchmark bridge]
\label{lem:benchmark-bridge}
Assume the Sirens Postulate and
Axioms~\ref{ax:external_control_attainment}--
\ref{ax:no_benefit_external_control}.  Then:
\begin{enumerate}[label=(\roman*),leftmargin=2em]
\item every history is exactly one of interior or depleted;
\item for every $h$ and $\mu\in\Delta^0(C\times Y^\ast)$,
$\mu\in\mathcal F^h(\{\mu\})$ and
$\{\mu\}\sim^h(\{\mu\},\mu)$;
\item for every $y_1\in Y_1$ there is
$\mu^0\in\mathcal F^h(y_1)$ such that
\[
y_1\sim^h(y_1,\mu^0)
\quad\text{and}\quad
(y_1,\mu^0)\succsim^h(y_1,\mu)
\quad\forall\mu\in\mathcal F^h(y_1);
\]
\item if $b\in\mathcal S^h(a)$, then $h$ is interior,
$a\in\mathcal F^h(\{a,b\})$, $t(b)>t(a)$, and $r(a)>r(b)$.
\end{enumerate}
\end{lemma}

\begin{proof}
For an interior history $h$, $\mathcal I^h(\mu)\neq \emptyset$ for some $\mu$. For $\nu\in \mathcal I^h(\mu)$ and some $\alpha\in(0,1)$, $\alpha\nu+(1-\alpha)\mu\in \mathcal S^h(\mu)$. Hence $\mathcal S^h(\mu)\neq \emptyset$, that is, history $h$ is nondepleted. 
Conversely, take any nondepleted history $h$. By the Sirens Postulate there exists an act $\mu$ for which $\mathcal I^h(\mu)\neq \emptyset$. Hence, every nondepleted history
is interior.  This proves (i).

At an interior history, a singleton exposure has shortfall zero and hence,
by Lemma~\ref{lem:exposure-order}, has no greater exposure than any exposure pair. If $h$ is interior, $\mathcal S^h(a)\neq \emptyset$ for some act $a$. By part (i) of Definition~\ref{def:revealed-feasibility}, every act $\mu$ is thus revealed feasible in the menu $\{\mu\}$. 
At a depleted history, the  problems on the left-hand-side and right-hand-side of the indifference in \eqref{eq:revealed-feasibility-depleted} are identical. 
Axiom \ref{ax:external_control_attainment} (External-Control Attainment) and \ref{ax:no_benefit_external_control} (No Benefit from External Control) then yield the indifference in (ii).  The same two axioms immediately give
(iii) by transitivity.

If $b\in\mathcal S^h(a)$, the history is nondepleted and hence interior.
Reflexivity of $\unlhd^h$ gives $a\in\mathcal F^h(\{a,b\})$.  Combining
(iii) and (ii) with
$\{a\}\succ^h\{a,b\}\succ^h\{b\}$ yields
\[
(\{a\},a)\succ^h(\{a,b\},a),
\quad \textrm{and} \quad
(\{a\},a)\succ^h(\{b\},b).
\]
Equation~\eqref{eq:tail-binary-c} gives $t(b)>t(a)$ from the first comparison
and $r(a)>r(b)$ from the second.
\end{proof}

\begin{definition}[Revealed willpower]
\label{def:one-shot-bound}
At an interior history define
\[
\mathcal R^h
:=
\{\kappa(a,\{a,b\}):
 a\in\Delta^0(C\times Y^\ast),\ b\in\mathcal S^h(a)\}
\quad \textrm{and}\quad
w^h:=\sup\mathcal R^h.
\]
At a depleted history let $w^h:=0$.
\end{definition}

Note that at an interior history $\mathcal R^h$ is nonempty and contained in
$(0,\osc(v)]$ by Lemma~\ref{lem:benchmark-bridge}(iv).

\begin{proposition}[Revealed cutoff and exact feasibility]
\label{prop:feasibility-exactness}
Under the hypotheses in Theorem~\ref{thm:DWP-representation}(i), for every
history $h$:
\begin{enumerate}[label=(\roman*),leftmargin=2em]
\item $h$ is depleted iff $w^h=0$, and is interior iff $w^h>0$;
\item if $h$ is interior, then
$\mathcal R^h=(0,w^h]$;
\item for every $y_1\in Y_1$ and $\mu\in y_1$,
\begin{equation}
\label{eq:feasibility-exact-c}
\mu\in\mathcal F^h(y_1)
\quad\Longleftrightarrow\quad
\kappa(\mu,y_1)\le w^h;
\end{equation}
\item if $h$ is interior and $t(b)>t(a)$, 
\begin{align}
b\in\mathcal S^h(a)
&\quad\Longleftrightarrow\quad r(a)-r(b)>t(b)-t(a)>0\ \text{ and }\ t(b)-t(a)\le w^h,
\label{eq:S-cutoff-c}\\
b\in\mathcal I^h(a)
&\quad\Longleftrightarrow\quad r(a)-r(b)>t(b)-t(a)>w^h.
\label{eq:I-cutoff-c}
\end{align}
Consequently, whenever $\mathcal I^h(a)\ne\emptyset$,
\[
w^h=\inf\{\kappa(a,\{a,b\}):b\in\mathcal I^h(a)\}.
\]
\end{enumerate}
\end{proposition}

\begin{proof}
Applying Lemma~\ref{lem:exposure-order} at an interior history, part (i) of Definition~\ref{def:revealed-feasibility} gives
\begin{equation}
\label{eq:F-R-c}
\mu\in\mathcal F^h(y_1)
\quad\Longleftrightarrow\quad
\kappa(\mu,y_1)\le d\ \text{ for some }d\in\mathcal R^h.
\end{equation}
At a depleted history, part (ii) of  Definition~\ref{def:revealed-feasibility} gives that 
\begin{equation}
\label{eq:F-zero-c}
\mu\in\mathcal F^h(y_1)
\quad\Longleftrightarrow\quad 
\gamma(y_1,\mu)\cdot e^0 \sim^h (\{[\mu]^C \otimes e^0\}, [\mu]^C \otimes e^0).
\end{equation}
Since $V^*(\gamma(y_1,\mu)\cdot e^0)=V^*(\{[\mu]^C \otimes e^0\}, [\mu]^C \otimes e^0)+\kappa(\mu,y_1)$, the indifference is equivalent to $\kappa(\mu,y_1)=0.$
This already proves \eqref{eq:feasibility-exact-c} at depleted histories and,
with Definition~\ref{def:one-shot-bound}, part (i).

Now fix an interior history, and act $a_0$, and an irresistible act
$b_0\in\mathcal I^h(a_0)$.  By definition some dilution
$b_\alpha=(1-\alpha)a_0+\alpha b_0$ belongs to
$\mathcal S^h(a_0)$.  Let
\[
A:=r(a_0)-r(b_0)\quad \textrm{and} \quad d_0:=t(b_0)-t(a_0).
\]
Applying Lemma~\ref{lem:benchmark-bridge}(iv) to the
resisted dilution $b_\alpha$, gives that $t(b_\alpha)-t(a_0)=\alpha d_0>0$. Hence, $d_0>0$. 
Since $r$ is the expectation of $u(c)+\delta V^*(e')$, it is affine. Hence, for the mixture $b_\beta=(1-\beta)a_0+\beta b_0$ with weight $\beta$ on $b_0$,
affinity gives $r(b_\beta)=r(a_0)-\beta A$ and
$\kappa(a_0,\{a_0,b_\beta\})=\beta d_0$.
Because $a_0$ is revealed feasible in the menu
$\{a_0,b_\alpha\}$, by Lemma~\ref{lem:benchmark-bridge}(iii) the value of that menu equals 
the higher value of its two feasible external implementations.  By definition of $\mathcal S^h(a_0)$, $\{a_0,b_\alpha\}\succ^h\{b_\alpha\}$. 
Therefore, $r(a_0)-\alpha d_0>r(b_\alpha)$, hence
\begin{equation}
\label{eq:A-d0-c}
A>d_0.
\end{equation}
If $a_0$ were feasible in $\{a_0,b_0\}$, Lemma~\ref{lem:benchmark-bridge}(iii) would give that the value of the menu is at least $r(a_0)-d_0>r(b_0)$, contradicting
$\{a_0,b_0\}\sim^h\{b_0\}$.  Thus \eqref{eq:F-R-c} implies
$d_0>d$ for every $d\in\mathcal R^h$. Hence $d_0\ge w^h$.
 
If a shortfall $d\in {\cal R}^h$, then any shortfall $x\in(0,d]$ also satisfies $x\in  {\cal R}^h$. To see this, 
if $0<x\le d$ for some $d\in\mathcal R^h$, set $\beta=x/d_0$.  Equation
\eqref{eq:F-R-c} makes $a_0$ feasible in $\{a_0,b_\beta\}$. The act $b_\beta$ has
zero shortfall in the menu $\{a_0,b_\beta\}$.  By \eqref{eq:A-d0-c}, the value of the menu is
$r(a_0)-x$, which is strictly between $r(a_0)$ and $r(b_\beta)$. Thus, 
$b_\beta\in\mathcal S^h(a_0)$ and $x\in\mathcal R^h$.  Hence
$(0,w^h)\subseteq\mathcal R^h\subseteq(0,w^h]$.

It remains to show that the DM can resist temptation when the shortfall is on the boundary $w^h$.  If $w^h\notin\mathcal R^h$,
\eqref{eq:F-R-c} gives that feasibility is equivalent to strict inequality
$\kappa<w^h$.  Consider the segment
$y_1=\operatorname{co}\{a_0,b_0\}$, which belongs to $Y^*_{-1}$ by Lemma~\ref{lem:finite-support-topology}(iv).
For $b_\beta=(1-\beta)a_0+\beta b_0$,
\[
\kappa(b_\beta,y_1)=(1-\beta)d_0
\quad \textrm{and} \quad
V^\ast(y_1,b_\beta)
=r(a_0)-d_0-\beta(A-d_0),
\]
which is strictly decreasing in $\beta$.  The revealed feasible weights are
$\beta>1-w^h/d_0$. They constitute an interval which is open at its lower endpoint. Thus, no revealed
feasible act maximizes the external-control value.  This contradicts
Lemma~\ref{lem:benchmark-bridge}(iii), by which a best feasible external
implementation exists.  Thus $w^h\in\mathcal R^h$. This concludes the proof of (ii). Now, (ii) together with
\eqref{eq:F-R-c} proves (iii) at interior histories.

For (iv), write $d:=t(b)-t(a)>0$ and $A:=r(a)-r(b)$ for the pair $(a,b)$ under consideration. First suppose $b\in\mathcal S^h(a)$.  By part (ii),
$0<t(b)-t(a)\le w^h$. When both acts are feasible, the value of the menu $\{a,b\}$ is
$\max\{r(a)-d,r(b)\}$. 
By definition of ${\cal S}^h(a)$, $\{a,b\}\succ \{b\}$, hence $A>d$.  Conversely, $A>d>0$ and $d\le w^h$ imply that both acts are feasible and give $r(a)>r(a)-d>r(b)\Leftrightarrow \{a\}\succ\{a,b\}\succ\{b\}$, which is exactly the preference pattern defining ${\cal S}^h(a)$.

If $b\in\mathcal I^h(a)$, a resisted dilution and the preceding
argument give $A>d$. In the menu $\{a,b\}$, $a$ is infeasible. 
Part (iii) therefore gives $d>w^h$.  Conversely, if $A>d>w^h$, $a$ is
infeasible and $b$ has zero shortfall. Thus the menu $\{a,b\}$ is indifferent to
$\{b\}$ and ranked strictly below $\{a\}$.  Choose rational
$\alpha\in(0,1)$ with $\alpha d\le w^h$. By 
\eqref{eq:S-cutoff-c}, the diluted act is resisted, proving
$b\in\mathcal I^h(a)$.  Finally, if one irresistible $b$ exists, its dilutions
with shortfalls in $(w^h,d)$ remain irresistible by
\eqref{eq:I-cutoff-c}. Their shortfalls approach $w^h$, proving the infimum
formula.
\end{proof}

\begin{proposition}[Self-discretion benchmark]
\label{prop:SD-benchmark}
Under the hypotheses of Theorem \ref{thm:DWP-representation}(i), $w^h\in[0,\osc(v))$ for every history, and for
$y_1\in Y^\ast_{-1}$,
\begin{equation}
\label{eq:SD-benchmark-c}
W^h(y_1)
:=
\max_{\mu\in y_1(w^h)}
\{r(\mu)-\kappa(\mu,y_1)\}
\end{equation}
represents the self-discretion branch jointly with $V^\ast$ on $Y^\ast$.
Thus the function equal to $W^h$ on $Y^\ast_{-1}$ and $V^\ast$ on $Y^\ast$
represents $\succsim^h$ on $D_1$.
\end{proposition}

\begin{proof}
By Proposition~\ref{prop:feasibility-exactness},
$\mathcal F^h(y_1)=y_1(w^h)$.  This set contains every maximizer of $t$ over $y_1$, so it is nonempty, and it is closed in the compact menu $y_1$ because $\kappa(\cdot,y_1)$ is
continuous (Lemma~\ref{lem:finite-support-topology}).  The objective in \eqref{eq:SD-benchmark-c} is continuous on $y_1$. Thus, by Weierstrass' theorem, the
maximum exists. By Lemma~\ref{lem:benchmark-bridge}(iii), the self-discretion menu is indifferent to external
implementation of a best revealed-feasible act from the menu, and hence to every maximizer in
\eqref{eq:SD-benchmark-c}. Transitivity gives the joint representation on
$D_1$.

At a depleted history $w^h=0$.  If $h$ is interior, let $a,b,\alpha$ be the
common Sirens benchmark and $b_\alpha=(1-\alpha)a+\alpha b$.  Since
$b_\alpha\in\mathcal I^h(a)$, \eqref{eq:I-cutoff-c} gives
\[
w^h<\kappa(a,\{a,b_\alpha\})
=\alpha[t(b)-t(a)]
\le\alpha\osc(v)<\osc(v).
\]
\end{proof}

\paragraph{Remark:} The algebraic form in Proposition~\ref{prop:SD-benchmark} is the
limited-willpower form of \citet{LGH2020} paired with the no-limit
external-control form of \citet{LG2025}. Their characterization theorems cannot be invoked because the present recursive finite-support
domain $C\times Y^\ast$ has different properties than their domains.

\subsection{The revealed state and its transition}
\label{subsec:state-identification}

\begin{proposition}[State identification and Markov updating]
\label{prop:state-transition}
Let
\[
\mathcal W:=\{w^h:h\in H\},
\qquad
w_1:=w^\emptyset,
\qquad \textrm{and}\quad 
\bar w:=\sup\mathcal W.
\]
Under the hypotheses of Theorem~\ref{thm:DWP-representation}(i),
\[
0<w_1\le \bar w<\osc(v),
\]
and, for all histories $h,\hat h$,
\begin{equation}
\label{eq:state-class-c}
w^h=w^{\hat h}
\quad\Longleftrightarrow\quad
\succsim^h=\succsim^{\hat h}\ \text{ on }Y.
\end{equation}
Moreover there is a well-defined map
\begin{equation}
\label{eq:g-reachable-c}
g:\mathcal W\times[0,\osc(v)]\longrightarrow\mathcal W
\end{equation}
such that, for every $h\in H$ and $\gamma\in\cE$,
\begin{equation}
\label{eq:g-history-c}
w^{h\circ\gamma}
=g\bigl(w^h,\kappa^C(\gamma)\bigr).
\end{equation}
The map is behaviorally identified on the domain in
\eqref{eq:g-reachable-c}. The map's values at states outside $\mathcal W$
may be chosen arbitrarily in $[0,\bar w]$.
\end{proposition}

\begin{proof}
Let $a,b,\alpha$ be those of the common Sirens Postulate benchmark and put
$b_\alpha=(1-\alpha)a+\alpha b$.  At every interior history,
$b_\alpha\in\mathcal I^h(a)$, so
Proposition~\ref{prop:feasibility-exactness}(iv) gives
\[
w^h<\kappa(a,\{a,b_\alpha\})
=\alpha[t(b)-t(a)]
\le \alpha\osc(v)<\osc(v).
\]
At a depleted history $w^h=0$.  Initial interiority makes $w_1>0$. It follows that 
$0<w_1\le\bar w\le \kappa(a,\{a,b_\alpha\})<\osc(v)$.

Suppose $w^h=w^{\hat h}>0$.  The two histories are interior. 
For the Sirens benchmark, \eqref{eq:I-cutoff-c} gives
$\mathcal I^h(a)=\mathcal I^{\hat h}(a)\ne\emptyset$.
Axiom~\ref{ax:state_sufficient} (Insufficient Willpower Identification) therefore yields equality of the full
continuation preferences.  If $w^h=w^{\hat h}=0$, both histories are
depleted. Then Axiom~\ref{ax:state_sufficient} also gives equality of the full continuation preference. Conversely,
if $\succsim^h=\succsim^{\hat h}$, the two histories have the same depleted/interior
classification and the same $\mathcal I$ correspondences.  In the interior
case the infimum formula in Proposition~\ref{prop:feasibility-exactness}(iv)
therefore gives $w^h=w^{\hat h}$. In the depleted case, $w^h=w^{\hat h}=0$.
This proves \eqref{eq:state-class-c}.

It remains to identify updating.  Suppose $w^h=w^{\hat h}$ and
$\kappa^C(\gamma)=\kappa^C(\hat\gamma)$ for
$\gamma=(M,m)$ and $\hat \gamma=(\hat M,\hat m)$.  Fix $e^0\in Y^\ast$ and consider
$\gamma\cdot e^0$ and $\hat \gamma\cdot e^0$.  Their implemented acts
$m\otimes e^0$ and $\hat m\otimes e^0$ have the same $Y^\ast$-marginal,
namely the point mass on $e^0$.  The indifference required in Axiom~\ref{ax:markov} is
\[\tfrac12 (\gamma\cdot e^0) + \tfrac12 (\{\hat m \otimes e^0\}, \hat m \otimes e^0) \sim^h \tfrac12 (\hat \gamma\cdot e^0) + \tfrac12 (\{m \otimes e^0\},  m \otimes e^0). \]
By \eqref{eq:tail-recursion-c}, this is equivalent to
\[\begin{array}{l}\frac12 \mE_m[u(c)+\delta V^*( e^0)] - \frac12\kappa^C(\gamma) + \frac12 \mE_{\hat m}[u(c)+\delta V^*( e^0)] \\
= \frac12 \mE_{\hat m}[u(c)+\delta V^*( e^0)]- \frac12\kappa^C(\hat \gamma)   + \frac12 \mE_m[u(c)+\delta V^*( e^0)].\end{array} \]
This is equivalent to $\kappa^C(\hat\gamma)=\kappa^C(\gamma)$, since the common implemented-act terms cancel out, and so it holds.
Equation~\eqref{eq:state-class-c} gives
$\succsim^h=\succsim^{\hat h}$, so Axiom~\ref{ax:markov} implies
\[
\succsim^{h\circ\gamma}=\succsim^{\hat h\circ\hat\gamma},
\]
and applying \eqref{eq:state-class-c} again gives
$w^{h\circ\gamma}=w^{\hat h\circ\hat\gamma}$.

Every number in $[0,\osc(v)]$ is generated by an exposure pair.  Choose
$c^+,c^-\in C$ maximizing and minimizing $v$, respectively.  For
$\kappa\in[0,\osc(v)]$, let
\[
\lambda=\frac{\kappa}{\osc(v)},
\qquad
m_\lambda=\lambda c^- + (1-\lambda)c^+,
\qquad \textrm{and} \quad
M_\lambda=\{c^+,m_\lambda\}.
\]
Then $\gamma_\lambda=(M_\lambda,m_\lambda)\in\cE$ and
$\kappa^C(\gamma_\lambda)=\kappa$.  Define $g(w,\kappa)$ as
$w^{h\circ\gamma}$ for any $h,\gamma$ with
$w^h=w$ and $\kappa^C(\gamma)=\kappa$.  The preceding paragraph proves
well-definedness and \eqref{eq:g-history-c}. Its range is contained in
$\mathcal W$ by definition.  Any extension to
$[0,\bar w]\times[0,\osc(v)]$ leaves behavior from reachable states
unchanged.
\end{proof}

\subsection{The full recursive representation}
\label{subsec:bellman_closure}

Let $\mathcal B_H:=\ell^\infty(Y\times H)$ with the sup norm.  For
$R\in\mathcal B_H$ and a finite-support act
$\mu=\sum_{i=1}^N p_i(c_i,y_i)$, define
\begin{align}
\Gamma^\ast R((y_1,\mu),h)
&:=\mE_\mu\!\left[
  u(c)+\delta R(y',h\circ\gamma(y_1,\mu))\right]
  -\kappa(\mu,y_1),
\label{eq:Gamma-star-c}\\
\Gamma^d R(y_1,h)
&:=\sup_{\mu\in\mathcal F^h(y_1)}
  \Gamma^\ast R((y_1,\mu),h),
\label{eq:Gamma-d-c}
\end{align}
and let $\Gamma R$ equal $\Gamma^dR$ on $Y_1$ and $\Gamma^\ast R$ on
$Y_1^\ast$.  The feasible set is nonempty: every compact menu contains a
maximizer of $\mu\mapsto\mE_\mu[v(c)]$, which has zero shortfall and is
feasible by Proposition~\ref{prop:feasibility-exactness}.

\begin{lemma}[History-indexed fixed point]
\label{lem:contraction}
The operator $\Gamma$ maps $\mathcal B_H$ into itself and is a
$\delta$-contraction.  It therefore has a unique fixed point
$R^\ast\in\mathcal B_H$.
\end{lemma}

\begin{proof}
For the external branch,
\[
|\Gamma^\ast R-\Gamma^\ast\widehat R|
\le\delta\|R-\widehat R\|_\infty.
\]
On the self-discretion branch the two suprema are over the same nonempty set,
so the same inequality follows from nonexpansiveness of the supremum.  Also
$|u|$, $\kappa$, and $R$ are uniformly bounded, hence so is $\Gamma R$.
Banach's fixed-point theorem gives the result.
\end{proof}

For $\gamma=(M,m)\in\cE$, put
\[
\phi(\gamma):=\mE_m[u(c)]-\kappa^C(\gamma)
=\mE_m[u(c)+v(c)]-\max_{q\in M}\mE_q[v(c)],
\]
and define
\[
\underline\phi:=\min_{c\in C}[u(c)+v(c)]-\max_{c\in C}v(c),
\qquad
\overline\phi:=\max_{c\in C}u(c),
\qquad
I:=\left[\frac{\underline\phi}{1-\delta},
          \frac{\overline\phi}{1-\delta}\right].
\]
Both one-period bounds are attained by finite-support exposures.  Let $e^-$ and $e^+$
be the corresponding stationary external-control problems supplied by
Lemma~\ref{lem:finite-support-domain}(iv).

\begin{lemma}[Tail anchor and value range]
\label{lem:tail-anchor}
For every $e\in Y^\ast$ and $h\in H$,
\[
R^\ast(e,h)=V^\ast(e),
\qquad
V^\ast(Y^\ast)=I.
\]
Moreover $R^\ast(y,h)\in I$ for every $(y,h)\in Y\times H$, and there is a
map $\chi:I\to Y^\ast$ satisfying $V^\ast(\chi(t))=t$.
\end{lemma}

\begin{proof}
The recursion on $Y^\ast$ is closed.  The history-independent function
$(e,h)\mapsto V^\ast(e)$ is a bounded fixed point of the restriction of
$\Gamma$ by Lemma~\ref{lem:tail-identification}; uniqueness of the restricted
fixed point gives $R^\ast(e,h)=V^\ast(e)$.

Let $\underline R=\inf R^\ast$ and $\overline R=\sup R^\ast$.  Every current
external implementation has one-period flow in
$[\underline\phi,\overline\phi]$, and a self-discretion value is a supremum
of such implementations.  The fixed-point equations therefore imply
\[
\underline R\ge\underline\phi+\delta\underline R,
\qquad
\overline R\le\overline\phi+\delta\overline R,
\]
so $R^\ast(Y\times H)\subseteq I$.  Stationarity of $e^-$ and $e^+$ gives
\[
V^\ast(e^-)=\frac{\underline\phi}{1-\delta},
\qquad
V^\ast(e^+)=\frac{\overline\phi}{1-\delta}.
\]
Since $Y^\ast$ is closed under finite componentwise mixtures and $V^\ast$ is
affine, its range contains the entire interval $I$, proving equality.  If
$I$ is nondegenerate, define $\chi(t)$ as the componentwise mixture of
$e^-$ and $e^+$ having value $t$; if $I$ is a singleton, set
$\chi\equiv e^-$. 
\end{proof}

The next lemma provides the continuation-substitution step used below.

\begin{lemma}[Finite continuation replacement]
\label{prop:finite-chain}
Fix $h\in H$ and $(y_1,\mu)\in Y_1^\ast$, write
$\mu=\sum_{i=1}^N p_i(c_i,y_i)$, and put
$h^+=h\circ\gamma(y_1,\mu)$.  If for every $i$ there is $e_i\in Y^\ast$
with $y_i\sim^{h^+}e_i$, set
\[
\widehat\mu:=\sum_{i=1}^N p_i(c_i,e_i).
\]
Under Axioms~\ref{ax:exposure_sufficiency} and
\ref{ax:fixed_exposure_continuation_invariance}, for every fixed
$e^0\in Y^\ast$ the menu
\[
K:=\{q\otimes e^0:q\in M(y_1)\}\cup\{\widehat\mu\}
\]
is compact and consists of finite-support acts in $\Delta^0(C\times Y^\ast)$,
$M(K)=M(y_1)$, and
\begin{equation}
\label{eq:finite-replacement-c}
(y_1,\mu)\sim^h(K,\widehat\mu)\in Y^\ast.
\end{equation}
\end{lemma}

\begin{proof}
For $k=0,\ldots,N$ let
\[
\mu^k:=\sum_{i\le k}p_i(c_i,e_i)+\sum_{i>k}p_i(c_i,y_i).
\]
All $\mu^k$ have current marginal $[\mu]^C$, hence
$M(y_1\cup\{\mu^k\})=M(y_1)$ and every comparison appends the same history
$h^+$.  For $p_k<1$, write
$\mu^{k-1}=(1-p_k)\nu_k+p_k(c_k,y_k)$ and
$\mu^k=(1-p_k)\nu_k+p_k(c_k,e_k)$; when $p_k=1$, use the
$\alpha=1$ clause of Axiom~\ref{ax:fixed_exposure_continuation_invariance}.
Since $y_k\sim^{h^+}e_k$, applying that axiom in both directions and chaining
gives
\[
(y_1,\mu)\sim^h(y_1\cup\{\widehat\mu\},\widehat\mu).
\]
The map $q\mapsto q\otimes e^0$ is continuous, so its image of the compact
set $M(y_1)$ is compact; all its acts have finite support, as is $\widehat\mu$.
Thus $K$ is admissible, and $M(K)=M(y_1)$.  Temptation Is Current, with the
same implemented act $\widehat\mu$, replaces the surrounding menu and gives
\eqref{eq:finite-replacement-c}.
\end{proof}

Say that $y$ has \emph{self-discretion depth at most $n$} if every
self-discretion node occurs within the first $n$ decision dates; depth zero is
$Y^\ast$.

\begin{lemma}[Finite-depth representation]
\label{lem:finite-depth}
If $y$ has self-discretion depth at most $n$, then for every history $h$,
\[
y\sim^h\chi(R^\ast(y,h)).
\]
Consequently $R^\ast(\cdot,h)$ represents $\succsim^h$ on all problems of
finite self-discretion depth, and at each such self-discretion node the
supremum in \eqref{eq:Gamma-d-c} is attained.
\end{lemma}

\begin{proof}
Induct on $n$.  At $n=0$, Lemma~\ref{lem:tail-anchor} gives the claim.  For an
external-control problem $(y_1,\mu)$ at depth $n>0$, every continuation has
depth at most $n-1$.  At the successor history
$h^+=h\circ\gamma(y_1,\mu)$ replace each continuation $y_i$ by
$e_i=\chi(R^\ast(y_i,h^+))$.  The induction hypothesis and
Lemma~\ref{prop:finite-chain} give an indifferent tail problem
$(K,\widehat\mu)$.  Its value under \eqref{eq:tail-recursion-c} is
\[
V^\ast(K,\widehat\mu)
=\mE_\mu\!\left[u(c)+\delta R^\ast(y',h^+)\right]-\kappa(\mu,y_1)
=R^\ast((y_1,\mu),h),
\]
so comparison on $Y^\ast$ gives the required canonical indifference.

At a self-discretion menu $y_1$, External-Control Attainment supplies
$\mu^0\in\mathcal F^h(y_1)$ with $y_1\sim^h(y_1,\mu^0)$, while No Benefit
from External Control gives
$y_1\succsim^h(y_1,\mu)$ for every $\mu\in\mathcal F^h(y_1)$.  The external
part just proved therefore makes $\mu^0$ maximize the right side of
\eqref{eq:Gamma-d-c}.  Since $R^\ast=\Gamma R^\ast$, the menu and the
external problem $(y_1,\mu^0)$ have the same $R^\ast$ value and are both
indifferent to its canonical tail representative.  This also proves
attainment.
\end{proof}

\begin{lemma}[Tail envelopes]
\label{lem:global-range}
For every $y\in Y$, $h\in H$, and $n\ge0$,
\begin{equation}
\label{eq:tail-envelope-c}
R^\ast(y^{[n,e^-]},h)
\le R^\ast(y,h)
\le R^\ast(y^{[n,e^+]},h).
\end{equation}
\end{lemma}

\begin{proof}
For $n=0$, $y^{[0,e^\pm]}=e^\pm$, and the inequalities follow from
Lemma~\ref{lem:tail-anchor}.  Suppose they hold at $n$.  At depth $n+1$, tail
replacement transforms every current act
$\mu=\sum_i p_i(c_i,y_i)$ into
\[
 T_n^\pm\mu:=\sum_i p_i(c_i,y_i^{[n,e^\pm]}).
\]
This is exactly the act map induced at the root by
$\iota_{n+1}^{e^\pm}\circ\pi_{n+1}$.  It preserves the current marginal.
The replaced current menu is the image of the original menu under $T_n^\pm$;
hence its set of current marginals is identical to the original exposure set.
Consequently
\[
 \kappa(T_n^\pm\mu,T_n^\pm y_1)=\kappa(\mu,y_1)
\]
and the successor history is the same.  The map from the original menu onto
the replaced menu is surjective, although it need not be injective.

At an external-control node the induction hypothesis, applied at this common
successor history to each paired continuation, gives the two inequalities
after taking expectations in \eqref{eq:Gamma-star-c}.  At a self-discretion node,
Proposition~\ref{prop:feasibility-exactness} and preservation of shortfall
show that $\mu$ is feasible exactly when $T_n^\pm\mu$ is feasible.  Apply
the external inequality to every paired act and use surjectivity of the act
map when taking the suprema in \eqref{eq:Gamma-d-c}.  This proves
\eqref{eq:tail-envelope-c} at $n+1$.
\end{proof}

\begin{proposition}[Representation on the full domain]
\label{prop:representation_on_Y}
For every $h\in H$ and $x,y\in Y$,
\[
x\succsim^h y
\quad\Longleftrightarrow\quad
R^\ast(x,h)\ge R^\ast(y,h).
\]
Equivalently, every $y\in Y$ satisfies
\begin{equation}
\label{eq:canonical-full-c}
y\sim^h\chi(R^\ast(y,h)).
\end{equation}
\end{proposition}

\begin{proof}
Fix $y,h$, write $e=\chi(R^\ast(y,h))$, and set
$y_n^\pm=y^{[n,e^\pm]}$.  These problems have finite self-discretion depth,
$y_n^\pm=_n y$, and by \eqref{eq:tail-envelope-c},
\[
R^\ast(y_n^+,h)\ge V^\ast(e)\ge R^\ast(y_n^-,h).
\]
Lemma~\ref{lem:finite-depth} gives
$y_n^+\succsim^h e\succsim^h y_n^-$ for every $n$.
Applying Continuity at Infinity once to $(y_n^+,e)$ and once to
$(e,y_n^-)$ yields $y\sim^h e$, proving \eqref{eq:canonical-full-c}.
For arbitrary $x,y$, replace each by its canonical tail representative and
use the common representation $V^\ast$ on $Y^\ast$.
\end{proof}

\begin{lemma}[Cardinal factorization]
\label{lem:cardinal-factorization}
If $w^h=w^{h'}$, then
\[
R^\ast(y,h)=R^\ast(y,h')
\qquad\text{for every }y\in Y.
\]
\end{lemma}

\begin{proof}
By Proposition~\ref{prop:state-transition}, the two histories induce the same
preference on $Y$.  For fixed $y$, let
$e_h=\chi(R^\ast(y,h))$ and $e_{h'}=\chi(R^\ast(y,h'))$.
Proposition~\ref{prop:representation_on_Y} makes $y$ indifferent to $e_h$
and $e_{h'}$ under the common preference; hence $e_h\sim e_{h'}$.  Since the
same $V^\ast$ represents the restriction to $Y^\ast$,
$R^\ast(y,h)=V^\ast(e_h)=V^\ast(e_{h'})=R^\ast(y,h')$.
\end{proof}

For $w=w^h\in\mathcal W$, define
\begin{equation}
\label{eq:U-factor-c}
U(y,w):=R^\ast(y,h).
\end{equation}
Lemma~\ref{lem:cardinal-factorization} makes this well defined.  Let $V=U$ on
$Y_1^\ast$ and $W=U$ on $Y_1$.  Boundedness of $R^\ast$ makes $U$ uniformly
bounded.  Moreover,
$w_1=w^\emptyset\in\mathcal W$, and
Proposition~\ref{prop:state-transition} and the fact that every shortfall in
$[0,\osc(v)]$ is generated by an exposure pair show that $\mathcal W$ is
exactly the smallest set containing $w_1$ and invariant under $g$.

For $w=w^h$ and $(y_1,\mu)\in Y_1^\ast$, the fixed-point equation, together
with \eqref{eq:g-history-c}, gives
\begin{align*}
V((y_1,\mu),w)
&=\mE_\mu\!\left[
 u(c)+\delta U(y',g(w,\kappa(\mu,y_1)))\right]
 -\kappa(\mu,y_1).
\end{align*}
For $y_1\in Y_1$, Proposition~\ref{prop:feasibility-exactness} gives
$\mathcal F^h(y_1)=y_1(w)$, so
\[
W(y_1,w)=\sup_{\mu\in y_1(w)}V((y_1,\mu),w).
\]
External-Control Attainment supplies $\mu^0\in\mathcal F^h(y_1)$ with
$y_1\sim^h(y_1,\mu^0)$, while No Benefit from External Control makes
$y_1\succsim^h(y_1,\mu)$ for every $\mu\in\mathcal F^h(y_1)$.
Proposition~\ref{prop:representation_on_Y} therefore shows that $\mu^0$
attains this supremum; hence it is a maximum.  At $h=\emptyset$, \eqref{eq:U-factor-c} represents
the primitive preference.  This proves sufficiency.

\subsection{Necessity}
\label{subsec:converse_clean}

Suppose throughout this subsection that $\succsim$ admits a finite-capacity
DWP representation as in Definition~\ref{defn:DWP} and that the Sirens Postulate holds; initial interiority is derived in
Lemma~\ref{lem:converse-calculus}(ii).  For a history
$h=(\gamma_1,\ldots,\gamma_n)$ define recursively
\[
w^\emptyset=w_1,
\qquad
w^{h\circ\gamma}=g(w^h,\kappa^C(\gamma)).
\]
In this subsection, $\kappa^C$ denotes the exposure shortfall
\eqref{eq:kappa-exposure-c} formed from the $v$ of the given representation.

\begin{lemma}[Representation-side revealed calculus]
\label{lem:converse-calculus}
For every history $h$:
\begin{enumerate}[label=(\roman*),leftmargin=2em]
\item $\succsim^h$ is represented on $Y$ by $U(\cdot,w^h)$, and there is a
bounded continuous $V^\ast:Y^\ast\to\mathbb R$, independent of $h$ and
$w^h$, such that
\begin{equation}
\label{eq:converse-tail-c}
V^\ast(y_1,\mu)
=\mE_\mu\!\left[u(c)+\delta V^\ast(e)\right]-\kappa(\mu,y_1).
\end{equation}
\item Define
\[
r(a):=\mE_a\!\left[u(c)+\delta V^\ast(e)\right],
\qquad
t(a):=\mE_a[v(c)].
\]
For $a,b\in\Delta^0(C\times Y^\ast)$ with $t(b)>t(a)$, let
$d=t(b)-t(a)$ and $A=r(a)-r(b)$.  Then $a$ is feasible in $\{a,b\}$ iff
$d\le w^h$, and
\begin{align}
b\in\mathcal S^h(a)
&\Longleftrightarrow A>d>0\ \text{ and }d\le w^h,
\label{eq:converse-S-c}\\
b\in\mathcal I^h(a)
&\Longleftrightarrow A>d>w^h
\qquad\text{if }w^h>0.
\label{eq:converse-I-c}
\end{align}
If $w^h=0$, then $\mathcal I^h(a)=\emptyset$ for every $a$.  If
$w^h>0$ and $\mathcal I^h(a)\ne\emptyset$, then
\[
w^h=\inf\{t(b)-t(a):b\in\mathcal I^h(a)\}.
\]
A history is depleted iff $w^h=0$; equality of one common nonempty
$\mathcal I$-set identifies equal positive stocks.  In particular the empty
history is interior, so initial interiority holds.
\item For all $\gamma,\gamma'\in\cE$,
\[
\gamma\unlhd^h\gamma'
\Longleftrightarrow
\kappa^C(\gamma)\le\kappa^C(\gamma'),
\]
and for every current menu $y_1$,
\begin{equation}
\label{eq:converse-F-c}
\mathcal F^h(y_1)
=\{\mu\in y_1:\kappa(\mu,y_1)\le w^h\}.
\end{equation}
\end{enumerate}
\end{lemma}

\begin{proof}
For (i), evaluate the finite attachment defining $h\cdot y$ recursively under
the DWP formula.  All terms before the terminal problem are common across a
comparison of $h\cdot y$ and $h\cdot y'$, with strictly positive coefficient
$\delta^{|h|}$ on the terminal values; hence the induced preference is
represented by $U(\cdot,w^h)$.

For reachable $w,w'$, let
$D(w,w')=\sup_{e\in Y^\ast}|U(e,w)-U(e,w')|$.  The external-control
recursion and closure of $\mathcal W$ under updating give
\[
\begin{aligned}
D(w,w')
&\le\delta\sup_{\kappa\in[0,\osc(v)]}
 D\bigl(g(w,\kappa),g(w',\kappa)\bigr)\\
&\le\delta\sup_{s,t\in\mathcal W}D(s,t).
\end{aligned}
\]
Taking the supremum over $w,w'\in\mathcal W$ gives
$\sup D\le\delta\sup D$.  Uniform boundedness of $U$ makes this supremum finite, and $\delta<1$
therefore implies $\sup D=0$.  Thus $U(e,w)$ is independent of reachable
$w$; call the common function $V^\ast(e)$.
Equation~\eqref{eq:converse-tail-c} follows.  The corresponding
$\delta$-contraction preserves $C_b(Y^\ast)$ by
Lemma~\ref{lem:finite-support-topology}; its unique bounded fixed point
$V^\ast$ is therefore continuous.

For (ii), the shortfalls in the binary menu are $d$ for $a$ and zero for $b$.
Thus $a$ is feasible iff $d\le w:=w^h$, and
\[
U(\{a,b\},w)
=\begin{cases}
\max\{r(a)-d,r(b)\},&d\le w,\\
r(b),&d>w.
\end{cases}
\]
Singleton values are $r(a)$ and $r(b)$.  The strict pattern defining
$\mathcal S^h(a)$ is therefore equivalent to $A>d>0$ and $d\le w$, which
proves \eqref{eq:converse-S-c}.  If $A>d$, the original pair overturns $a$
iff $d>w$; a dilution
$b_\alpha=(1-\alpha)a+\alpha b$ has commitment gap $\alpha A$ and shortfall
$\alpha d$.  When $w>0$ and $A>d>w$, choose rational
$\alpha\in(0,1)$ with $\alpha d\le w$; the dilution is resisted.  Conversely,
an irresistible pair requires both $d>w$ and a resisted dilution, which
forces $A>d$.  This proves \eqref{eq:converse-I-c} for $w>0$; at $w=0$ no
positive-shortfall dilution can be resisted, so every $\mathcal I^h(a)$ is
empty.  If $w>0$ and $b\in\mathcal I^h(a)$, then further dilutions of $b$
with shortfalls in $(w,d)$ remain irresistible and approach $w$; hence the
displayed infimum formula follows.

Hence $w=0$ implies depletion.  Conversely, let $w>0$.  Choose
$c^-,c^+\in C$ minimizing and maximizing $v$, and let $e^-,e^+\in Y^\ast$ be
the stationary external-control problems of
Lemma~\ref{lem:finite-support-domain}(iv) attached to exposures attaining the
one-period bounds $\underline\phi$ and $\overline\phi$ defined in
Section~\ref{subsec:bellman_closure}.  By \eqref{eq:converse-tail-c},
$V^\ast(e^-)=\underline\phi/(1-\delta)$ and
$V^\ast(e^+)=\overline\phi/(1-\delta)$, and $V^\ast(e^+)>V^\ast(e^-)$ because
$\min_C(u+v)\le u(c^-)+\min_C v\le\max_C u+\min_C v$ gives
$\overline\phi-\underline\phi\ge\osc(v)>0$.  For $\varepsilon\in(0,1]$ put
$a:=(c^-,e^+)$ and
$b_\varepsilon:=(1-\varepsilon)(c^-,e^-)+\varepsilon(c^+,e^-)$.  Then
$t(b_\varepsilon)-t(a)=\varepsilon\osc(v)$, while
$r(a)-r(b_\varepsilon)
=\varepsilon[u(c^-)-u(c^+)]+\delta[V^\ast(e^+)-V^\ast(e^-)]$
tends to a positive limit as $\varepsilon\to0$.  For $\varepsilon$ small the
pair therefore satisfies $A>d>0$ and $d\le w$, so
$b_\varepsilon\in\mathcal S^h(a)$ by \eqref{eq:converse-S-c}; the history is
nondepleted and, by the Sirens Postulate, interior.  Since $w_1>0$, the empty
history is interior.  Finally, if
$\emptyset\ne\mathcal I^h(a)=\mathcal I^{h'}(a)$ and, say,
$w^h<w^{h'}$, take $b$ in this common set.  Then its shortfall $d>w^{h'}$;
a dilution can be chosen with shortfall in $(w^h,w^{h'}]$, which by
\eqref{eq:converse-I-c} belongs to the first $\mathcal I$-set but not the
second, a contradiction.

For (iii), \eqref{eq:converse-tail-c} applied to canonical attachments makes
the cross-pairing in Definition~\ref{def:revealed-exposure-order} equal in
sign to $\kappa^C(\gamma')-\kappa^C(\gamma)$, proving the exposure-order
claim.  If $w^h>0$, part (ii) and the Sirens benchmark yield resisted
shortfalls arbitrarily filling $(0,w^h]$ and none above $w^h$; the interior
clause of Definition~\ref{def:revealed-feasibility} therefore gives
\eqref{eq:converse-F-c}.  If $w^h=0$, the history is depleted and its defining
singleton comparison is an indifference exactly when the shortfall is zero,
which gives the same formula.
\end{proof}

\begin{proposition}[Necessity]
\label{prop:converse}
Under the maintained hypotheses, the primitive preference and the induced
continuation preferences satisfy
Axioms~\ref{ax:EC1}--\ref{ax:continuity_at_infinity}, and initial interiority
holds.
\end{proposition}

\begin{proof}
For Axioms~\ref{ax:EC1}--\ref{ax:EC3}, use the common tail value
\eqref{eq:converse-tail-c}.  Its expectation term and its menu maximum are
affine under componentwise mixtures, giving Independence; continuity gives
closed contours.  With a fixed implemented act, weak preference reverses the
order of the two menu maxima of $t$, so the union has the same maximum as the
weakly worse problem, which is Costly Temptation.

Axioms~\ref{ax:tail_time} and \ref{ax:common_tail} follow from affinity and
zero shortfall in the singleton comparisons that define them.
Equation~\eqref{eq:converse-tail-c} is independent of $w^h$, which gives
Axiom~\ref{ax:inv_no_choice}.

For Insufficient Willpower Identification, two depleted antecedent histories have
$w^h=w^{h'}=0$ by Lemma~\ref{lem:converse-calculus}(ii), while a common
nonempty $\mathcal I$-set identifies equal positive stocks by the same lemma.
Part (i) then gives equality of their preferences on $Y$.

For Shortfall-Based Updating, equality of the current continuation preferences
first implies $w^h=w^{h'}$: the regimes and $\mathcal I$ correspondences are
behavioral, and Lemma~\ref{lem:converse-calculus}(ii) applies in either the
depleted or interior case.  In the cancellation comparison, affinity of
\eqref{eq:converse-tail-c} and the zero shortfall of singleton menus make the
stated indifference equivalent to
$\kappa(\mu,y_1)=\kappa(\mu',y'_1)$.  Hence the two successor stocks are equal
by the representation's transition law, and Lemma~\ref{lem:converse-calculus}(i)
gives equality of the successor preferences.

By \eqref{eq:converse-F-c}, External-Control Attainment follows from the
maximum required by Definition~\ref{defn:DWP}: choose a maximizing
$\mu^0\in y_1(w^h)$.  The same formula and feasible-set
maximization imply No Benefit from External Control for every feasible act.
If two external-control problems have the same implemented act and exposure
set, they have the same shortfall and successor stock, so Temptation Is Current
holds.  For Continuation Dominance, the two implemented acts have the same
current marginal and the augmented menus the same exposure set; therefore
their shortfalls and successor stocks coincide.  All common terms cancel,
leaving
\[
\alpha\delta
\bigl[U(\widehat y,w')-U(\widetilde y,w')\bigr],
\]
which has the required sign under the axiom's antecedent.

It remains only Continuity at Infinity.  Put
$B:=\|u\|_\infty+\osc(v)$ and
$M:=\sup_{w\in\mathcal W}\|U(\cdot,w)\|_\infty<\infty$ by uniform boundedness of $U$; the recursion
also gives $M\le B/(1-\delta)$.  We claim
\begin{equation}
\label{eq:converse-tail-bound-c}
y=_n y'
\quad\Longrightarrow\quad
\sup_{w\in\mathcal W}|U(y,w)-U(y',w)|
\le\frac{2B\delta^n}{1-\delta}.
\end{equation}
For $n=0$ this follows from the bound on $M$.  Suppose the claim holds at
$n$ and let $y=_{n+1}y'$.  Then the branch tags agree and the depth-$(n+1)$
truncations of their current menus agree.  In particular the two menus have
the same current-exposure set.

We use the following elementary finite-support coupling fact.  If finite-support acts
\[
 \mu=\sum_i p_i(c_i,e_i),\qquad
 \mu'=\sum_j p'_j(c'_j,e'_j)
\]
have the same pushforward under
$(c,e)\mapsto(c,\pi_n(e))$, then there is a finite coupling
$\lambda_{ij}\ge0$ with row sums $p_i$, column sums $p'_j$, and
$\lambda_{ij}>0$ only if
\[
 c_i=c'_j,\qquad \pi_n(e_i)=\pi_n(e'_j).
\]
Indeed, partition the supports by the atoms of the common finite
pushforward and, within each fiber, take the product of the two normalized
finite mass vectors.  Multiplying by the common mass of the fiber gives the
required entries $\lambda_{ij}$ and the stated row and column sums.

Consider first external control.  Equality of the truncated tagged problems
pairs the two implemented acts in the preceding sense.  Their current
marginals are equal; equality of the truncated menus also gives the same
maximum temptation value, so their shortfalls and successor stocks coincide.
Using the finite coupling and the induction hypothesis on every paired
continuation gives
\[
 |U(y,w)-U(y',w)|
 \le \delta\frac{2B\delta^n}{1-\delta}
 =\frac{2B\delta^{n+1}}{1-\delta}
\]
uniformly in reachable $w$.

At a self-discretion node, for every act $\mu$ in the first menu its
truncated act belongs to the common truncated menu, so there exists an act
$\mu'$ in the second menu with the same depth-$n$ pushforward; the converse
matching also holds.  Such a pair has the same current marginal and the two
menus have the same exposure set, hence the same shortfall.  It is therefore
feasible at stock $w$ on one side if and only if it is feasible on the other,
and the finite-coupling argument bounds the difference between their
external-implementation values by the right side above.  Taking maxima in
both directions (the representation requires attainment, although the usual supremum
inequality would suffice) yields the same bound for the self-discretion
values.  This proves \eqref{eq:converse-tail-bound-c} by induction.

Now let $y_n=_n y$, $z_n=_n z$, and $y_n\succsim^h z_n$ for all $n$.
Part (i) gives
$U(y_n,w^h)\ge U(z_n,w^h)$, and
\eqref{eq:converse-tail-bound-c} lets $n\to\infty$ to obtain
$U(y,w^h)\ge U(z,w^h)$.  Thus $y\succsim^h z$, proving
Axiom~\ref{ax:continuity_at_infinity} and necessity.
\end{proof}

\subsection{Uniqueness}
\label{subsec:uniqueness}

\begin{proposition}[Uniqueness]
\label{prop:DWP-uniqueness}
The uniqueness conclusions in Theorem~\ref{thm:DWP-representation} hold.
\end{proposition}

\begin{proof}
Let $(u',v',\delta',w'_1,g',\mathcal W')$ be another representation.  On
$Y^\ast$ the two representations induce external-control indices
$u(c)+\delta V^\ast(e),v(c)$ and
$u'(c)+\delta'V^{\ast\prime}(e),v'(c)$.  Theorem~\ref{thm:EC-benchmark}
therefore gives a common scale $a>0$; comparing current-consumption
differences and temptation differences yields
\[
u'=au+b,
\qquad
v'=av+d
\]
for constants $b,d$.

Choose $e,e'\in Y^\ast$ with $V^\ast(e)\ne V^\ast(e')$, possible by
Lemma~\ref{lem:initial-tail-nondegeneracy}, and fix $c\in C$.  External-control
uniqueness also gives
$V^{\ast\prime}(e)-V^{\ast\prime}(e')
=a[V^\ast(e)-V^\ast(e')]$.  Comparing the value differences of the delayed
singleton problems $D_c(e)$ and $D_c(e')$ under the two representations gives
\[
a\delta[V^\ast(e)-V^\ast(e')]
=\delta'a[V^\ast(e)-V^\ast(e')],
\]
so $\delta'=\delta$.

Apply Lemma~\ref{lem:converse-calculus}(ii) to each representation.  At an
interior history the same behavioral $\mathcal I$-set identifies the stock as
the infimum of its irresistible shortfalls.  Since $v'=av+d$, every such
shortfall is multiplied by $a$, and hence
$w^{\prime h}=aw^h$; at depleted histories both stocks are zero.  Therefore
\[
\mathcal W'=a\mathcal W,
\qquad
w'_1=aw_1,
\qquad
\bar w'=a\bar w.
\]
Finally, for $(w,\kappa)\in\mathcal W\times[0,\osc(v)]$, choose a history
$h$ with $w^h=w$ and an exposure pair $\gamma$ with
$\kappa^C(\gamma)=\kappa$.  Under the second normalization the same current
history, exposure, and successor history have labels $aw$, $a\kappa$, and
$a w^{h\circ\gamma}$, respectively.  Thus
\[
g'(aw,a\kappa)=a g(w,\kappa).
\]
The values of either transition outside its reachable current-state set are
not behaviorally identified.  The corresponding recursive value functions
satisfy $U'=aU+b/(1-\delta)$ on reachable states (and hence the same affine
normalization on the $V$ and $W$ branches).
\end{proof}

\subsection{Verification for the exercise specification}
\label{subsec:exercise-verification}

\emph{Existence on the full domain.}
Both applications have bounded one-period payoffs. Replacing the
maximum in Definition~\ref{defn:DWP} by a supremum gives a
$\delta$-contraction on bounded functions on $Y\times[0,\bar w]$,
with a unique bounded fixed point $U$.
For exercise the current payoff is
$(b-1)\mE_\mu[\ell]+\min_{\nu\in y_1}\mE_\nu[\ell]\in[0,b]$,
so $0\leq U\leq b/(1-\delta)$.

The jump at overload in \eqref{eq:micro-g-training} is compatible with
attainment. The safe region is closed, its branch is continuous and
nonnegative, and overload gives zero. Thus $g$ is upper semicontinuous
and nondecreasing in inherited stock. Suppose a bounded continuation
value $F$ has both properties. Along a convergent sequence of menus, acts
and stocks, take a subsequence realizing the upper limit of the continuation
expectations. By compactness of $[0,\bar w]$ we can also take the
successor stocks to converge, say to $s$.
Continuity of the shortfall and upper semicontinuity of $g$ give
$s\leq g(w,\kappa)$ at the limit. By weak convergence of the joint
continuation and stock laws, the Portmanteau inequality bounds that upper
limit by $\mE_\mu[F(y',s)]\leq\mE_\mu[F(y',g(w,\kappa))]$. Thus the
value of implementing an act is upper semicontinuous even at overload.

The feasible set is closed in the compact menu and contains a temptation
maximizer. Along convergent menus, maximizing acts have a subsequence
converging to a feasible act in the limit menu, so maximization preserves
upper semicontinuity. A higher stock expands feasibility and weakly
improves the continuation of every fixed act. Iterating from zero and
taking the uniform limit gives both properties for $U$, and hence
attainment on every feasible menu.

\emph{Reachable stocks and training.}
The highest safe exposure gives the largest possible successor stock,
$m(w):=g(w,\min\{1,\lambda w\})$. Every exposure $\kappa\in[0,1]$ is
available under external control by prescribing $\kappa$ from
$\{0,\kappa\}$ with a common continuation. There is a unique
$w^{\mathrm{tr}}\in(0,1/\lambda)$ solving $f(\lambda w)=w$, since
substituting $q=\lambda w$ gives
\[
 \left(\frac{q}{1-q}\right)^{\sigma-1}
 \left(1+\frac{\lambda-1}{1-q}\right)=\zeta .
\]
The left side increases strictly from zero to infinity. Since
$f(\min\{1,\lambda w^\ast\})>f(w^\ast)=w^\ast$, the training threshold
lies below the autonomous threshold $w^\ast$ in \eqref{eq:autonomous-threshold}.
Below $w^{\mathrm{tr}}$ even $m(w)$ is less than $w$ for $w>0$.
At $w^{\mathrm{tr}}$ it equals $w$, and above it $m(w)>w$ until the cap.
If $w_1\leq w^{\mathrm{tr}}$, the largest reachable stock is $w_1$.
If $w_1>w^{\mathrm{tr}}$, the iterates of the continuous map $m$ increase to $\bar w$
and reach it in finite time, since the uncapped successor at $\bar w$
strictly exceeds $\bar w$.

From the cap, varying exposure over $[0,\bar w]$ gives every stock in
$[\rho\bar w,\bar w]$. For $0<\rho<1$, successive zero exposures scale
this interval by powers of $\rho$, covering $(0,\bar w]$, and overload
reaches zero from any stock below $1/\lambda$. For $\rho=0$ the first
interval already includes zero. Thus $\mathcal W=[0,\bar w]$ under the
initial-stock condition of Section~\ref{sec:exercise}, as required for
\eqref{eq:reachable} since $\osc(v)=1>\bar w$. For a given childhood
horizon $n$, iterating $m$ gives the largest attainable stock at autonomy
because $m$ is nondecreasing. The upper basin is therefore reachable
precisely when $m^{\circ n}(w)>w^\ast$. These sets of starting stocks
are nested in $n$ because $m$ keeps the upper basin invariant.

\emph{Sirens.}
Take $\mu=(1,e')$ and $\nu=(0,e')$ for any $e'\in Y^\ast$.
The singleton-value advantage $A$ of $\mu$ is $b$, and the temptation
advantage $D$ of $\nu$ is $1$. For this pair, and for the saving pair
below, $A>D>\bar w$ suffices. With perpetually controlled continuations,
payoffs there are independent of stock, so mixing $\nu$ toward $\mu$
scales both advantages by the weight on $\nu$. Choose $\alpha<1$ close
enough to one that $\alpha D>\bar w$. The mixture overturns $\mu$ at
every positive stock $w$, but a further dilution with positive shortfall
at most $w$ is strictly resisted, since its singleton-value advantage
exceeds its shortfall. At zero no positive shortfall can be resisted,
so the history is depleted. This proves \eqref{eq:sirensdef}, and
$w_1>0$ gives initial interiority.

\emph{Optimal training.}
Under autonomy, the safe transition is continuous on $0\leq\ell\leq w$.
The autonomous Bellman operator thus preserves continuity and
monotonicity in stock, as does its uniform limit $W^A$. Since $b>1$,
the best autonomous intensity is $\ell=w$. Starting from $W^A$, both
training recursions preserve monotonicity. For \eqref{eq:J-fixed} the
candidate values in Proposition~\ref{prop:fixed-safe-versus-overload}
are continuous on their respective regions. If $w=1/\lambda$ lies in
the stock interval, the safe candidate there is full exercise and weakly
dominates overload since $J_{n-1}(g(w,1))\geq J_{n-1}(0)$. Hence $J_n$
is continuous by induction. With a choice of menu, a singleton prescribing
full exercise strictly improves on overload at the same continuation
because it eliminates the shortfall and leaves weakly more stock. On the remaining
safe interval in \eqref{eq:J-endogenous}, the endpoints and the objective
are continuous, giving a continuous $J_n^E$ and a maximizing prescription.
In both problems,
attach the same continuation to every intensity in the current menu,
choosing it to maximize value at the prescribed act's successor stock.
Backward induction from $\tilde z$ then attains each value in $Y$.
At an interior optimum in \eqref{eq:J-endogenous} with slack cap,
$g_\kappa=(1-\rho)f'(\kappa)$, giving \eqref{eq:endogenous-foc} whenever
$J_{n-1}^E$ is differentiable at the successor stock.

To see how patience affects the fixed-menu choice, fix $w<1/\lambda$ and
$n\geq1$. A path starting with the highest safe intensity
$\ell_1=\lambda w$ gives childhood intensities $\ell_1,\ldots,\ell_n$
and adult intensities $a_1,a_2,\ldots$. Immediate overload gives full
exercise throughout childhood and zero thereafter. The path's lifetime
gain over overload, divided by $(b-1)\delta^n$, is
\[
 -\sum_{t=1}^n\frac{1-\ell_t}{\delta^{n+1-t}}
 +\sum_{s\geq1}\delta^{s-1}a_s .
\]
Every term is nondecreasing in $\delta$ and the first increases strictly
because $\ell_1<1$. The path that maximizes the safe value at the lower
discount factor remains available at the higher one, with the same adult
intensities since $\ell^A(w)=w$ for every $\delta$. Hence even after
reoptimization the normalized gain increases strictly. Overload is optimal
on a lower interval of discount factors, with at most one tie.

\subsection{Verification for the saving specification}
\label{subsec:saving-verification}

\emph{Portfolio and preference domains.}
Fix a stationary ex-dividend price $p>0$ and $0\leq q_i\leq\bar c/(p+d)$.
By \eqref{BC} and \eqref{eq:kappa-saving}, $q_i'$ ranges from zero to the
smallest of \mbox{$(p+d)q_i/p$}, $w_i/(\theta_i p)$ and $\bar c/(p+d)$.
Choose $\bar c$ to satisfy
\[
 \bar c>\max\left\{1,\,Id,\,
 \max_{\substack{1\leq i\leq I\\p\in\{p^u,p^b\}}}
 (p+d)\max\left\{q_{i,1},\frac{\theta_H}{\theta_i},\frac{\bar w_i}{\theta_i p}\right\}\right\}.
\]
The prices and holdings in \eqref{eq:share-price} depend only on primitives.
At either price the third bound is slack. Each consumer can liquidate her
initial holding and any holding following a feasible deviation, even if
her purchase would exceed aggregate supply.

Suppress $i$ and put $T=\theta\bar c$. On $Y$ the one-period payoff
is bounded in absolute value by $\|u\|_\infty+T$. The law \eqref{eq:g-saving}
is continuous and nondecreasing in $w$, so the attainment argument in
Appendix~\ref{subsec:exercise-verification} applies. Zero shortfall
maximizes the successor stock and gives $0\leq\bar w-g(w,0)\leq\rho(\bar w-w)$.
Thus $\sup\mathcal W=\bar w<T$, as in \eqref{eq:reachable}. At $\eta=1-\rho$
the bound is an equality. From below, the cap is approached asymptotically
if $\rho>0$ and reached in one step if $\rho=0$. For $\eta>1-\rho$, the
unprojected successor exceeds $\bar w$ near the cap, so it is reached in finite time.

For the Sirens Postulate let $e^+$ perpetually implement $\bar c$ from
its singleton and $e^-$ perpetually implement zero with $\bar c$ available.
With $L=u(\bar c)-u(0)=1+\log\bar c$, their discounted payoffs differ
by $(L+T)/(1-\delta)$ at every stock. On the full domain compare
$\mu=(0,e^+)$ with $\nu=(1-\delta)(0,e^-)+\delta(\bar c,e^-)$.
The domain bound at $p^u$ gives $\bar w/T<p^u/(p^u+d)=\delta/(1+d\theta_H)$.
The temptation advantage $D$ of $\nu$ and singleton-value advantage $A$
of $\mu$ therefore satisfy
\[
 D=\delta T>\bar w,\qquad A-D=\delta^2(L+T)/(1-\delta)>0.
\]
The dilution argument in Appendix~\ref{subsec:exercise-verification}
gives \eqref{eq:sirensdef} and initial interiority for $w_1>0$.

\emph{Portfolio value and sustainable holdings.}
At fixed $p$ the feasible interval has continuous endpoints. With the
continuous payoff and transition in \eqref{eq:bellman-saving}, the Bellman
operator is a $\delta$-contraction preserving continuity and stock monotonicity.
Its bounded fixed point $W(p,q,w)$ has both properties and the maximum is attained.
On a feasible path $\rho w+\eta\bar w-\kappa\geq\eta\bar w-(1-\rho)w\geq0$.
We may therefore relax the projected stock law to
\[
 0\leq w'\leq\bar w,\qquad w'\leq\rho w+\eta\bar w-\kappa.
\]
Every actual path satisfies these inequalities. Conversely, implementing
the holdings of a relaxed path under the actual law from the same initial
stock yields weakly larger stocks by induction. The holdings remain
feasible and give the same payoffs. The linear constraints permit mixtures of paths
from different initial states. Concavity of $u$ gives joint concavity of $W$ in $(q,w)$.

A constant shortfall gives the fixed stock
\mbox{$w(\kappa)=\Pi_{[0,\bar w]}((\eta\bar w-\kappa)/(1-\rho))$}.
Thus $w(\kappa)\geq\kappa$ exactly for $\kappa\leq\bar\kappa=\eta\bar w/(2-\rho)$.
For these shortfalls $g(\kappa,\kappa)\geq\kappa$,
so any stock covering $\kappa$ continues to cover it. Above the crossing the
$\rho$-contraction takes even a full stock below $\kappa$. With $\kappa=\theta p q$
this gives the sustainable holding in \eqref{eq:kappa-bar-saving}.

\emph{Stationary optimality.}
Fix a sustainable stationary holding and stock $(q^\ast,w^\ast)$ with
$c^\ast=dq^\ast>1$ and $(p+d)q^\ast<\bar c$. Set $\kappa^\ast=\theta p q^\ast$.
Change $q_2$ by $\varepsilon$ and return to $q^\ast$ from date~3.
Consumption changes by $-p\varepsilon$ and $(p+d)\varepsilon$ on the
first two dates. Only the first shortfall changes, by $\theta p\varepsilon$.
Interiority ensures budget and portfolio feasibility for small $|\varepsilon|$.
The change in $w_2$ is at most $\theta p|\varepsilon|$ in absolute value.
Later stock differences contract by $\rho$, even at a projection kink.
Thus slack stock permits either sign. At the ceiling a sale weakly
increases all successor stocks. The payoff derivative at zero is
\[
 \frac{\delta(p+d)-p}{c^\ast}-\theta p=\theta p\Gamma,\qquad
 \Gamma=\frac{\delta(p+d)-p}{\theta p c^\ast}-1.
\]
Hence $\Gamma=0$ is necessary with slack stock and $\Gamma\geq0$ at
the ceiling, as in \eqref{eq:share-euler}.

Write $\Delta x_t=x_t-x^\ast$ for any feasible path from the same
holdings and stock. Concavity of $u$ bounds its lifetime payoff gain by
\[
 \sum_{t\geq1}\delta^{t-1}
       \left(\frac{\Delta c_t}{c^\ast}-\Delta\kappa_t\right)
 =\Gamma\sum_{t\geq1}\delta^{t-1}\Delta\kappa_t .
\]
Here $\Delta c_t=(p+d)\Delta q_t-p\Delta q_{t+1}$, $\Delta q_1=0$ and
$\Delta\kappa_t=\theta p\Delta q_{t+1}$. Bounded holdings make the discounted
terminal term vanish. Thus $\Gamma=0$ suffices even if today's limit is relaxed.

At the ceiling $0<\kappa^\ast=w^\ast=\bar\kappa<\bar w$, so
$w^\ast=\rho w^\ast+\eta\bar w-\kappa^\ast$. Feasibility and the stock law
give $\Delta\kappa_t\leq\Delta w_t$ and
$\Delta\kappa_t\leq\rho\Delta w_t-\Delta w_{t+1}$. Weighting these
inequalities by $1-\delta\rho$ and $\delta$, then discounting and summing, gives
\[
 [1+\delta(1-\rho)]\sum_{t=1}^n\delta^{t-1}\Delta\kappa_t
 \leq\Delta w_1-\delta^n\Delta w_{n+1}.
\]
Since $\Delta w_1=0$ and stocks are bounded, the right side tends to zero.
Thus $\Gamma\geq0$ suffices against every feasible plan, including a sale
today to conserve willpower for a later repurchase.

With a common cap, \eqref{eq:common-capacity-saving} gives the unique
clearing price and holdings in \eqref{eq:share-price} whenever $dq_i>1$
and $(p+d)q_i<\bar c$ for every $i$. At $p^u=p^b$ each household
exhausts its stock and has $\Gamma=0$, so relaxing today's limit has zero value.

In Figure~\ref{fig:saving-portfolios}(c), $p^b<p^u$. Let $a=\theta_H p^b h$.
Relax only today's constraint and keep $1+h$, then $1-h$, then one share
thereafter. For small $h>0$ the next stocks are \mbox{$w_2=\bar\kappa-a$} and
\mbox{$w_3=\bar\kappa+(1-\rho)a$}. The second shortfall equals $w_2$. Monotonicity
and $g(\bar\kappa,\bar\kappa)=\bar\kappa$ keep one share feasible.
Scaling these trades by $q_i=\theta_H/\theta_i$ gives household $i$ the
same stock changes and positive marginal payoff gain, since $q_i u_i'(dq_i)=1/d$.

\bibliographystyle{chicago}
\bibliography{DynWP}

\end{document}